\documentclass[11pt]{article}

\PassOptionsToPackage{nameinlink,capitalize}{cleveref}

\usepackage{microtype,mathtools,bm,mathrsfs,tabularx}

\usepackage{setspace}

\usepackage{array,fullpage,multirow}
\usepackage{amssymb,amsmath,amsthm,sectsty,url,nicefrac,color}
\usepackage[bookmarks=true,pdfstartview=FitH,colorlinks,linkcolor=blue,filecolor=blue,citecolor=blue,urlcolor=blue]{hyperref}
\usepackage{cleveref}
\usepackage[pdftex]{pict2e}
\usepackage{aliascnt}
\usepackage[numbers]{natbib} %
\usepackage[inline]{enumitem}
\usepackage{graphicx}
\usepackage{subcaption}

\usepackage[boxed]{algorithm}
\usepackage{algpseudocode}

\numberwithin{equation}{section}

\theoremstyle{nicetheorem}
\newcommand{\Reach}{\mathrm{Reach}}
\newcommand{\Path}{\mathrm{Path}}

\newtheorem{theorem}{Theorem}[section]

\newaliascnt{lemma}{theorem}
\newtheorem{lemma}[lemma]{Lemma}
\aliascntresetthe{lemma}
\crefname{lemma}{Lemma}{Lemmas}

\newaliascnt{example}{theorem}

\aliascntresetthe{example}
\crefname{example}{Example}{Examples}

\newaliascnt{claim}{theorem}
\newtheorem{claim}[claim]{Claim}
\aliascntresetthe{claim}
\crefname{claim}{Claim}{Claims}

\newaliascnt{corollary}{theorem}
\newtheorem{corollary}[corollary]{Corollary}
\aliascntresetthe{corollary}
\crefname{corollary}{Corollary}{Corollaries}

\newaliascnt{construction}{theorem}

\aliascntresetthe{construction}
\crefname{construction}{Construction}{Constructions}

\newaliascnt{question}{theorem}
\newtheorem{question}[question]{Question}
\aliascntresetthe{question}
\crefname{question}{Question}{Questions}

\newaliascnt{fact}{theorem}

\aliascntresetthe{fact}
\crefname{fact}{Fact}{Facts}

\newaliascnt{proposition}{theorem}

\aliascntresetthe{proposition}
\crefname{proposition}{Proposition}{Propositions}

\newaliascnt{conjecture}{theorem}

\aliascntresetthe{conjecture}
\crefname{conjecture}{Conjecture}{Conjectures}

\newaliascnt{definition}{theorem}
\newtheorem{definition}[definition]{Definition}
\aliascntresetthe{definition}
\crefname{definition}{Definition}{Definitions}

\newaliascnt{remark}{theorem}
\newtheorem{remark}[remark]{Remark}
\aliascntresetthe{remark}
\crefname{remark}{Remark}{Remarks}

\newaliascnt{observation}{theorem}

\aliascntresetthe{observation}
\crefname{observation}{Observation}{Observations}

\crefname{algorithm}{Algorithm}{Algorithms}

\newaliascnt{notation}{theorem}

\aliascntresetthe{notation}
\crefname{notation}{Notation}{Notations}

\newcommand{\abs}[1]{\left|#1\right|}

\newcommand{\Intersection}
{\text{Intersection}}
\newcommand{\DP}{\text{DP}}

\newcommand{\LT}{\mathrm{LT}}

\newcommand{\LCP}{\mathrm{LCP}}

\newcommand{\val}{{\text{val}}}

\newcommand{\beq}{\begin{equation}}
        \newcommand{\eeq}{\end{equation}}

\usepackage{tikz}

\definecolor{green1}{rgb}{0.40, 0.8, 0.2}

\def\({\left(}
        \def\){\right)}
\makeindex

\usepackage{thm-restate}
\makeatletter
\newcommand{\proofref}[1]{\ifthmt@thisistheone\ifnum\lastnodetype=-1 \else\unskip\ \fi\textup{(Proof in \cref{#1}.)}\fi}
\AtBeginDocument{\thmt@thisistheonetrue}
\makeatother

\newcommand{\bbF}{\mathbb{F}}

\newcommand{\bbN}{\mathbb{N}}

\newcommand{\cC}{\mathcal{C}}
\newcommand{\cD}{\mathcal{D}}

\newcommand{\cF}{\mathcal{F}}

\newcommand{\cL}{\mathcal{L}}

\newcommand{\cR}{\mathcal{R}}

\newcommand{\cW}{\mathcal{W}}

\let\ceil\relax
\let\floor\relax
\DeclarePairedDelimiter{\ceil}{\lceil}{\rceil}
\DeclarePairedDelimiter{\floor}{\lfloor}{\rfloor}

\DeclareMathOperator{\Id}{Id}

\newcommand{\KW}{\mathrm{KW}}
\newcommand{\mKW}{\mathrm{mKW}}
\newcommand{\Depth}{\mathrm{Depth}}
\usetikzlibrary{positioning,automata,fit}

\newcommand{\Inc}{\mathsf{Inc}}

\definecolor{revisiongreen}{rgb}{0,0.45,0}

\hypersetup{colorlinks=true,allcolors=blue}
\title{Inevitable Knowledge in Communication Complexity and the LOCAL Model\footnote{Research supported in part by a grant from the Simons Foundation Collaboration on the Theory of
Algorithmic Fairness and by a grant from the Minerva Foundation.}}
\newcommand{\authoremail}[1]{\href{mailto:#1}{\normalcolor\texttt{#1}}}
\newcommand{\weizmanncontact}[1]{Department of Computer Science and Applied Mathematics, Weizmann Institute of Science, Rehovot, Israel.
  \newline\hspace*{1.8em}\authoremail{#1}}
\author{Ofer Grossman\thanks{\authoremail{ofer.grossman@gmail.com}}
\and Tomer Grossman\thanks{\weizmanncontact{tomer.grossman@gmail.com}}
\and Moni Naor\thanks{\weizmanncontact{moni.naor@weizmann.ac.il}}
\and Jonathan Shulman\thanks{\weizmanncontact{yonathan.shulman1@gmail.com}}}
\date{}
\hypersetup{
    pdftitle={Inevitable Knowledge in Communication Complexity and the LOCAL Model},
    pdfauthor={Ofer Grossman, Tomer Grossman, Moni Naor, Jonathan Shulman}
}

\begin{document}
\pagenumbering{roman}
\pagestyle{empty}
\maketitle
\thispagestyle{empty}

\begin{abstract}
    What information must a protocol or algorithm reveal beyond the value it computes?
    To study this question we introduce the notion of {\em inevitable knowledge}: whether every algorithm or protocol solving a decision problem can be augmented, using little additional work or communication, to solve an associated search problem, say for finding a witness. This notion captures a phenomenon opposite to zero-knowledge and witness hiding.

    We develop a framework for studying inevitable knowledge in communication complexity and the LOCAL model of distributed computing.
    In communication complexity, we prove that some natural problems are inevitable, as well as that some other natural problems are not. We then connect the notion to nondeterministic communication with few witnesses and to privacy, and characterize when a decision protocol necessarily reveals one party's entire input to the other.

    In the LOCAL model,  we show for any $k  \geq 2$  that deciding $k$-colorability
    does not inevitably reveal
    a $k$-coloring: even given the transcript of a decision protocol, finding a coloring may require linearly many additional rounds.
    On the positive side, we construct a problem for which inevitability does hold: the search problem is hard on its own, but becomes easy given the transcript of any decision protocol for it.

\end{abstract}

\newpage
\begingroup
\setstretch{0.95} %
\let\savedCref\Cref
\renewcommand{\Cref}{\savedCref*}
\tableofcontents
\endgroup
\clearpage
\pagestyle{plain}
\pagenumbering{arabic}

\section{Introduction}
\label{sec:introduction}

Suppose we want to prove a statement or compute a function. What do we necessarily learn from the computation beyond the statement we set out to prove or the function we want to compute? Experience tells us that, in the course of a computation, we often gain additional knowledge beyond the specific result we are seeking.
The question is whether the information inevitably revealed by solving a decision problem is sufficient to solve the corresponding search problem, and whether this can be done at little additional computational cost.

The notion of {\em Inevitable Knowledge} we suggest in this work captures the idea that the transcript of {\em any} algorithm for a decision problem can be transformed, at little additional cost, into an algorithm for the related search problem.
The goal is to argue that any algorithm computing the value of some function reveals, by its very nature, other information that does not follow from the fact itself, and that this is the case on {\em any} input.

While many proofs and computations often yield other information, as noted by \cite{GoldwasserMR89}, it is far from a necessity in all cases. One is often able to prove things while hiding a lot of information. One famous example is the case of zero knowledge proofs. Here, we are able to rigorously argue that two parties, Alice and Bob, are able to engage in a proof of some statement (say, this graph has a Hamiltonian cycle) without revealing \emph{anything} beyond said statement. Zero knowledge proofs are very widespread. In fact, assuming one-way functions exist then any problem in PSPACE also has a zero knowledge proof (see Goldreich~\cite{Goldreich01} for a treatment of zero knowledge). More generally, the literature is full of notions weaker than zero knowledge proofs, such as witness hiding, which capture the same phenomena: solving a decision problem does not necessarily reveal the witness.

In complexity theory, the common belief that TFNP contains computationally hard problems~\cite{MegiddoP91,HNY} suggests an analogous separation: there are total search problems for which the decision version is trivial (a solution is guaranteed to exist), yet finding a witness may still be intractable. In such cases, producing the correct “yes” answer does not make finding a witness inevitable.

We investigate the converse phenomenon: under what conditions does solving a decision problem automatically yield an efficient method for finding a witness to a related problem. We call this notion \emph{Inevitable Knowledge}. Roughly speaking, we say that solving a search problem $S$ is inevitable for a decision problem if the transcript of any algorithm deciding it necessarily makes the search problem $S$ computationally easy.

\begin{definition}[Inevitable Knowledge, Informal] For an algorithm $A$, let $T(A(x))$ denote the transcript of the algorithm $A$ on input $x$.

    We say that solving a search problem $S$ is \textit{inevitable} for a decision problem $D$ when: for every algorithm $A_D$ computing $D$, there exists an \textit{efficient} algorithm $A_S$ such that for all inputs $x$, we have $A_S(x, T(A_D(x)))$ is a solution to $S$.
\end{definition}

Finally, we point out the notion of {\em willful ignorance} in psychology, philosophy and legal theory, describing cases where a person avoids finding out some information, even though it is readily available, in order to avoid liability, moral responsibility or pressure. One can view our investigation of inevitable knowledge as a computational lens for examining such cases.

\subsection{Defining Inevitable Knowledge}
\label{sec:intro-communication}
While the notion of inevitable knowledge is intuitive, the precise definition in each model considered varies.
\paragraph{Communication complexity.}
We introduce the notion of \emph{Inevitable Knowledge} in the communication complexity model.
This is a natural and simple model, as it asks: ``How much communication is necessary in order to evaluate a function?'' Unlike many other computational models, the simplicity of the communication complexity model allows us to prove unconditional lower bounds. Furthermore, the communication complexity model turns out to be closely related to many  other models. For example, proving lower bounds in streaming algorithms or distributed algorithms often involves a reduction to a communication complexity problem.

We briefly recall the basics of the communication complexity model, introduced by Yao~\cite{Yao79}. A more thorough description appears in \cref{commdeff,sec:rectangles}; for further background, see \cite{commbook1,commbook2}.

Let $A$ and $B$ be finite input domains, with Alice receiving $a\in A$
and Bob receiving $b\in B$. The players have unbounded computational
power and exchange messages to compute a function of their joint inputs,
while minimizing the number of bits communicated. We write $\pi(a,b)$
for a protocol's transcript and $\val(\pi(a,b))$ for its output, which
is determined by the transcript.

Roughly speaking, consider the case that Alice and Bob try to decide some language $L$
while hiding some other information $S$. Deciding membership in $L$ is a decision problem,  a statement with a binary output, e.g., ``Is the dot product of two binary vectors equal to $1$?'' The set $S$ should be thought of as a related search problem, e.g., ``Find an index $i$ such that the $i$th bits of the two vectors are both $1$.''

As we will see, in some cases, it is impossible to prove $L$ while hiding $S$, in the sense that given the transcript of any communication complexity protocol solving a decision problem $L$, Alice and Bob can solve the search problem $S$ with very few additional bits of communication.

Meanwhile in other cases, even if the straightforward protocol for solving a decision problem $L$ reveals the solution to a search problem $S$, there exists a different protocol that solves $L$ while hiding $S$ in the sense that given the transcript of the protocol solving $L$, solving $S$ might still require a lot of communication.

A relation $\cR\subseteq A\times B\times W$ defines a search problem: on input $(a,b)$, find a \emph{witness} $w\in W$ such that $(a,b,w)\in\cR$. We identify a relation with its search problem, and say that a protocol \emph{solves} $\cR$ if it outputs a witness whenever one exists, and $\bot$ otherwise.

We are now ready to introduce the notion of \emph{Inevitable Knowledge} in the communication complexity model, capturing the property that every protocol for a function $f$ must yield with a little more communication a solution to the search problem associated with a relation $\cR$.

\begin{definition}[Inevitable Knowledge]
    \label{inevitable-kn}
    Let $f:A\times B\to\{0,1\}$ be a decision problem, and let $\cR\subseteq A\times B\times W$ be a relation such that
    \[
        f(a,b)=1 \ \Longrightarrow\ \exists w\in W \text{ s.t.\ } (a,b,w)\in\cR
    \]
    i.e., every $1$-instance of $f$ implies the existence of an $\cR$-witness.

    We say that $\cR$ is \emph{$\alpha$-inevitable} for $f$ if for every deterministic protocol $\pi_f$ solving $f$ there exists a deterministic protocol $\pi_\cR$ such that for every input $(a,b)\in f^{-1}(1)$,

    \[
        (a,b,w)\in \cR
    \]

    where $w$ is defined as
    \[
        w \;=\; \val\bigl(\pi_\cR(a,b,\pi_f(a,b))\bigr),
    \]

    and moreover
    \[
        \bigl|\pi_\cR(a,b,\pi_f(a,b))\bigr|\leq\alpha.
    \]

    Analogously, we say that $\cR$ is \emph{$\alpha$-R-inevitable} for $f$ if $\pi_\cR$ is a zero-error protocol using private randomness, with an expected communication at most $\alpha$ on every input in $f^{-1}(1)$.

\end{definition}

That is, Alice and Bob receive as shared advice the transcript of a protocol solving $f$. Using this shared advice, they execute a protocol $\pi_\cR$ and find an $\cR$-witness, using at most $\alpha$ bits of communication.

When $\cR$ and $f$ are described in words, we also say that finding an $\cR$-witness, or solving the search problem $\cR$, is $\alpha$-inevitable for deciding $f$.

\paragraph{Distributed computing.}
We study inevitable knowledge in the LOCAL model of distributed computing,
introduced by Linial~\cite{Linial87} (see Peleg for a survey~\cite{distributedbook}).
In this model, a network is modeled by a finite connected graph on $n$ vertices, which are thought of as processors. Each vertex receives a unique identifier from a range polynomial in $n$; we call such an identifier assignment \emph{legal}.
The vertices communicate with their neighbors in synchronous rounds, using messages of unbounded length, and have unbounded computational power. The resource of interest in this model is the number of communication rounds.

Let $\cL$ be a graph language, that is, a set of connected graphs closed under
isomorphism. A \emph{distributed search relation}\footnote{The name stresses
    the analogy with search relations in communication complexity. Unlike
    locally checkable labeling problems~\cite{NaorS95}, we do not require the
    validity of a labeling to be locally checkable.} $\cR$ on $\cL$
consists of an output domain $\cW$ and, for each $G\in\cL$, a nonempty set
$\cR(G)\subseteq\cW^{V(G)}$ of \emph{valid} labelings. Each vertex $v$ outputs
its own label $\lambda(v)$, and the resulting labeling $\lambda:V(G)\to\cW$
must belong to $\cR(G)$.

A protocol deciding $\cL$ must make every vertex accept when $G\in\cL$, and at
least one vertex reject otherwise. After executing such a protocol, each vertex
holds a \emph{local transcript} of its computation and communication. We ask how many
additional rounds the vertices need to output a valid labeling.

\begin{definition}[Distributed inevitable knowledge, informal]
    \label{def:intro-distributed-inevitable-knowledge}
    We say that a distributed search relation $\cR$ is
    \emph{$\alpha(n)$-inevitable for $\cL$} if, for every deterministic
    protocol $A$ deciding $\cL$, there exists a deterministic protocol $B_A$
    with the following property: for every $n$-vertex graph $G\in\cL$ and
    every legal identifier assignment, if each vertex receives its own local
    transcript of $A$, then executing $B_A$ produces a valid labeling within
    at most $\alpha(n)$ additional communication rounds.
\end{definition}

\subsection{Our Results in Communication Complexity}
\label{sec:intro-communication-results}

We show that two classic problems in communication complexity are inevitable. Namely, we show that finding an intersection is inevitable for computing the dot product and that finding the longest common prefix is inevitable for deciding if Alice's input is smaller than Bob's.
We use these results to relate inevitability to nondeterministic communication complexity with few witnesses.
We also show that some natural search problems are not inevitable. For example, finding an intersection is not inevitable for deciding whether one exists, and finding a path between two vertices is not inevitable for deciding whether such a path exists.
Finally, we characterize when a decision protocol necessarily reveals one player's entire input to the other, and we relate this to privacy.
The proofs of the results below appear in \cref{sec:communication}.

\paragraph{Highlight: finding an intersection.}
We illustrate our results with the problem of finding a common element of two sets. Alice and Bob hold $a,b\in\{0,1\}^n$. We identify each vector with the subset of $[n]$ corresponding to its $1$-entries, so that
\begin{equation*}
    a\cap b=\{i\in[n]:a_i=b_i=1\}
    \qquad\text{and}\qquad
    \langle a,b\rangle=\sum_{i=1}^n a_ib_i=|a\cap b|.
\end{equation*}
Without a transcript, finding an element of $a\cap b$ requires $\Omega(n)$ bits of communication, even for randomized protocols, and even under the promise that $|a\cap b|=1$ (see the discussion after \cref{cor:dp-inev-compute}).
However, given the transcript of any deterministic protocol that computes $\langle a,b\rangle$, Alice and Bob can find an element of $a\cap b$ within $O(\sqrt{n}\log n)$ additional bits in expectation, using a zero-error protocol with private randomness (\cref{cor:dp-inev-compute}). In contrast, we show that there exists a protocol that decides whether $a\cap b=\emptyset$ such that, given its transcript, every deterministic protocol needs $\Omega(n)$ bits to find an element of $a\cap b$ in the worst case (that is, on some input; see \cref{thm:nonempty-intersection-noninev}).

Thus, computing the dot product $\langle a,b\rangle=|a\cap b|$ makes it much easier to find an element in the intersection, while merely deciding that the intersection is nonempty need not.

\paragraph{A rectangle characterization of inevitability.}
\label{sec:rectangle-characterization}

Before diving into our results in detail, we present the following lemma, which helps conceptualize the nature of inevitability in communication complexity. One of the main difficulties in showing inevitability results is that we need to analyze all the transcripts of every protocol for the decision problem $f$. Using the rectangle property in communication complexity, the following lemma characterizes inevitability by a condition on the function $f$ alone.

Every accepting transcript $\tau$ of a protocol $\pi$ for $f$ determines a rectangle $R_\tau=X\times Y \subseteq f^{-1}(1)$ of the pairs of inputs consistent with it; given $\tau$, Alice and Bob know that $(a,b)\in R_\tau$. Hence, if an $\cR$-witness can be found using at most $\alpha$ bits on every such rectangle, then $\cR$ is $\alpha$-inevitable for $f$. Conversely, any nonempty rectangle in $f^{-1}(1)$ can arise as the accepting rectangle of a transcript of some decision protocol for $f$, so this condition is also necessary. Concretely:

\begin{restatable}{lemma}{restateRectangleLemma}
    \label{lem:rectangle-characterization}
    Let $A$ and $B$ be finite input domains, let $\cR\subseteq A\times B\times W$ be a relation, and let $f:A\times B\to\{0,1\}$ be a decision problem such that every input in $f^{-1}(1)$ has an $\cR$-witness. For a rectangle $X\times Y\subseteq A\times B$, let $D(\cR|_{X\times Y})$ be the minimum worst-case communication of a deterministic protocol that finds an $\cR$-witness on every input pair in $X\times Y$.
    Then the least $\alpha$ for which $\cR$ is $\alpha$-inevitable for $f$ is
    \begin{equation*}
        \max_{\emptyset\neq X\times Y\subseteq f^{-1}(1)}
        D\bigl(\cR|_{X\times Y}\bigr),
    \end{equation*}
    where the maximum over an empty set is $0$.\proofref{sec:proof-rectangle-characterization}

\end{restatable}

\paragraph{Inevitability in sampling problems.}
The rectangle property also characterizes other notions of inevitability. For example, suppose Alice and Bob execute a randomized protocol at the end of which Alice holds $a$ and Bob holds $b$, such that $(a,b)$ is distributed according to some distribution $\cD$ (such protocols were studied in~\cite{AmbainisSTVW03}). Can they use the transcript of this sampling protocol to find an $\cR$-witness for $(a,b)$, using few additional bits of communication? Answering this question positively would mean that when sampling $(a,b)\sim\cD$, one might as well also find an $\cR$-witness for it, at little additional cost.

We show that this holds for a distribution $\cD$ precisely when finding an $\cR$-witness is inevitable for deciding membership in the support of $\cD$. Roughly speaking, the reason is that the pairs $(a,b)$ that can be sampled together with a given transcript form a rectangle contained in the support of $\cD$, so we can apply \cref{lem:rectangle-characterization}. See \cref{sec:sampling-las-vegas} for the formal definition and proof.\footnote{In \cref{sec:sampling-las-vegas}, we also show that letting the protocol for the decision problem be a randomized zero-error protocol (a Las Vegas protocol, see \cref{par:las-vegas}) does not affect inevitability (\cref{thm:las-vegas}). The reason is similar: the inputs on which a given transcript occurs with positive probability form a rectangle.}

\paragraph{Positive results.}

Our first results show that finding the intersection is inevitable for computing the dot product. That is, there is no way to compute the dot product (over the integers) without making it easier to find an intersection element.

We first show that any protocol proving an upper bound $s$ on $\langle a,b\rangle$ makes the entire intersection easy to find.

\begin{restatable}{theorem}{restateDotProductAll}
    \label{thm:dp-inev-extended}
    Let $a,b\in\{0,1\}^n$ be Alice's and Bob's inputs, respectively, and let $1\leq s\leq n$ be an integer. Computing $a\cap b$ is $O\bigl(s\log^2(1+n/s)\bigr)$-inevitable for deciding whether $\langle a,b\rangle\leq s$.\proofref{sec:proof-dp-inev-extended}
\end{restatable}

We describe the idea of the proof for the special case $\langle a,b \rangle = 1$. Alice and Bob both maintain the set of all possible inputs for each other that are consistent with the transcript. Let Alice's input be $a$ and Bob's input be $b$. In each turn, either Alice or Bob declares an index $i$ such that $a_i=1$ (or $b_i=1$ for Bob), and then both Alice and Bob delete all possible indices that are inconsistent with this. Alice and Bob pick the index $i$ that causes the largest amount of deletions. The key observation is that since the dot product equals one, there is some index $j$ where $a_j=b_j=1$, and furthermore, for every $k\neq j$, we cannot have $a_k=b_k=1$. Thus, $\log n$ iterations suffice. We mention that this technique is similar to the well-known protocol of the clique versus independent set problem (see~\cite{commbook2}).

\cref{thm:dp-inev-extended} gives a cheap way to find elements of the intersection when it is small. If the intersection is known to be large, namely of size $s=\widetilde{\Omega}(\sqrt{n})$, Alice and Bob can instead sample random indices to find an element of it using $\widetilde{O}(\sqrt{n})$ bits. This gives the following theorem:

\begin{restatable}{theorem}{restateDotProduct}\label{thm:dp-inev}
    Let $a,b\in\{0,1\}^n$ be Alice's and Bob's inputs, respectively, and let $1\leq s\leq n$ be an integer. Finding an element of $a\cap b$ is $O(\min\{\sqrt{n}\log n,\; s\log^2(1+n/s)\})$-R-inevitable for deciding whether $\langle a,b\rangle=s$.\proofref{sec:proof-dp-inev}
\end{restatable}

The transcript of every deterministic protocol for computing $\langle a,b\rangle$ determines $s=\langle a,b\rangle$. Hence, Alice and Bob can apply \cref{thm:dp-inev} with this $s$, which gives the following corollary:

\begin{restatable}{corollary}{restateDotProductCompute}
    \label{cor:dp-inev-compute}
    Let $a,b\in\{0,1\}^n$ be Alice's and Bob's inputs, respectively. Finding an element of $a\cap b$ is $O(\sqrt{n}\log n)$-R-inevitable for computing $\langle a,b\rangle$. That is, for every deterministic protocol $\pi$ that computes $\langle a,b\rangle$, there exists a zero-error protocol using private randomness that, given $\pi(a,b)$ as shared advice, outputs an element of $a\cap b$ if $a\cap b\neq\emptyset$ and $\bot$ otherwise, with expected communication $O(\sqrt{n}\log n)$ on every input pair.\proofref{sec:proof-dp-inev}
\end{restatable}

\paragraph{The role of the transcript.}
Without a transcript, finding an element of $a\cap b$ requires $\Omega(n)$ bits of communication, even under the promise that $|a\cap b|=1$. Otherwise, Alice and Bob could decide, using $o(n)$ bits, whether two sets that intersect in at most one element are disjoint by looking for an element in the intersection, and checking whether the element they found is in both sets. This problem, known as unique set disjointness, requires $\Omega(n)$ bits of communication, even for randomized protocols with constant error, as shown, for example, by Razborov~\cite{Razborov92} (its applicability to unique set disjointness is noted, for example, by Sherstov~\cite{Sherstov14Directional}). Adding $s-1$ common elements to both inputs shows that computing $a\cap b$ under the promise $\langle a,b\rangle\leq s$ requires $\Omega(n-s)$ bits.

\paragraph{Tightness.}
For $s=1$, \cref{thm:dp-inev-extended} gives a bound of $O(\log^2 n)$, which is tight up to a factor of $O(\log^3\log n)$. For $s\leq n$, it is tight up to a factor of $O(\log n)$. We discuss the tightness in detail in \cref{sec:tightness}.

\paragraph{Counting the witnesses of general relations.}

The dot product $\langle a,b\rangle$ counts the indices in $a\cap b$, i.e., the witnesses that $a$ and $b$ intersect. Thus, \cref{thm:dp-inev-extended,thm:dp-inev} can be interpreted as saying that any protocol that counts the witnesses that $a$ and $b$ intersect helps Alice and Bob find them.

We now extend this to general relations.
Suppose Alice and Bob execute a protocol to decide whether $(a,b)$ has $k$ witnesses, or at most $k$ witnesses.
How much additional communication do they need to find a witness, or all of them?

Formally, let $\cR\subseteq A\times B\times W$ be a relation, where $W$ is finite and nonempty. For $(a,b)\in A\times B$, let $W_{a,b}=\{w\in W:(a,b,w)\in\cR\}$ be the set of \emph{valid} witnesses for $(a,b)$.

\begin{restatable}{theorem}{restateFewWitnesses}
    \label{thm:intro-few-witnesses-improved}
    Let $\cR\subseteq A\times B\times W$ be a relation as above, and suppose there exists a deterministic protocol $\Pi$ that, given as shared advice a potential witness $w\in W$, decides whether $(a,b,w)\in\cR$ using at most $c$ bits of communication.
    Let $1\leq k\leq |W|$ be an integer. Then:
    \begin{enumerate}
        \item Computing the set $W_{a,b}$ is $O\bigl(k(c+\log(1+|W|/k))^2\bigr)$-inevitable for deciding whether $|W_{a,b}|\leq k$.
        \item Finding an $\cR$-witness is $O\bigl(\min\{k(c+\log(1+|W|/k))^2,\; c|W|/k+\log|W|\}\bigr)$-R-inevitable for deciding whether $|W_{a,b}|=k$.\proofref{sec:proof-few-witnesses-improved}
    \end{enumerate}
\end{restatable}

We sketch the proof of item~1; item~2 follows as in \cref{thm:dp-inev}. Suppose first that the witnesses are \emph{independently verifiable}, that is, $W_{a,b}=S_A(a)\cap S_B(b)$ for sets $S_A(a)$ and $S_B(b)$ that Alice and Bob can compute without communicating. Viewing these sets as vectors in $\{0,1\}^W$, $|W_{a,b}|$ is their dot product and $W_{a,b}$ is their intersection, so item~1 follows from \cref{thm:dp-inev-extended}. If the witnesses are not independently verifiable, we consider an enlarged witness domain consisting of pairs $(w,\tau)$, where $\tau=\Pi(a,b,w)$ is the transcript of $\Pi$ with advice $w$. This makes the witnesses independently verifiable, so we proceed as before.

\paragraph{Connection to nondeterministic communication complexity with few witnesses.}

Consider a nondeterministic protocol $\pi$ for a decision problem $f$, in which every input pair $(a,b)$ has at most $k$ witnesses. That is, for $(a,b)$ with $f(a,b)=1$, there are at most $k$ advice strings $w$ such that $\pi$ accepts $(a,b)$ with advice $w$. Consider the relation $\cR_\pi=\{(a,b,w):\ \pi\text{ accepts }(a,b)\text{ with advice }w\}$. Every input pair has at most $k$ witnesses in $\cR_\pi$, so deciding whether $|W_{a,b}|\leq k$ requires no communication, and \cref{thm:intro-few-witnesses-improved} becomes a statement about ordinary communication complexity. This gives the following corollary:

\begin{restatable}{corollary}{restateFewWitnessSimulation}
    \leavevmode\phantomsection\label{cor:few-witness-simulation}\ignorespaces
    Let $f:A\times B\to\{0,1\}$, and for an integer $k\geq1$, let $n_k(f)$ be the nondeterministic communication complexity of $f$ with at most $k$ witnesses (\cref{def:few-witness-complexity}). Then
    \[
        D(f)=O\bigl(k(n_k(f)-\log k+1)^2\bigr)\qquad\text{for }1\leq k\leq 2^{n_k(f)}.
    \]
    \proofref{sec:few-witness-tightness}
\end{restatable}

This gives a self-contained proof of deterministic simulation of nondeterministic protocols with few witnesses, which is originally due to Karchmer, Newman, Saks, and Wigderson~\cite{KarchmerNSW94}, who showed that $D(f)=O\bigl((k\,n_k(f))^2\bigr)$. This was later improved by Grolmusz and Tardos~\cite{GrolmuszT03} to $D(f)=O\bigl(k\,n_k(f)^2\bigr)$. Both proofs use a lemma of Lov\'asz and Saks~\cite{LovaszSaks88}, which bounds deterministic communication complexity in terms of nondeterministic communication complexity and the rank of the communication matrix. Our bound is never worse than theirs.\footnote{It is better when $k$ is close to $2^{n_k(f)}$. For example, when $k=2^{n_k(f)}/\mathrm{poly}(n_k(f))$, our bound is better by a factor of $\Omega\bigl((n_k(f)/\log n_k(f))^2\bigr)$.} Moreover, our protocol finds all witnesses of the input, not only the value of $f$ (the problem of finding all witnesses was also considered by Gavinsky~\cite{Gavinsky23}). For $k=1$, \cref{cor:few-witness-simulation} is tight up to a factor of $O(\log^3 n_1(f))$, by a result of G\"o\"os, Pitassi, and Watson~\cite{GoosPW18}, and hence item~1 of \cref{thm:intro-few-witnesses-improved} for $c=2$ is tight up to a factor of $O(\log^3\log|W|)$. We discuss the tightness of our results in detail in \cref{sec:tightness}.

    \paragraph{Finding the longest common prefix.}
    We also show that finding the longest common prefix is inevitable for determining which of two numbers is larger. That is, finding the first index where two numbers $a$ and $b$ disagree is $O(\log(p+2))$-inevitable\footnote{Here, we allow the number of additional bits to depend on the input (through $p$); see \cref{def:inevitable-general}.} for showing that $a<b$, where $p$ is the length of their longest common prefix. In other words, any protocol proving that $a<b$ can be extended with $O(\log(p+2))$ bits to find the first index where $a$ and $b$ disagree.

    \begin{restatable}{theorem}{restateLCP}\label{greater}
        Let $a,b\in\{0,1,\ldots,N-1\}$ be Alice's and Bob's inputs, respectively.
        Write $a$ and $b$ in binary using $\lceil \log_2 N\rceil$ bits. Let $\LCP(a,b)$ be the search problem of finding the longest common prefix
        (in bits) of $a$ and $b$. Let $\LT(a,b)$ be the decision problem that outputs $1$ iff $a<b$. Denote by $p$ the length of the longest common prefix of $a$ and $b$.

        Solving $\LCP$ is $O(\log(p+2))$-inevitable for $\LT$.\proofref{sec:proof-lcp}
    \end{restatable}

    \paragraph{Negative results.}

    The challenge is usually to show that solving a search problem is inevitable for some decision problems. Finding search problems that are not inevitable tends to be easier. The general method by which we obtain non-inevitability results is finding a monochromatic $1$-rectangle (a set of the form $X\times Y\subseteq f^{-1}(1)$) on which the search problem is hard. This suffices by \cref{lem:rectangle-characterization}.

    \paragraph{Finding an intersection from nonemptiness.}

    We first consider finding an intersection after deciding that it is nonempty, rather than computing its size, or an upper bound on it. We show that, in contrast to the case of computing the dot product, deciding that the intersection is nonempty need not make an element within it easier to find.

    \begin{restatable}[Finding an intersection from nonemptiness]{theorem}{restateNonempty}\label{thm:nonempty-intersection-noninev}
        For $a,b\in\{0,1\}^n$, finding an element of $a\cap b$ is not $o(n)$-inevitable for deciding whether $a\cap b\neq\emptyset$.\proofref{sec:proof-nonempty}
    \end{restatable}

    Intuitively, nonemptiness can be decided without pointing to a common element. For example, if $|a|>n/2$ and $|b|\geq n/2$, then $a$ and $b$ must intersect, and the players can check this using two bits. More generally, for every monotone function $g$, if $g(a)=1$ and $g(\overline{b})=0$, then $a$ and $b$ intersect. Finding a common element of $a,b$ is exactly the monotone Karchmer-Wigderson game of $g$~\cite{KWig88} on inputs $a,\overline{b}$, in which the players look for a coordinate $i$ with $a_i=1$ and $\overline{b}_i=0$. For a monotone function $g$ of monotone depth $\Omega(n)$, this game requires $\Omega(n)$ bits of communication.

    \paragraph{Path finding.}

    In the problem of \emph{path finding}, Alice and Bob are each given as input edges in a directed graph, and the goal is to find a path from a vertex $S$ to a vertex $T$. We show that finding such a path is not $o(n)$-inevitable for determining if it exists. This remains true even when the graph is a DAG.

    \begin{theorem}[Informal]\label{3}
        Alice and Bob each hold a set of directed edges on a common
        set of $n$ vertices. Let $G$ be the graph formed by their union,
        and let $S,T$ be fixed vertices.
        Finding a directed $S$-to-$T$ path is not $o(n)$-inevitable
        for deciding whether such a path exists, even when $G$ is a DAG.\proofref{sec:proof-path-finding}
    \end{theorem}

    We prove this theorem by constructing a rectangle $X\times Y$ of inputs on which a path between $S$ and $T$ exists but is hard to find, which suffices by \cref{lem:rectangle-characterization}.

    \paragraph{Input recovery and privacy.}
    For which decision problems $f$ does every protocol inevitably reveal one player’s input to the other? Since each player knows their own input, we can express this through inevitability of the identity relation
    \begin{equation*}
        \mathrm{Id}=\{(a,b,(a,b))\mid a\in A,\ b\in B\}.
    \end{equation*}
    Here we require only one player to recover the input pair. More precisely, we ask when, after every accepting execution of every deterministic protocol deciding $f$, one party can recover the other’s input using at most $\alpha$ additional bits of communication\footnote{Here the search protocol is a one-player output protocol: the transcript designates a player, who outputs based on the transcript and their own input.}. This implies that at least one party is left with at most $2^\alpha$ possibilities for the other’s input.

    This question is of particular interest because once a player recovers the other’s input, they can compute any function of the input pair without further communication.

    We give a complete characterization of these problems. For a nonnegative integer $\alpha$, recovery by one party is possible within $\alpha$ additional bits precisely when every nonempty monochromatic $1$-rectangle $X\times Y\subseteq f^{-1}(1)$ satisfies
    \begin{equation*}
        \min\{|X|,|Y|\}\leq 2^\alpha.
    \end{equation*}
    The idea behind the proof is that every accepting transcript restricts the inputs to its consistent rectangle. One player can then specify their input by its index in the corresponding set ($X$ for Alice or $Y$ for Bob), using
    \begin{equation*}
        \min\{\lceil\log |X|\rceil,\lceil\log |Y|\rceil\}
    \end{equation*}
    bits.

    A notable example is point--polynomial incidence over the finite field $\bbF_{2^n}$. Alice holds a polynomial $P$ of degree at most $d=2^k$, where $0\leq k\leq n$, and Bob holds a point. Their task is to decide whether the point lies on the graph of the polynomial. From any accepting transcript of any deterministic protocol deciding this, one party can recover the other’s input using at most $k$ additional bits. Without a transcript, $n$ bits are necessary, even under the promise that the point and the polynomial are incident.

    This follows by noting that any accepting rectangle containing at least two distinct polynomials contains at most $d$ points, since two distinct polynomials of degree at most $d$ have at most $d$ common graph points. We formally define this notion in \cref{sec:communication}, and prove the characterization and the incidence example in \cref{characterization-theorem,thm:polynomial}.

    Input recovery is related to privacy in communication complexity, which studies what protocols must reveal beyond the value of the function. We discuss this relation in \cref{sec:privacy-related}.

    \subsection{Our Results in Distributed Algorithms}
    \label{sec:intro-distributed-results}

    In communication complexity, our arguments use the rectangle structure that a transcript induces on the inputs (\cref{lem:rectangle-characterization}). The situation in the LOCAL model is more complex, and the identifiers play a central role in it.

    We show (see next paragraph) that finding a proper $k$-coloring is not $o(n)$-inevitable for deciding $k$-colorability, for every fixed $k\geq2$: under certain identifier assignments, the vertices can verify in one round that the graph is $k$-colorable, while finding a $k$-coloring of these same instances still requires $\Omega(n)$ rounds. We give a positive example, in which a search problem cannot be solved in a sublinear number of rounds without a transcript, but a logarithmic number of additional rounds suffice given the transcript of any decision protocol.
    As in communication complexity, positive examples are more elusive.

    \paragraph{Distributed coloring.}
    We consider the question of whether deciding $k$-colorability necessarily enables the vertices to produce a proper $k$-coloring within a constant number of additional rounds. For every fixed $k\geq 3$, the answer is negative: the vertices can decide whether the graph is $k$-colorable in such a way that producing a $k$-coloring from their local transcripts still requires $\Omega(\log n)$ additional rounds. The reason is that, for $k\geq 3$, there are conditions that can be verified locally (that is, by inspecting a constant-radius neighborhood of every vertex) and imply that the graph is $k$-colorable, while we have lower bounds for producing a $k$-coloring on graphs satisfying them. For example, the vertices can locally verify that the graph has small maximum degree, which implies that it is $k$-colorable.\footnote{By Brooks' theorem~\cite{Brooks41}, a connected graph of maximum degree at most $k\geq3$ is $k$-colorable unless it is $K_{k+1}$ (or an odd ring, which is not relevant for $k\geq3$), and those conditions can be verified locally.} However, there are $\Omega(\log n)$ lower bounds on the number of rounds needed to $k$-color such graphs~\cite{ChangKP16}.\footnote{Chang, Kopelowitz, and Pettie~\cite{ChangKP16} prove a lower bound of $\Omega(\log_k n)$ rounds, which is $\Omega(\log n)$ for constant $k$.}

    This argument does not work for $k=2$: odd cycles have maximum degree $2$ but are not $2$-colorable, and every connected graph of maximum degree at most $1$ has at most two vertices. Thus, at first glance, deciding $2$-colorability seems to require the vertices to learn a $2$-coloring: how can they decide that the graph is $2$-colorable without learning which of them are white and which are black? This leads to our main question about distributed coloring:

    \begin{question}
        Does deciding $2$-colorability necessarily reveal a $2$-coloring to the vertices? That is, given their local transcripts of any protocol deciding $2$-colorability, can the vertices always output a proper $2$-coloring within a constant number of additional rounds?
    \end{question}

    Surprisingly, the answer is negative, and the reason is the identifiers:\footnote{We describe the role of identifiers in our construction; we do not claim that they are necessary for non-inevitability.} they can provide a local condition that implies $2$-colorability without revealing a coloring.

    \begin{theorem}[Informal]
        There exists a deterministic protocol $A$ deciding $2$-colorability such that, even if each vertex is given its local transcript of $A$, outputting a proper $2$-coloring requires $\Omega(n)$ additional rounds in the worst case (that is, on some $2$-colorable graph and identifier assignment). In other words, proper $2$-coloring is not $o(n)$-inevitable for $2$-colorability.\proofref{sec:distributed-coloring}
    \end{theorem}

    In fact, $\Omega(n)$ additional rounds are required on specific instances that $A$ decides in a single round.

    The central idea is that certain identifier assignments can help the vertices verify, in a constant number of rounds, that the input graph is a tree. Indeed, by the uniqueness of the identifiers, the vertex with the largest identifier on a cycle has at least two neighbors with strictly smaller identifiers. Every vertex can thus check, in one round, that it has at most one neighbor with a strictly smaller identifier; a vertex that fails the check explores the whole graph and decides $2$-colorability by itself. If every vertex passes this check, the graph has no cycles and is hence a tree; in particular, it is $2$-colorable. However, any protocol for $2$-coloring trees requires $\Omega(n)$ rounds in the worst case (that is, on some tree and identifier assignment). Making this argument precise requires some care, since the transcripts may reveal information about the identifiers; see the proof of \cref{thm:two-coloring-not-instance-wise-inevitable}.

    The above argument crucially exploits the fact that trees are $2$-colorable, so it suffices for the vertices to verify that the graph has no cycles. We show that this is not the only obstacle: proper $2$-coloring is not $o(n)$-inevitable even for deciding whether a cycle has even length, or whether a graph of minimum degree at least $2$ is bipartite (\cref{thm:two-coloring-cycles-min-degree-not-inevitable}). To show this, we use certain identifier assignments that let the vertices check locally that a cycle has even length, while $2$-coloring cycles with such identifier assignments still requires $\Omega(n)$ rounds.

    \begin{remark}
        The same idea works for every fixed $k\geq2$: a vertex accepts in one round if at most $k-1$ of its neighbors have smaller identifiers, since then coloring the vertices greedily in increasing order of identifiers gives a proper $k$-coloring. Hence, for every fixed $k\geq2$, proper $k$-coloring is not $o(n)$-inevitable for $k$-colorability (\cref{thm:k-coloring-not-instance-wise-inevitable}), which improves the $\Omega(\log n)$ bound above for $k\geq3$.
    \end{remark}

\begin{figure}[ht]
        \centering
        \begin{tikzpicture}[
                x=1cm,y=1cm,line width=0.5pt,
                vtx/.style={circle,fill=black,inner sep=1.2pt},
                pathvtx/.style={circle,draw=black,fill=white,inner sep=1.6pt},
                gadgetvtx/.style={circle,fill=black,inner sep=0.9pt},
                every node/.style={font=\small}
            ]
            \foreach \cx/\s in {0/1,11/-1} {
                    \begin{scope}[shift={(\cx,0)},xscale=\s]
                        \draw[fill=black!5] (0,0) ellipse (1.2 and 0.9);
                        \coordinate (e1) at (-0.75,0.3);
                        \coordinate (e2) at (-0.2,0.6);
                        \coordinate (e3) at (0.4,0.4);
                        \coordinate (e4) at (-0.7,-0.4);
                        \coordinate (e5) at (-0.05,-0.55);
                        \coordinate (e6) at (0.8,0);
                        \draw (e1)--(e2)--(e3)--(e6)--(e5)--(e4)--(e1)
                        (e1)--(e5) (e2)--(e5) (e2)--(e4) (e3)--(e5) (e1)--(e3);
                        \foreach \p in {e1,e2,e3,e4,e5,e6} {
                                \node[vtx] at (\p) {};
                            }
                        \node at (0,1.2) {endpoint graph};
                    \end{scope}
                }
            \draw (0.8,0)--(3.1,0) (3.9,0)--(7.1,0) (7.9,0)--(10.2,0);
            \node at (3.5,0) {$\cdots$};
            \node at (7.5,0) {$\cdots$};
            \node at (3.5,-0.6) {$\cdots$};
            \node at (7.5,-0.6) {$\cdots$};
            \foreach \x in {1.9,2.7,4.3,5.1,5.9,6.7,8.3,9.1} {
                    \draw (\x,0)--(\x,-0.45)
                    (\x-0.2,-0.85)--(\x,-0.45)--(\x+0.2,-0.85)
                    (\x,-0.45)--(\x,-0.9);
                    \foreach \gx/\gy in {0/-0.45,-0.2/-0.85,0/-0.9,0.2/-0.85} {
                            \node[gadgetvtx] at (\x+\gx,\gy) {};
                        }
                    \node[pathvtx] at (\x,0) {};
                }
            \node at (5.1,0.3) {$v$};
            \node at (5.5,0.85) {path of length $\Theta(n)$};
            \draw[dashed] (5.5,0.55)--(5.5,-1.15);
            \node at (5.5,-1.4) {cut};
            \node at (2.15,-1.4) {left part ($I_{j,L}$)};
            \node at (8.85,-1.4) {right part ($I_{j,R}$)};
        \end{tikzpicture}
        \caption{A graph in $\cL^{\mathrm{EQ}}$ (schematic). Two endpoint
            graphs of the same type are joined by a path of
            length $\Theta(n)$ (white vertices), and a gadget is attached to every
            vertex on the path. Every $O(\log n)$ consecutive gadgets encode the binary representation of $n$. The dashed line marks the cut used in the proof sketch,
            immediately to the right of the vertex $v$ on the path. For the graph $G_j$ in the sketch,
            $I_{j,L}$ and $I_{j,R}$ are the sets of identifiers to the left and right of the cut.}
        \label{fig:intro-endpoint-graph}
    \end{figure}
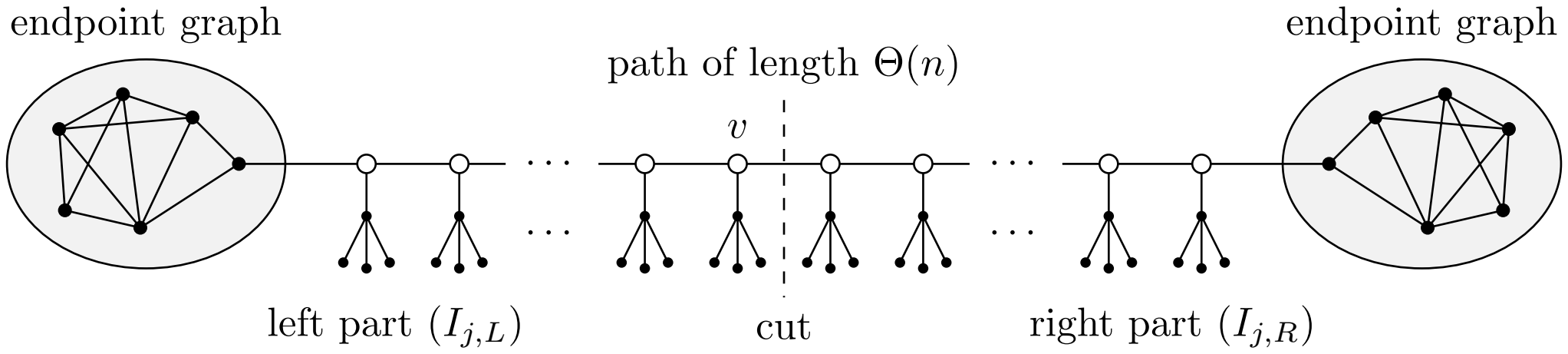

    \paragraph{A positive result.}
    Our positive example asks whether two distant parts of a graph of a
    prescribed form are isomorphic. Let $\cF_n$ be a family of isomorphism types (\emph{types}, for short)
    of $n$-vertex graphs. Roughly speaking, the language $\cL^{\mathrm{EQ}}$ consists of the graphs
    formed from two endpoint graphs of the same type in $\cF_n$, joined by a
    path of length linear in $n$ (see \cref{fig:intro-endpoint-graph}). Gadgets attached to the path let its vertices compute the value of $n$ locally (see
    \cref{sec:distributed-endpoints} for details). The total number of vertices is
$N=\Theta(n)$. The decision problem, which we call \emph{endpoint equality}, is membership in $\cL^{\mathrm{EQ}}$.

    We consider two distributed search relations on the graphs in $\cL^{\mathrm{EQ}}$. In \emph{endpoint
        recovery}, each vertex on the path must output the common endpoint type. In
    \emph{endpoint avoidance}, each vertex on the path must output a type in $\cF_n$ other
    than the common endpoint type. Different vertices on the path may output different
    types.

    We show that for a suitable family, endpoint avoidance is $O(\log N)$-inevitable, whereas
    endpoint recovery is not $o(N)$-inevitable. Without the transcript of a
    decision protocol, there does not exist a deterministic protocol that solves
    endpoint avoidance within $o(N)$ rounds. In other words, every decision protocol
    makes avoidance substantially easier, while there exists a decision protocol that leaves
    recovery difficult on some instance.

    We now sketch the proof that endpoint avoidance is $O(\log N)$-inevitable; the full proofs of both results are in \cref{sec:distributed-endpoints}. Fix a protocol $A$ deciding $\cL^{\mathrm{EQ}}$, and
    consider a vertex on the path with local transcript $\tau$. Call an endpoint type
$T\in\cF_n$ \emph{consistent} with $\tau$ if some accepting execution of $A$
    on a graph in $\cL^{\mathrm{EQ}}$ with endpoint type $T$ gives transcript $\tau$ to a vertex
    on the path. To solve
    endpoint avoidance, it suffices to output a type in $\cF_n$ that is not consistent with $\tau$.

    We will show, by a gluing argument, that at most $2^{O(N)}$ endpoint types are consistent
    with $\tau$. Let $T_1,\ldots,T_m$ be the endpoint types consistent with $\tau$. For each $j$, since $T_j$ is consistent with $\tau$, there exist
    a graph $G_j\in\cL^{\mathrm{EQ}}$ with endpoint type $T_j$ and an accepting execution of $A$ on
$G_j$ that gives the transcript $\tau$ to a vertex $v$ on the path. Cut $G_j$ immediately to the right
    of $v$ (see \cref{fig:intro-endpoint-graph}). Let $I_{j,L}$ and $I_{j,R}$ be the sets of identifiers to
    the left and right of the cut in $G_j$, respectively. Each set has size at most $N$, and the two
    sets are disjoint because identifiers are unique within each graph.

    Suppose that $I_{j,L}\cap I_{k,R}=\varnothing$ for some $j\neq k$. Then the left part
    of $G_j$ can be joined to the right part of $G_k$ without duplicating any
    of the identifiers. In both $G_j$ and $G_k$, the vertex immediately to the left of the cut has transcript $\tau$, so the
    messages crossing the cut are the same as in the original executions.\footnote{This
        sketch omits two details. In the full proof in \cref{sec:distributed-endpoints},
        we glue two executions only when the vertices immediately to the left of the cut occupy the same position
        on the path and use the same ports toward the left, the right, and the
        gadget. We bound the consistent types separately for each of the $O(N)$
        choices of position and ports, and the union over these choices satisfies
        the same bound.}
    Every vertex therefore proceeds exactly as in its original execution and
    accepts. However, the glued graph has distinct endpoint types $T_j$ and $T_k$, contradicting the
    correctness of $A$. Hence, the identifier sets must satisfy
    \begin{equation*}
        I_{j,L}\cap I_{j,R}=\varnothing\quad\text{for every }j,
        \qquad
        I_{j,L}\cap I_{k,R}\neq\varnothing\quad\text{for }j\neq k.
    \end{equation*}
    Bollob\'as's set-pairs inequality~\cite{Bollobas1965} bounds the number of pairs satisfying these
    conditions by $2^{O(N)}$ when each set has size at most $N$, so $m\leq2^{O(N)}$.\footnote{A simpler counting argument also suffices, with a worse bound: for $j\neq k$, $I_{j,L}$ intersects $I_{k,R}$ while $I_{k,L}$ does not, so the sets $I_{j,L}$ are distinct, and since each has size at most $N$ and the identifiers come from a range polynomial in $N$, we get $m\leq2^{O(N\log N)}$. Bollob\'as's inequality gives the tight bound: in the decision protocol we use for endpoint recovery, $2^{\Omega(N)}$ endpoint types are consistent with the same transcript.}
    Since $|\cF_n|=2^{\Theta(n^2)}=2^{\Theta(N^2)}$, there exists a type that is inconsistent with $\tau$ for all
    sufficiently large $N$. After reading the number $n$ from the gadgets in $O(\log N)$ additional rounds,
    the vertex can find and output such a type by local computation. In particular, if the vertices are given the number $n$ in advance, they need no additional rounds at all.

    Endpoint recovery behaves differently, and the intuition comes from a one-time
    pad.
    Consider the equality problem in communication complexity, with a third party, Charlie,
    who observes the communication between Alice and Bob. On equal inputs, every deterministic protocol for
    equality reveals the common input to Charlie. If Alice and Bob share an
$n$-bit one-time pad unknown to Charlie, however, they can compare their
$n$-bit inputs without revealing them to Charlie.

    Identifiers can provide such a pad. Fix $n$ known pairs of identifiers, give
    Alice one identifier from each pair, and give Bob the other one. The
    identifiers Alice receives encode an $n$-bit string, and Bob can recover this
    string from the complementary identifiers he holds.

    In our construction, the endpoint graphs play the roles of Alice and Bob, and
    the path plays the role of Charlie. Each endpoint graph checks locally whether
    it holds one identifier from each of the known pairs. When both checks pass, the endpoint
    identifiers supply the pad, which the endpoints use to hide part of their
    common isomorphism type. This relies on the global uniqueness of the identifiers. The path delivers the messages exchanged between the endpoints without seeing
    the identifiers. Vertices near the middle of the path are at distance
$\Omega(N)$ from both endpoint graphs, and hence from the identifiers that form
    the pad. After the decision protocol ends, they therefore cannot learn the
    common endpoint type within $o(N)$ additional rounds.

    \subsection{Inevitability in Proof Systems}

    Consider proof systems and in particular {\em  interactive proof systems}, as introduced by Goldwasser, Micali, and Rackoff~\cite{GoldwasserMR89} (see \cite{AroraB09}). What happens to the notion of inevitability here?
    Does the proof that a witness exists imply that it is possible to obtain it from the transcript of the interaction?
    The answer to a large extent is no, given the work on zero-knowledge and witness hiding. And this is true even if we restrict ourselves to non-interactive protocols, essentially \emph{the good old} $\mathrm{NP}$. See Section~\ref{sec:intro-interactive-proofs}.

\section{Preliminaries}
\label{sec:preliminaries}

All input domains are finite. Logarithms are base two, and
$[m]=\{1,\ldots,m\}$. We identify a distribution $\cD$ on a finite set with the vector of its probabilities, and write $\cD(x)$ for the probability of an element $x$. The \emph{support} of $\cD$ is $\operatorname{supp}(\cD)=\{x:\cD(x)>0\}$.

\subsection{Communication protocols and search problems}
\label{commdeff}
We follow the definitions and notation in \cite{commbook2}.\footnote{We define $\pi(a,b)$ to be the transcript of $\pi$ on input $(a,b)$, rather than the output of $\pi$ on input $(a,b)$. We then define the output to be $\val(\pi(a,b))$.}
Let $A$ and $B$ be finite input domains. For most cases in this paper, $A=B=\{0,1\}^n$. Alice receives $a\in A$ and Bob receives $b\in B$. Let $f: A \times B \to \{0,1\}$.  Alice and Bob's goal is to determine the value of $f$ on their inputs, that is compute $f(a,b)$, while exchanging as few bits as possible.

\paragraph{
    Deterministic protocols.}
A deterministic protocol $\pi$ is one where Alice and Bob take turns sending  messages to each other, until they output the solution, $0$ or $1$ (we assume that the length in bits of the current message is determined by the past messages). The transcript of $\pi$, denoted by $\pi(a,b)$ is the sequence of bits sent between the players. The value of $\pi$ on $(a,b)$, denoted by $\val(\pi(a,b))$, is the value (0 or 1) output by the protocol. This value depends only on the transcript. We say that a protocol, $\pi$ \emph{solves} $f$ if for any $(a,b) \in A \times B$: $\val(\pi(a,b)) = f(a,b)$. More generally, for a function $f\colon A\times B\to C$ with an arbitrary range $C$, we say that $\pi$ \emph{computes} $f$ if $\val(\pi(a,b))=f(a,b)$ for every $(a,b)\in A\times B$. The \emph{cost} of a protocol $\pi$ on input $a,b$ is the total number of bits sent by the participants, that is the length of the transcript $\pi(a,b)$, which is denoted by $|\pi(a,b)|$. The cost of a protocol $\pi$ is the cost on the worst-case input, that is, $\max_{(a,b) \in A \times B} |\pi(a,b)|$.

\begin{definition}[Deterministic communication complexity]
    \label{def:deterministic-complexity}
    The deterministic communication complexity of $f$ is defined as
    \begin{equation*}
        D(f) = \min_{\pi \in \mathcal{P}}\max_{(a,b) \in A \times B} |\pi(a,b)|,
    \end{equation*}
    where $\mathcal{P}$ is the set of all deterministic protocols that solve $f$.
    Note that $D(f)$ is the cost of the best deterministic protocol, measured on the worst-case input.
\end{definition}

\paragraph{
    Nondeterminism in protocols.}
Let $\sigma \in \{0,1\}^*$ be an advice string known to both Alice and Bob. As before, a protocol with advice is one where Alice and Bob alternate sending  messages to each other. The transcript of this protocol is denoted by $\pi(a,b,\sigma)$ and consists of the sequence of bits sent between the players. We say that a \emph{Nondeterministic} protocol $\pi$ solves a function $f$ if whenever $f(a,b) = 1$ then there exists an advice string $\sigma$, where $\val(\pi(a,b,\sigma)) = 1$, but if $f(a,b) = 0$ then for all advice strings $\sigma$, $\val(\pi(a,b,\sigma)) = 0$.

\begin{definition}[Nondeterministic communication complexity]
    \label{def:nondeterministic-complexity}
    Let $f:A\times B\to\{0,1\}$. The \emph{nondeterministic communication complexity} of $f$ is
    \begin{equation*}
        n(f)=\min_{s,\pi}\Bigl(
        s+\max_{\substack{(a,b)\in A\times B\\\sigma\in\{0,1\}^s}}
        |\pi(a,b,\sigma)|\Bigr),
    \end{equation*}
    where the minimum ranges over integers $s\geq 0$ and protocols $\pi$ with advice
    satisfying, for every $(a,b)\in A\times B$,
    \begin{equation*}
        f(a,b)=1\iff\exists\sigma\in\{0,1\}^s:\ \val(\pi(a,b,\sigma))=1.
    \end{equation*}
\end{definition}

\paragraph{Relations and search problems.}

Protocols in communication complexity are relevant for relations and search problems as well.
Let $W$ be a witness domain. A \emph{relation} is a set
$\cR \subseteq A\times B \times W$; if $(a,b,w)\in\cR$, we call $w$ a \emph{witness} of $(a,b)$.

For a nondeterministic protocol $\pi$, we call an advice string $\sigma$ with $\val(\pi(a,b,\sigma))=1$ a \emph{witness} of $(a,b)$; these are exactly the witnesses of $(a,b)$ in the relation $\cR_\pi=\{(a,b,\sigma):\val(\pi(a,b,\sigma))=1\}$.

The \emph{search problem} of $\cR$ asks, on input $(a,b)\in A\times B$, for a witness of $(a,b)$, or for a special symbol $\bot$ if $(a,b)$ has no witness.
A deterministic protocol $\pi$ \emph{solves} $\cR$ if its output $\val(\pi(a,b))\in W\cup\{\bot\}$ is a witness of $(a,b)$ whenever $(a,b)$ has a witness, and is $\bot$ otherwise.

\begingroup
Analogously, we define $D(\cR)$ as the minimum worst-case communication cost of a deterministic protocol solving $\cR$:
\begin{equation*}
    D(\cR)=\min_{\pi\in\mathcal P}\max_{(a,b)\in A\times B}|\pi(a,b)|,
\end{equation*}
where $\mathcal P$ is the set of all deterministic protocols solving $\cR$.
We call $D(\cR)$ the deterministic communication complexity of $\cR$.
\par
\endgroup

\paragraph{One-player output protocols and promises.}
So far, we have considered protocols where the output is determined as a function of the transcript, or the transcript and an advice string.

In some cases, we need to discuss protocols where only one player is required to produce an output. This also is a common convention; see, e.g., the discussions in \cite{commbook1} and \cite{KarchmerNSW94}. We call such protocols one-player output protocols.
Formally, each transcript (or transcript and advice string), designates a player to output. That player's output is a function of its input, the transcript, and potentially the advice string. We define $D_1(\cR)$, the deterministic one-player output communication complexity, analogously to $D(\cR)$.

We also consider problems where the players are promised that
$(a,b)\in P$ for some set $P\subseteq A\times B$, which need not
be a rectangle. Under this promise, correctness is required and communication cost is measured only on inputs in $P$.
We denote the corresponding complexities by $D(f|_P)$,
$D(\cR|_P)$, and $D_1(\cR|_P)$. Most often, $P=X\times Y$ is a rectangle, and we write $D(f|_{X\times Y})$ and $D(\cR|_{X\times Y})$.

\paragraph{Las Vegas protocols.}\phantomsection\label{par:las-vegas}
A \emph{Las Vegas protocol} (or \emph{zero-error protocol using private randomness}) for a function $f$ or a relation $\cR$ is a protocol in which each player may also use private randomness, whose output is determined by its transcript, and that on every input, with probability $1$, terminates and gives a correct output.
The cost of a Las Vegas protocol is its expected communication on the worst-case input.

\subsection{Rectangles and covers}
\label{sec:rectangles}

It is often useful to view these definitions through the \emph{communication matrix} of $f$.
Let $A$ be the set of Alice's possible inputs and $B$ the set of Bob's possible inputs. Define the matrix $M_f$ whose rows are
indexed by $a\in A$, columns are indexed by $b\in B$, and whose $(a,b)$ entry is $M_f(a,b)=f(a,b)$.

\paragraph{Rectangles arising from deterministic protocols.}
A set $R\subseteq A\times B$ is a \emph{(combinatorial) rectangle} if it can be written as
\[
    R = X\times Y
    \qquad\text{for some } X\subseteq A,\ Y\subseteq B.
\]

Fix a deterministic protocol $\pi$. For each \emph{possible transcript value} of $\pi$, consider
the set of inputs that induce that transcript. Concretely, let $(a_0,b_0)$ be any input pair and set
\[
    \tau = \pi(a_0,b_0).
\]
Define the corresponding set of inputs
\[
    R_{\tau} \;=\; \{(a,b)\in A\times B : \pi(a,b)=\pi(a_0,b_0)\}.
\]
Then $R_{\tau}$ is a rectangle.

\paragraph{Correctness means monochromatic rectangles.}
If $\pi$ solves $f$, then for every $(a,b)$ we have $\val(\pi(a,b))=f(a,b)$. In particular, for any fixed transcript value
$\tau=\pi(a_0,b_0)$ and any $(a,b)\in R_{\tau}$ we have $\pi(a,b)=\tau$, hence
\[
    f(a,b)=\val(\pi(a,b))=\val(\tau).
\]
Therefore $f$ is constant on $R_{\tau}$: each rectangle induced by a transcript is \emph{monochromatic} (all $0$'s or all $1$'s in
the communication matrix).
A rectangle contained in $f^{-1}(1)$ is called a \emph{$1$-rectangle}, or a \emph{monochromatic $1$-rectangle}; $0$-rectangles are defined analogously. If $\val(\tau)=1$, we call $R_\tau$ an \emph{accepting rectangle}; when $\pi$ solves $f$, every accepting rectangle is a $1$-rectangle.

If $\max_{a,b}|\pi(a,b)|\le c$, then there are at most $2^c$ possible transcript values. Since every input pair has exactly one transcript, the rectangles $R_\tau$ therefore partition $A\times B$ into at most $2^c$ monochromatic rectangles.

\paragraph{Nondeterminism as a cover by $1$-rectangles.}
Let $\pi$ be a protocol with advice strings $\sigma\in\{0,1\}^s$, as in \cref{def:nondeterministic-complexity}.
For each fixed $\sigma$, the protocol $\pi(\cdot,\cdot,\sigma)$ is deterministic, so for each of its transcripts $\tau$, the set
\[
    R_{\tau,\sigma}=\{(a,b)\in A\times B:\pi(a,b,\sigma)=\tau\}
\]
is a rectangle.

\begin{definition}[Cover]\label{def:cover}
    Let $S\subseteq A\times B$. A \emph{cover} of $S$ is any collection $\mathcal{C}$ of subsets of $A\times B$ such that
    \[
        S \subseteq \bigcup_{C\in\mathcal{C}} C.
    \]
    If every $C\in\mathcal{C}$ is a rectangle, we call $\mathcal{C}$ a \emph{rectangle cover}.
\end{definition}

\begin{definition}[$j$-cover]\label{def:j-cover}
    Let $f:A\times B\to\{0,1\}$ and $j\in\{0,1\}$. $\cC$ is a \emph{$j$-cover} of $f$ if it is a collection of monochromatic rectangles whose union equals $f^{-1}(j)$.
    Namely, $\cC$ is a cover of $f^{-1}(j)$ where none of the rectangles contain any $(1-j)$-inputs.
\end{definition}

Let $\mathcal{C}_\pi$ be the collection of all accepting rectangles induced by $\pi$:

\[
    \mathcal{C}_\pi \;:=\;
    \Bigl\{\, R_{\tau,\sigma}\;:\;
    \begin{aligned}[t]
         & \sigma \text{ is an advice string and } \exists (a,b)\in A\times B \\
         & \text{such that }\tau=\pi(a,b,\sigma)\text{ and }\val(\tau)=1
    \end{aligned}
    \Bigr\}.
\]

Then the non-deterministic correctness conditions for $\pi$ are equivalent to the pair of inclusions
\[
    f^{-1}(1)\ \subseteq\ \bigcup_{R\in\mathcal{C}_\pi} R
    \qquad\text{and}\qquad
    \bigcup_{R\in\mathcal{C}_\pi} R\ \subseteq\ f^{-1}(1).
\]
Equivalently, $\cC_\pi$ is a $1$-cover for $f$.

\begin{definition}[Rectangle cover number]
    \label{def:rectangle-cover-number}
    For $f\not\equiv 0$, let $\kappa(f)$ be the minimum size of a $1$-cover of $f$. We have:
    \begin{equation*}
        n(f)=\lceil\log_2\kappa(f)\rceil+O(1).
    \end{equation*}
\end{definition}

The characterization in
\cref{def:rectangle-cover-number}
follows from~\cite{KarchmerNSW94}.

\subsection{Nondeterminism with few witnesses}
\label{sec:few-witnesses}

\begin{definition}[Nondeterministic communication complexity with few witnesses]
    \label{def:few-witness-complexity}
    For an integer $k\geq 1$, define $n_k(f)$ by the same minimum as in
    \cref{def:nondeterministic-complexity}, restricted to protocols satisfying
    \begin{equation*}
        \bigl|\{\sigma\in\{0,1\}^s:\ \val(\pi(a,b,\sigma))=1\}\bigr|\leq k
    \end{equation*}
    for every $(a,b)\in A\times B$; that is, to protocols for which every input pair has at most $k$ witnesses.
    For $f\not\equiv 0$, let $\kappa_k(f)$ be the minimum size of a $1$-cover of $f$ in which every input lies in at most $k$ rectangles. We have\footnote{As in~\cite[Proposition~3]{KarchmerNSW94}, these bounds, and the bound in \cref{def:rectangle-cover-number}, follow by identifying the accepting advice strings of an input with the rectangles of a cover that contain it. The additive constants differ from those of~\cite{KarchmerNSW94} because of different conventions: there, one party computes the output at the end of the protocol, and the nondeterministic choices are made by the players during the protocol rather than given in advance as shared advice.}
    \begin{equation*}
        \lceil\log_2\kappa_k(f)\rceil\leq n_k(f)\leq\lceil\log_2\kappa_k(f)\rceil+2.
    \end{equation*}
\end{definition}

The classes $\mathrm{P}^{cc}$ and $\mathrm{NP}^{cc}$ consist of families of total decision problems with polylogarithmic deterministic and nondeterministic communication complexity, respectively, and $\mathrm{UP}^{cc}$ and $\mathrm{FewP}^{cc}$ additionally restrict the nondeterministic protocol to at most one and at most polylogarithmically many witnesses per input.
Aho, Ullman, and Yannakakis~\cite{AhoUY83} proved that $\mathrm{P}^{cc}=\mathrm{NP}^{cc}\cap\mathrm{coNP}^{cc}$, where $\mathrm{coNP}^{cc}$ consists of the complements of problems in $\mathrm{NP}^{cc}$, and Yannakakis~\cite{Yannakakis91} proved that $\mathrm{P}^{cc}=\mathrm{UP}^{cc}$.
Karchmer, Newman, Saks, and Wigderson~\cite{KarchmerNSW94} generalized this to $\mathrm{P}^{cc}=\mathrm{FewP}^{cc}$.

\subsection{Karchmer-Wigderson games}
\label{sec:kw-games}

We recall the Karchmer-Wigderson games and their connection to
formula depth~\cite{KWig88}, adapting the presentation to our notation.

Let $f:\{0,1\}^n\to\{0,1\}$ be a nonconstant Boolean function.
In the \emph{Karchmer-Wigderson game} for $f$, Alice receives
$x\in f^{-1}(1)$, Bob receives $y\in f^{-1}(0)$, and their goal is
to find an index $i\in[n]$ such that $x_i\neq y_i$.
The corresponding relation is
\begin{equation*}
    \KW_f=\{(x,y,i)\in f^{-1}(1)\times f^{-1}(0)\times[n]:x_i\neq y_i\}.
\end{equation*}

When $f$ is monotone, the \emph{monotone Karchmer-Wigderson game}
asks for an index $i$ such that $x_i=1$ and $y_i=0$.
Such an index exists by monotonicity. The corresponding relation is
\begin{equation*}
    \mKW_f=\{(x,y,i)\in f^{-1}(1)\times f^{-1}(0)\times[n]:x_i=1,\ y_i=0\}.
\end{equation*}

We view these relations as relations on $f^{-1}(1)\times f^{-1}(0)$.

Let $\Depth(f)$ denote the minimum depth of a Boolean formula computing
$f$, using fan-in-two AND and OR gates and literals at the leaves,
with negations allowed only in the literals.
For monotone $f$, let $\Depth_{\mathrm{mon}}(f)$ denote the corresponding
minimum restricted to monotone formulas.

Karchmer and Wigderson~\cite{KWig88} proved that
\begin{equation*}
    D(\KW_f)=\Depth(f),
\end{equation*}
and, when $f$ is monotone,
\begin{equation*}
    D(\mKW_f)=\Depth_{\mathrm{mon}}(f).
\end{equation*}
\section{Communication Complexity: Proofs and Extended Definitions}
\label{sec:communication}
\label{Chap: comm}
\DeclareRobustCommand{\restatedref}[1]{\hyperref[#1-restated]{\cref*{#1}}}

This section proves the communication complexity results of \cref{sec:intro-communication-results}. \Cref{sec:comm-definitions} extends the definition of inevitable knowledge and proves the rectangle characterization, \cref{sec:comm-positive} proves the positive results, \cref{sec:comm-negative} the negative results, and \cref{sec:input-recovery} treats input recovery and privacy.

\subsection{Definitions}
\label{sec:comm-definitions}

\paragraph{Inevitable knowledge for general functions.}

\cref{inevitable-kn} considers only a Boolean function $f$. We extend it to functions $f\colon A\times B\to C$ with an arbitrary range $C$, and let the allowed additional communication depend on the input:

\begin{definition}[Inevitable knowledge for general functions]
    \label{def:inevitable-general}
    Let $f:A\times B\to C$ be a function, let $\cR\subseteq A\times B\times W$ be a relation, and let $\alpha:A\times B\to\bbN\cup\{\infty\}$.
    We say that $\cR$ is \emph{$\alpha$-inevitable} for $f$ if for every deterministic protocol $\pi_f$ computing $f$, there exists a deterministic protocol $\pi_\cR$ such that for every input $(a,b)\in A\times B$ with $\alpha(a,b)<\infty$,
    \[
        (a,b,w)\in\cR \ \text{ if $(a,b)$ has an $\cR$-witness,}
        \qquad\text{and}\qquad
        w=\bot \ \text{ otherwise},
    \]
    where $w$ is defined as
    \[
        w \;=\; \val\bigl(\pi_\cR(a,b,\pi_f(a,b))\bigr),
    \]
    and moreover
    \[
        \bigl|\pi_\cR(a,b,\pi_f(a,b))\bigr|\leq\alpha(a,b).
    \]
    Inputs with $\alpha(a,b)=\infty$ impose no requirement.

    Analogously, we say that $\cR$ is \emph{$\alpha$-R-inevitable} for $f$ if $\pi_\cR$ is a zero-error protocol using private randomness, with an expected communication at most $\alpha(a,b)$ on inputs $(a,b)$ having $\alpha(a,b)<\infty$.
\end{definition}

Letting $\alpha$ depend on the input allows bounds such as the one in \cref{greater}, in which the communication required to find the longest common prefix of two numbers written in binary depends on its length.

We note that $\alpha$-inevitability in the sense of \cref{inevitable-kn} is a special case of this definition. This can be seen by setting $C=\{0,1\}$ with $\alpha(a,b)=\alpha$ on $f^{-1}(1)$ and $\alpha(a,b)=\infty$ on $f^{-1}(0)$.

We now define the inevitability of a function $g$ with respect to a function $f$ (rather than the inevitability of a \emph{relation} $\cR$ with respect to $f$). We need this to say, for example, that computing $a\cap b$ is inevitable for deciding whether $\langle a,b\rangle\leq s$ (\cref{thm:dp-inev-extended}).

\begin{definition}[Inevitability of a function]
    \label{def:inevitable-function}
    Let $f:A\times B\to C$ and $g:A\times B\to W$ be functions, and let
    \begin{equation*}
        \cR_g=\{(a,b,g(a,b)):(a,b)\in A\times B\}\subseteq A\times B\times W.
    \end{equation*}
    We say that $g$ is \emph{$\alpha$-inevitable} for $f$, or that computing $g$ is $\alpha$-inevitable for $f$, if $\cR_g$ is $\alpha$-inevitable for $f$.
\end{definition}

\paragraph{One-player inevitability.}

For input recovery (\cref{sec:input-recovery}), it suffices that one player learns the answer. We say that $\cR$ is \emph{one-player $\alpha$-inevitable} for $f$ if \cref{inevitable-kn} holds when $\pi_\cR$ is a one-player output protocol (\cref{commdeff}). The decision protocol $\pi_f$ is still an ordinary protocol, whose output is determined by its transcript.\footnote{Such a protocol costs at most one additional bit, since the player who knows the answer can send it. Allowing $\pi_f$ to be a one-player output protocol would make the notation cumbersome.}

\subsubsection{Proof of \texorpdfstring{\Cref{lem:rectangle-characterization}}{the Rectangle Characterization}}
\label{sec:proof-rectangle-characterization}
Most of our results in this section make use of the following lemma:

\phantomsection\label{lem:rectangle-characterization-restated}
\restateRectangleLemma*

\begin{proof}
    Assume $\max_{\emptyset\neq X\times Y\subseteq f^{-1}(1)} D\bigl(\cR|_{X\times Y}\bigr)\leq \alpha$. Consider any protocol $\pi$ for $f$, and any accepting transcript $\tau$. Let $R_\tau=X\times Y$ be its corresponding rectangle. By assumption, $D\bigl(\cR|_{X\times Y}\bigr)\leq \alpha$, hence, given $\tau$, Alice and Bob can execute a protocol of communication complexity $\leq \alpha$ for $\cR$.

    In the other direction, assume $\cR$ is $\alpha$-inevitable for $f$. Let $X\times Y\subseteq f^{-1}(1)$ be a rectangle. Consider the following  protocol $\pi$: Alice and Bob send bits indicating whether $a\in X$ and whether $b\in Y$, respectively. If both bits are $1$, they accept. Otherwise, they exchange their inputs and decide $f$. This protocol solves $f$ since $X\times Y\subseteq f^{-1}(1)$. Note that the transcript on any input pair in $X\times Y$ is $11$. By inevitability, there is a protocol $\pi_\cR$ that, given the advice $11$, outputs an $\cR$-witness on every input in $X\times Y$ using at most $\alpha$ bits. Consider the protocol $\pi_\cR'$ that runs $\pi_\cR$ with the constant string $11$ as its advice. It uses no advice and outputs an $\cR$-witness on every input in $X\times Y$ using at most $\alpha$ bits. Hence, $D\bigl(\cR|_{X\times Y}\bigr)\leq \alpha$.
\end{proof}

The same argument shows that the least $\alpha$ for which $\cR$ is one-player $\alpha$-inevitable for $f$ is
\begin{equation*}
    \max_{\emptyset\neq X\times Y\subseteq f^{-1}(1)}
    D_1\bigl(\cR|_{X\times Y}\bigr),
\end{equation*}
again taking the maximum over an empty set to be zero.

\subsubsection{Sampling and Las Vegas Decision Protocols}
\label{sec:sampling-las-vegas}

We define inevitable knowledge for protocols that sample a pair $(a,b)\in A\times B$ distributed according to a distribution $\cD$, and show that it is equivalent to inevitable knowledge for deciding membership in the support of $\cD$. We then show that extending the definition of inevitable knowledge by letting the protocol for the decision problem be a randomized zero-error protocol (a Las Vegas protocol) does not affect inevitability.

\begin{definition}[Sampling protocol]
    \label{def:sampling-protocol}
    Let $\cD$ be a distribution on $A\times B$. A \emph{sampling protocol} for $\cD$ is a protocol $\pi_\cD$ in which Alice and Bob have no inputs and use private randomness. It terminates with probability $1$, and at its end Alice outputs $a\in A$ and Bob outputs $b\in B$, such that $(a,b)$ is distributed according to $\cD$. Each player's output depends only on their own randomness and the transcript.
\end{definition}

\begin{definition}[Inevitable knowledge for sampling]
    \label{def:sampling-inevitable}
    Let $\cD$ be a distribution on $A\times B$, and let $\cR\subseteq A\times B\times W$ be a relation such that every $(a,b)\in\operatorname{supp}(\cD)$ has an $\cR$-witness.
    We say that $\cR$ is \emph{$\alpha$-inevitable for sampling $\cD$} if for every sampling protocol $\pi_\cD$ for $\cD$ there exists a deterministic protocol $\pi_\cR$ such that, with probability $1$, the transcript $\tau$ of $\pi_\cD$ and its output pair $(a,b)$ satisfy
    \[
        (a,b,w)\in\cR
    \]
    where $w$ is defined as
    \[
        w \;=\; \val\bigl(\pi_\cR(a,b,\tau)\bigr),
    \]
    and moreover
    \[
        \bigl|\pi_\cR(a,b,\tau)\bigr|\leq\alpha.
    \]
\end{definition}

\begin{theorem}
    \label{thm:sampling}
    Let $\cR$ and $\cD$ be as in \cref{def:sampling-inevitable}, and let $f$ be the indicator function of $\operatorname{supp}(\cD)$. Then $\cR$ is $\alpha$-inevitable for sampling $\cD$ if and only if $\cR$ is $\alpha$-inevitable for $f$.
\end{theorem}

\begin{proof}
    By \restatedref{lem:rectangle-characterization}, it suffices to show that $\cR$ is $\alpha$-inevitable for sampling $\cD$ if and only if $D(\cR|_{X\times Y})\leq\alpha$ for every nonempty rectangle $X\times Y\subseteq\operatorname{supp}(\cD)$. Since a sampling protocol has countably many transcripts and $A\times B$ is finite, the condition in \cref{def:sampling-inevitable} holds with probability $1$ if and only if it holds for every transcript $\tau$ and output pair $(a,b)$ that occur together with positive probability.

    Suppose first that $D(\cR|_{X\times Y})\leq\alpha$ for every nonempty rectangle $X\times Y\subseteq\operatorname{supp}(\cD)$. Fix a sampling protocol $\pi_\cD$ for $\cD$ and a transcript $\tau$ of it. Each player's messages and output depend only on their own randomness and the messages they receive. Hence, the probability that $\pi_\cD$ produces $\tau$ and outputs $(a,b)$ is $P_A(a)P_B(b)$, where $P_A(a)$ is the probability, over Alice's randomness, that her messages agree with $\tau$ and she outputs $a$, and $P_B(b)$ is defined analogously. So the output pairs produced together with $\tau$ with positive probability form a rectangle $X_\tau\times Y_\tau\subseteq\operatorname{supp}(\cD)$. By assumption, there exists a deterministic protocol that solves $\cR$ on $X_\tau\times Y_\tau$ using at most $\alpha$ bits. Given $\tau$, both players know $X_\tau\times Y_\tau$ and that $(a,b)\in X_\tau\times Y_\tau$, so they can run this protocol.

    Conversely, suppose that $\cR$ is $\alpha$-inevitable for sampling $\cD$, and let $X\times Y\subseteq\operatorname{supp}(\cD)$ be a nonempty rectangle. Let $U$ be the uniform distribution on $X\times Y$, and fix $0<\varepsilon<1$ such that $\cD(a,b)\geq\varepsilon U(a,b)$ for every $(a,b)\in A\times B$. Consider the following sampling protocol for $\cD$. Alice sends a bit that equals $1$ with probability $\varepsilon$. If the bit is $1$, Alice and Bob output independent uniform elements of $X$ and $Y$, respectively. Otherwise, Alice draws $(a,b)$ from $(\cD-\varepsilon U)/(1-\varepsilon)$ and sends $b$ to Bob, and Alice outputs $a$ and Bob outputs $b$. The output is distributed according to $\varepsilon U+(\cD-\varepsilon U)=\cD$, and every pair in $X\times Y$ is output together with the transcript $1$ with positive probability. Since $\cR$ is $\alpha$-inevitable for sampling $\cD$, there exists a deterministic protocol $\pi_\cR$ that satisfies \cref{def:sampling-inevitable} for this sampling protocol. Given the advice $1$, $\pi_\cR$ outputs an $\cR$-witness for every pair in $X\times Y$ using at most $\alpha$ bits, since otherwise the condition in \cref{def:sampling-inevitable} would fail with positive probability. Fixing the advice of $\pi_\cR$ to $1$ gives a deterministic protocol without advice that solves $\cR$ on $X\times Y$ using at most $\alpha$ bits, so $D(\cR|_{X\times Y})\leq\alpha$.
\end{proof}

\begin{definition}[Las Vegas inevitability]
    \label{def:las-vegas-inevitable}
    Let $f$ and $\cR$ be as in \cref{inevitable-kn}. We say that $\cR$ is \emph{Las Vegas $\alpha$-inevitable} for $f$ if for every Las Vegas protocol $\pi_f$ for $f$ there exists a deterministic protocol $\pi_\cR$ such that for every input $(a,b)\in f^{-1}(1)$, with probability $1$, the transcript $\tau$ of $\pi_f$ on $(a,b)$ satisfies
    \[
        (a,b,w)\in\cR
    \]
    where $w$ is defined as
    \[
        w \;=\; \val\bigl(\pi_\cR(a,b,\tau)\bigr),
    \]
    and moreover
    \[
        \bigl|\pi_\cR(a,b,\tau)\bigr|\leq\alpha.
    \]
\end{definition}

\begin{theorem}
    \label{thm:las-vegas}
    Let $f$ and $\cR$ be as in \cref{inevitable-kn}. Then $\cR$ is Las Vegas $\alpha$-inevitable for $f$ if and only if $\cR$ is $\alpha$-inevitable for $f$.
\end{theorem}

\begin{proof}
    Every deterministic protocol solving $f$ is a Las Vegas protocol for $f$, so Las Vegas $\alpha$-inevitability implies $\alpha$-inevitability.

    Conversely, suppose that $\cR$ is $\alpha$-inevitable for $f$. Fix a Las Vegas protocol $\pi_f$ for $f$ and an input $(a,b)\in f^{-1}(1)$. Since $\pi_f$ has countably many transcripts, it suffices to consider a transcript $\tau$ that $\pi_f$ produces on $(a,b)$ with positive probability. Each player's messages depend only on their input, their randomness and the messages they receive. Hence, for every input $(a',b')$, the probability that $\pi_f$ produces $\tau$ on $(a',b')$ is $p_A(a')\,p_B(b')$, where $p_A(a')$ is the probability, over Alice's randomness, that her messages agree with $\tau$ when her input is $a'$, and $p_B(b')$ is defined analogously. So the inputs on which $\pi_f$ produces $\tau$ with positive probability form a rectangle $X_\tau\times Y_\tau$, which contains $(a,b)$. Since $\pi_f$ has zero error, $\val(\tau)=1$ and $X_\tau\times Y_\tau\subseteq f^{-1}(1)$. By \restatedref{lem:rectangle-characterization}, there exists a deterministic protocol that solves $\cR$ on $X_\tau\times Y_\tau$ using at most $\alpha$ bits. Given $\tau$, both players know $X_\tau\times Y_\tau$ and that $(a,b)\in X_\tau\times Y_\tau$, so they can run this protocol.
\end{proof}

\subsection{Positive Results}
\label{sec:comm-positive}

Here we show that some natural problems in communication complexity are inevitable. We start by showing that finding the intersection is inevitable for deciding whether the dot product equals one (\cref{thm:dp-one}).

We then generalize this result in two ways. In \hyperref[thm:dp-inev-extended-restated]{Theorem~\ref*{thm:dp-inev-extended}}, we show that finding the entire intersection is inevitable for deciding whether the dot product is at most $s$. In \hyperref[thm:dp-inev-restated]{Theorem~\ref*{thm:dp-inev}}, we generalize \cref{thm:dp-one} by showing that finding at least one element of the intersection is inevitable for deciding whether the dot product is exactly $s$, and for large $s$, we improve the value of $\alpha$ using randomness.

\subsubsection{Proof of \texorpdfstring{\Cref{thm:dp-inev-extended}}{the Entire-Intersection Theorem}: Inevitability of Finding the Entire Intersection}
\label{sec:proof-dp-inev-extended}
Let $\Intersection=\{(a,b,i)\in\{0,1\}^n\times\{0,1\}^n\times[n]:a_i=b_i=1\}$ be the intersection relation, so that its witnesses on $(a,b)$ are the elements of $a\cap b$.
For $1\leq s\leq n$, we write $\DP_s$ and $\DP_{\leq s}$ for the decision problems of whether $\langle a,b\rangle=s$ and whether $\langle a,b\rangle\leq s$, respectively.
We begin by proving the following theorem as a warm-up for the proof of \cref{thm:dp-inev-extended}. It concerns the case in which the dot product is $1$.

\begin{theorem}
    \label{thm:dp-one}
    Let $n\geq 1$. Then $\Intersection$ is $O(\log^2 n)$-inevitable for $\DP_1$.
\end{theorem}

\begin{proof}
    Consider the transcript of any deterministic protocol that proves that the dot product of $a$ and $b$ is $1$. Let $S_a$ and $S_b$ be the sets of possible inputs for Alice and Bob respectively that are consistent with this transcript. We say that index $i$ is a \emph{possible solution} if there exists some $a \in S_a$ and $b \in S_b$ such that $a_i = b_i = 1$.

    Given two indices $j$ and $k$, we say that $j$ and $k$ are Alice-incompatible (and Bob-incompatible
    analogously) if for every $a \in S_a$ either $a_j =0$ or $a_k = 0$ (that is, they cannot both be 1). Notice that if Alice tells Bob that $a_j =1$ then both Alice and Bob can safely ignore index $k$ until the end of the protocol. The goal is to show that at every step either Alice or Bob has an index $j$ such that $a_j=1$ or $b_j=1$, and where $j$ is incompatible with at least half of the other indices. Whoever has such an index can announce it ($\log n$ bits), cutting the effective input size in half. This can be repeated logarithmically many times to find the intersection.

    The key observation is that for every pair $(j,k)$ the pair must be either Alice-incompatible or Bob-incompatible. This is because otherwise there would exist an $a \in S_a$ and $b\in S_b$ where $a_j = a_k =b_j = b_k = 1$, contradicting the proof that the dot product is 1.

    Furthermore, we know that there is some index $j$ such that $a_j = 1 = b_j$. For each $k \neq j$ it is true that $k$ is Alice-incompatible or Bob-incompatible with $j$. Thus, there exists an index ($j$) which is incompatible with at least half the indices for Alice or Bob. Note that Alice and Bob don't know what $j$ is, but the point is that there exists some index that is incompatible with at least half the elements for either Alice or Bob.

    Thus, the total number of bits needed is $O(\log^2 n)$ since there are $\log n$ stages, each one cutting the size of the input in half. In each stage, either Alice or Bob announces an index using $\log(n)$ bits.

\end{proof}

We now generalize this result to show that finding the entire intersection is inevitable for deciding whether the dot product is at most $s$.

\phantomsection\label{thm:dp-inev-extended-restated}
\restateDotProductAll*

\begin{proof}
    Consider the transcript $\tau$ of any deterministic protocol that proves that $\langle a,b\rangle\leq s$. Let $S_a \times S_b$ be the rectangle consisting of the inputs that are consistent with this transcript. We describe a deterministic protocol that outputs $a\cap b$ for every $(a,b)\in S_a\times S_b$. The protocol proceeds in stages, preserving as an invariant a set $H$ containing $a\cap b$, and an upper bound $r$ on $\langle a,b\rangle$. In each stage, one player announces a set of indices that lets both players discard roughly half (at least $(|H|-r)/2$) elements from $H$. If neither player can, they learn that the intersection is smaller than the current upper bound $r$ on its size, reduce it by $1$, and try again.

    \paragraph{The protocol.}
    We number the stages $i=1,2,\ldots$. At the beginning of stage $i$, let $S_a^{(i)}$ and $S_b^{(i)}$ be the sets of inputs of Alice and Bob that are consistent with the transcript so far, which consists of the given transcript $\tau$ followed by the messages of stages $1,\ldots,i-1$. The players also hold a set $H^{(i)}\subseteq[n]$ of \emph{candidates} and an integer $0\leq r^{(i)}\leq s$, both determined by the transcript so far. Initially $S_a^{(1)}=S_a$, $S_b^{(1)}=S_b$, $H^{(1)}=[n]$, and $r^{(1)}=s$.

    Given a set $T\subseteq H^{(i)}$ of size $r^{(i)}$ and an index $k\in H^{(i)}\setminus T$, we say that $k$ is Alice-incompatible with $T$ in stage $i$ (and Bob-incompatible analogously) if no $a\in S_a^{(i)}$ satisfies $T\cup\{k\}\subseteq a$ (for $r^{(i)}=1$ and $T=\{j\}$, this is exactly the incompatibility of $j$ and $k$ in the previous proof). Let $E_A^{(i)}(T)$ and $E_B^{(i)}(T)$ be the sets of indices in $H^{(i)}\setminus T$ that are Alice-incompatible and Bob-incompatible with $T$ in stage $i$, respectively. We say that $T$ is \emph{good} for Alice's input $a$ in stage $i$ if $T\subseteq a$ and $|E_A^{(i)}(T)|\geq(|H^{(i)}|-r^{(i)})/2$, that is, if at least half of the other candidates are Alice-incompatible with $T$. Goodness for Bob's input is defined analogously.

    Stage $i$ proceeds as follows. If $r^{(i)}=0$, the players output $\emptyset$. If $|H^{(i)}|\leq 2s$, Alice sends the set $a$ restricted to $H^{(i)}$, Bob does the same for $b$, and both output $a\cap b\cap H^{(i)}$ (this step uses $2|H^{(i)}|\leq 4s$ bits). Otherwise, $r^{(i)}\geq 1$ and $|H^{(i)}|>2s\geq 2r^{(i)}$. In this case, Alice sends a bit indicating whether some subset of $H^{(i)}$ of size exactly $r^{(i)}$ is good for her input. If so, she sends Bob the first such set $T$ in a fixed ordering of these subsets, and the players set $H^{(i+1)}=H^{(i)}\setminus E_A^{(i)}(T)$ and $r^{(i+1)}=r^{(i)}$. If not, Bob does the same with his input, using $E_B^{(i)}(T)$ instead. If neither player has a good set, the players set $H^{(i+1)}=H^{(i)}$ and $r^{(i+1)}=r^{(i)}-1$. Such a stage costs $O(s\log(1+n/s))$ bits.\footnote{Indeed, the cost is at most $2+\lceil\log\binom{|H^{(i)}|}{r^{(i)}}\rceil\leq 3+\log\binom{n}{s}=O(s\log(1+n/s))$ bits: at most two bits indicating whether a player has a good set, followed by the index of the announced set, if any. The middle inequality is due to $r^{(i)}\leq s<|H^{(i)}|/2$ and $|H^{(i)}|\leq n$.}

    Each stage in which neither player has a good set decreases $r^{(i)}$, so there are at most $s$ such stages. Each stage in which a player announces a set discards at least $(|H^{(i)}|-r^{(i)})/2\geq(|H^{(i)}|-s)/2$ candidates, so it at least halves $|H^{(i)}|-s$. As the protocol ends once $|H^{(i)}|\leq 2s$, that is, once $|H^{(i)}|-s\leq s$, and $|H^{(1)}|-s=n-s$, there are no such stages if $n\leq 2s$ and at most $\lceil\log((n-s)/s)\rceil$ of them otherwise. In total, the communication is hence at most $2s+4s+O(\log(1+n/s))\cdot O(s\log(1+n/s))=O(s\log^2(1+n/s))$ bits.\footnote{Explicitly, note that $\log(1+n/s)\geq 1$ since $n\geq s$. If $n\leq 2s$, the protocol ends at stage $1$ after at most $4s\leq 16s\log^2(1+n/s)$ bits. Otherwise $\log(1+n/s)\geq\log 3>\log e$, so $\lceil\log((n-s)/s)\rceil\leq\log(n/s)+1\leq 2\log(1+n/s)$, and each stage in which a player announces a set costs at most $3+\log\binom{n}{s}\leq 3+s\log(en/s)\leq 3+2s\log(1+n/s)$ bits. The total communication is therefore at most $2s+4s+2\log(1+n/s)\bigl(3+2s\log(1+n/s)\bigr)\leq 16s\log^2(1+n/s)$. In particular, the constant in the $O(\cdot)$ is independent of $n$ and $s$.}

    \paragraph{Correctness.}
    We show that every stage $i$ satisfies the invariant
    \begin{equation*}
        a\cap b\subseteq H^{(i)}
        \quad\text{and}\quad
        |a\cap b|\leq r^{(i)}
        \qquad\text{for every }a\in S_a^{(i)}\text{ and }b\in S_b^{(i)}
    \end{equation*}
    via induction.
    The invariant holds at stage $1$ because the transcript proves that $\langle a,b\rangle\leq s$. Supposing that the invariant holds at stage $i$, we now show that it holds at stage $i+1$.

    To begin with, note that $S_a^{(i+1)}\times S_b^{(i+1)}\subseteq S_a^{(i)}\times S_b^{(i)}$ by definition, since every input consistent with the transcript after stage $i$ is also consistent with it before stage $i$. For the same reason every $a\in S_a^{(i+1)}$ and $b\in S_b^{(i+1)}$ satisfy $a\cap b\subseteq H^{(i)}$ and $|a\cap b|\leq r^{(i)}$. It remains to show that these conditions also hold for $H^{(i+1)}$ and $r^{(i+1)}$.

    Firstly, we show every $a\in S_a^{(i+1)}$ and $b\in S_b^{(i+1)}$ satisfy $a\cap b\subseteq H^{(i+1)}$. If neither player announces a set, this holds trivially as $H^{(i+1)}=H^{(i)}$ by the definition of the protocol. If Alice announces a set $T$, then every $a\in S_a^{(i+1)}$ contains $T$. As $a\in S_a^{(i)}$, $a$ contains no index $k\in E_A^{(i)}(T)$, otherwise $T\cup\{k\}\subseteq a$, contradicting that $k$ is Alice-incompatible with $T$. Hence, $a\cap b\subseteq H^{(i)}\setminus E_A^{(i)}(T)=H^{(i+1)}$. The case in which Bob announces $T$ is symmetric.

    Secondly, we show that every $a\in S_a^{(i+1)}$ and $b\in S_b^{(i+1)}$ satisfy $|a\cap b|\leq r^{(i+1)}$. If any player has a good set, one of them announces it, and this holds trivially as $r^{(i+1)}=r^{(i)}$. The key observation handles the remaining case, in which neither player has a good set, and we set $r^{(i+1)}=r^{(i)}-1$. In this case, we need to show that $|a\cap b|\leq r^{(i)}-1$. Suppose, toward a contradiction, that we have $a\in S_a^{(i+1)}$ and $b\in S_b^{(i+1)}$ with $|a\cap b|=r^{(i)}$, and let $J=a\cap b$. By the invariant at stage $i$, $J$ is a subset of $H^{(i)}$. Every index $k\in H^{(i)}\setminus J$ is Alice-incompatible or Bob-incompatible with $J$ in stage $i$. Otherwise, there would exist an $a'\in S_a^{(i)}$ and $b'\in S_b^{(i)}$ with $J\cup\{k\}\subseteq a'\cap b'$, so that $|a'\cap b'|\geq r^{(i)}+1$, contradicting the invariant. Therefore, $|E_A^{(i)}(J)|+|E_B^{(i)}(J)|\geq|H^{(i)}\setminus J|=|H^{(i)}|-r^{(i)}$, hence $J$ is either good for $a$ or for $b$ in stage $i$, a contradiction. Note that Alice and Bob don't know $J$; the point is only that a good set exists.

    Finally, we show that the output is correct. If the protocol ends at stage $i$ because $r^{(i)}=0$, the invariant gives $|a\cap b|\leq 0$, so $a\cap b=\emptyset$. If it ends because $|H^{(i)}|\leq 2s$, the output $a\cap b\cap H^{(i)}$ equals $a\cap b$ since $a\cap b\subseteq H^{(i)}$ by the invariant.

\end{proof}

We note here that if $s=1$, the theorem is tight up to factors polylogarithmic in $\log n$, and that for large $s$, it is easy to show tightness up to a factor of $ O(\log n)$. See \cref{sec:tightness} for further details.

\subsubsection{Proof of \texorpdfstring{\Cref{thm:dp-inev}}{the Intersection Theorem}: Inevitability of Finding an Intersection}
\label{sec:proof-dp-inev}
Next, we show that finding a single element of the intersection is inevitable for deciding whether the dot product equals $s$.

\phantomsection\label{thm:dp-inev-restated}
\restateDotProduct*

The term $s\log^2(1+n/s)$ of the minimum is immediate from \restatedref{thm:dp-inev-extended}: every rectangle contained in $\DP_s^{-1}(1)$ is also contained in $\DP_{\leq s}^{-1}(1)$, so by \restatedref{lem:rectangle-characterization}, the players can find all of $a\cap b$, and in particular an element of it, using $O(s\log^2(1+n/s))$ bits.

For larger values of $s$, we use pairwise-independent sampling to reduce the communication. If the dot product is at least $s$, sampling $O(n/s)$ pairwise independent indices hits an intersection element with constant probability. Alice sends an $O(\log n)$-bit seed specifying the sampled indices (for example, the seed of a function $h:[n]\to[n]$ chosen from a pairwise independent family, which specifies the indices $h(1),\ldots,h(\lceil n/s\rceil)$), followed by her bits at those indices. Bob then sends an intersecting index if one was found. Repeating (with fresh randomness) until a common index is found gives a zero-error protocol using private randomness and $O(n/s+\log n)$ expected bits of communication.

Choosing between the deterministic protocol and the sampling protocol gives expected communication
\begin{equation*}
    O\!\left(\min\left\{s\log^2(1+n/s),\;\frac{n}{s}+\log n\right\}\right).
\end{equation*}
If $s\leq\sqrt{n}/\log n$, the deterministic protocol uses $s\log^2(1+n/s)\leq s\log^2(1+n)=O(\sqrt{n}\log n)$ bits; otherwise, the sampling protocol uses $n/s+\log n=O(\sqrt{n}\log n)$ bits. This yields the claimed $O(\min\{\sqrt{n}\log n,\;s\log^2(1+n/s)\})$-R-inevitability.

\restateDotProductCompute*

\begin{proof}
    Let $\pi$ be a deterministic protocol that computes $\langle a,b\rangle$. For every $1\leq s\leq n$, let $\pi_s$ be the protocol that runs $\pi$ and accepts if and only if its output equals $s$. Then $\pi_s$ decides whether $\langle a,b\rangle=s$, and it has the same transcripts as $\pi$. By \restatedref{thm:dp-inev}, there exists a zero-error protocol $\pi_{\cR,s}$ using private randomness that, given $\pi_s(a,b)=\pi(a,b)$ as shared advice, outputs an element of $a\cap b$ on every input with $\langle a,b\rangle=s$, with expected communication $O(\sqrt{n}\log n)$, where the constant in the $O(\cdot)$ does not depend on $s$. Given $\tau=\pi(a,b)$, both players know $s=\val(\tau)=\langle a,b\rangle$. If $s=0$, they output $\bot$. Otherwise, they run $\pi_{\cR,s}$ with advice $\tau$.
\end{proof}

\subsubsection{Proof of \texorpdfstring{\Cref{thm:intro-few-witnesses-improved}}{the Few-Witness Theorem}: Counting the Witnesses of General Relations}
\label{sec:proof-few-witnesses-improved}
Next, we extend \hyperref[thm:dp-inev-extended-restated]{Theorems~\ref*{thm:dp-inev-extended}} and~\hyperref[thm:dp-inev-restated]{\ref*{thm:dp-inev}} from the intersection relation to general relations, where the number of witnesses plays the role of the dot product. Recall that $\cR\subseteq A\times B\times W$ and $W_{a,b}$ are as defined before \cref{thm:intro-few-witnesses-improved}.

\phantomsection\label{thm:intro-few-witnesses-improved-restated}
\restateFewWitnesses*

Let $\cR\subseteq A\times B\times W$ and $W_{a,b}$ be as defined before \cref{thm:intro-few-witnesses-improved}, and for $1\leq k\leq|W|$, let $f_{=k}$ and $f_{\leq k}$ be the decision problems of whether $|W_{a,b}|=k$ and whether $|W_{a,b}|\leq k$, respectively. We first prove the theorem for relations whose witnesses Alice and Bob can verify separately, and then reduce the general case to this one by appending a verification transcript to each witness.

\begin{definition}[Independently verifiable witnesses]
    \label{def:independently-verifiable}
    The relation $\cR$ has \emph{independently verifiable witnesses} if there exist functions $S_A:A\to 2^W$ and $S_B:B\to 2^W$ such that $W_{a,b}=S_A(a)\cap S_B(b)$ for every $(a,b)\in A\times B$.
\end{definition}

That is, $w$ is a witness for $(a,b)$ if and only if $w\in S_A(a)$, which Alice can check from $a$, and $w\in S_B(b)$, which Bob can check from $b$.

\begin{lemma}
    \label{lem:few-witnesses-indep}
    If $\cR$ has independently verifiable witnesses, then for every integer $1\leq k\leq|W|$, computing $W_{a,b}$ is $O\bigl(k\log^2(1+|W|/k)\bigr)$-inevitable for $f_{=k}$ and for $f_{\leq k}$.
\end{lemma}

\begin{proof}
    Identify $W$ with $[|W|]$, and let Alice and Bob replace their inputs $a$ and $b$ by the indicator vectors of $S_A(a)$ and $S_B(b)$. The dot product of these vectors is $|W_{a,b}|$, so the rectangle of any accepting transcript of a protocol for $f_{=k}$ or for $f_{\leq k}$ is mapped into a rectangle contained in $\DP_{\leq k}^{-1}(1)$. By \restatedref{lem:rectangle-characterization} and~\restatedref{thm:dp-inev-extended}, the players can then compute the intersection of the two vectors, which is $W_{a,b}$, using $O\bigl(k\log^2(1+|W|/k)\bigr)$ bits.
\end{proof}

\paragraph{Witnesses with interactive verification.}
Let $\Pi$ be the protocol in \restatedref{thm:intro-few-witnesses-improved}, which decides whether $(a,b,w)\in\cR$ given $w$ as shared advice, using at most $c$ bits.
Let
\begin{equation*}
    \widehat W=\bigl\{(w,\Pi(a,b,w)):w\in W,\ (a,b)\in A\times B\bigr\}
\end{equation*}
be the set of pairs $(w,\tau)$ such that $w\in W$ and $\tau$ is a transcript of $\Pi$ with advice $w$. Every $w\in W$ has at least one and at most $2^c$ transcripts, so $|W|\leq|\widehat W|\leq 2^c|W|$.
Let
\begin{equation*}
    \widehat{\cR}=\bigl\{(a,b,(w,\tau))\in A\times B\times\widehat W:\ \Pi(a,b,w)=\tau\text{ and }\val(\tau)=1\bigr\}.
\end{equation*}
Let $\widehat S_A(a)$ be the set of pairs $(w,\tau)\in\widehat W$ such that $\val(\tau)=1$ and Alice's messages in $\tau$ agree with $\Pi$ on input $a$ and advice $w$, and define $\widehat S_B(b)$ analogously. Then $(a,b,(w,\tau))\in\widehat{\cR}$ if and only if $(w,\tau)\in\widehat S_A(a)\cap\widehat S_B(b)$, so $\widehat{\cR}$ has independently verifiable witnesses.
The set of witnesses of $(a,b)$ in $\widehat{\cR}$ is
\begin{equation*}
    \widehat W_{a,b}=\{(w,\Pi(a,b,w)):w\in W_{a,b}\}.
\end{equation*}
In particular, $|\widehat W_{a,b}|=|W_{a,b}|$, and $W_{a,b}$ can be computed from $\widehat W_{a,b}$.

\begin{proof}[Proof of \restatedref{thm:intro-few-witnesses-improved}]
    For item~1, consider an accepting transcript $\tau$ of any protocol $\pi$ deciding whether $|W_{a,b}|\leq k$. Since $|\widehat W_{a,b}|=|W_{a,b}|$, any input $(a,b)$ consistent with the transcript $\tau$ also has $|\widehat W_{a,b}|\leq k$. In other words, $\pi$ is also a protocol deciding whether $|\widehat W_{a,b}|\leq k$. Hence, we can apply \cref{lem:few-witnesses-indep} with respect to  $\widehat{\cR}$ and $\widehat{W}$; its conditions hold, as $\widehat{\cR}$ has independently verifiable witnesses and $k\leq|W|\leq|\widehat W|$. The protocol given by the lemma computes $\widehat W_{a,b}$, which determines $W_{a,b}$, using $O\bigl(k\log^2(1+|\widehat W|/k)\bigr)=O\bigl(k(c+\log(1+|W|/k))^2\bigr)$ bits of communication, where the equality follows from $|\widehat W|\leq 2^c|W|$ and $\log(1+2^c|W|/k)\leq c+\log(1+|W|/k)$.
    For item~2, the first term of the minimum follows in the same way: \cref{lem:few-witnesses-indep} also holds for $f_{=k}$, so the players can compute $W_{a,b}$, which is nonempty when $|W_{a,b}|=k$, and output any of its elements.

    For the second term, we sample $O(|W|/k)$ elements of $W$ pairwise independently as in the proof of \restatedref{thm:dp-inev}, and verify each using $\Pi$ for a cost of $c$ bits, instead of sending the bits of the input directly. This gives a zero-error protocol with expected communication $O(c|W|/k+\log|W|)$. Running whichever of this protocol and the deterministic one has the smaller bound gives $O\bigl(\min\{k(c+\log(1+|W|/k))^2,\;c|W|/k+\log|W|\}\bigr)$.
\end{proof}

\subsubsection{Proof of \texorpdfstring{\Cref{cor:few-witness-simulation}}{the Simulation Corollary}: Nondeterministic Communication Complexity with Few Witnesses}
\label{sec:few-witness-tightness}
In this subsection, we show that our results on counting witnesses give a deterministic simulation of nondeterministic protocols with few witnesses. This gives a self-contained proof of the bounds of Karchmer, Newman, Saks, and Wigderson~\cite{KarchmerNSW94} and of Grolmusz and Tardos~\cite{GrolmuszT03}.

\phantomsection\label{cor:few-witness-simulation-restated}
\restateFewWitnessSimulation*

\begin{proof}[Proof of \restatedref{cor:few-witness-simulation}]
    By \cref{def:few-witness-complexity}, $f$ has a $1$-cover $\cC$ with at most $2^{n_k(f)}$ rectangles in which every input lies in at most $k$ rectangles. Consider the relation $\cR=\{(a,b,R):R\in\cC,\ (a,b)\in R\}$, whose witnesses for $(a,b)$ are the rectangles of $\cC$ containing it. This relation has independently verifiable witnesses: for a rectangle $R=X\times Y$ in $\cC$, Alice can check whether $a\in X$, and Bob can check whether $b\in Y$. Every input pair has at most $k$ witnesses. Hence, $f_{\leq k}$ is identically $1$ and can be decided without communication. If $k\leq|\cC|$, the conditions of \cref{lem:few-witnesses-indep} hold, and the players can find all rectangles of $\cC$ containing their input, and in particular compute $f$, using $O(k\log^2(1+|\cC|/k))$ bits, and $\log(1+|\cC|/k)\leq n_k(f)-\log k+1$ since $|\cC|\leq 2^{n_k(f)}$. For the case $k>|\cC|$, $D(f)\leq 2|\cC|\leq 2k$, since Alice and Bob can send, for each rectangle of $\cC$, whether their input is in it.
\end{proof}

\subsubsection{Tightness}
\label{sec:tightness}
For $k=1$, \restatedref{cor:few-witness-simulation} is tight up to a factor of $O(\log^3 n_1(f))$, as shown by G\"o\"os, Pitassi, and Watson, who construct Boolean functions $F$ with $D(F)=\Omega\bigl(n_1(F)^2/\log^3 n_1(F)\bigr)$~\cite[Theorem~1.2 and Section~4]{GoosPW18}. We derived \restatedref{cor:few-witness-simulation} from \cref{lem:few-witnesses-indep}, which follows from \restatedref{thm:dp-inev-extended}.

Improving \restatedref{thm:dp-inev-extended} for $s=1$ by a factor of $\omega(\log^3\log n)$, or \cref{lem:few-witnesses-indep} for $k=1$ by a factor of $\omega(\log^3\log|W|)$, would improve \restatedref{cor:few-witness-simulation} for $k=1$ to $D(f)=o\bigl(n_1(f)^2/\log^3 n_1(f)\bigr)$, which is impossible by the result above. Explicitly, this shows that in the regime $k=1$, \cref{lem:few-witnesses-indep} and item~1 of \restatedref{thm:intro-few-witnesses-improved} with $c=2$ are tight up to a factor of $O(\log^3\log|W|)$, and \restatedref{thm:dp-inev-extended} for $s=1$ is tight up to a factor of $O(\log^3\log n)$.

For larger $k$, G\"o\"os, Pitassi, and Watson remark that the bound $O\bigl(k\,n_k(f)^2\bigr)$ of Grolmusz and Tardos~\cite[Theorem~5]{GrolmuszT03} ``can be shown to be tight''~\cite[Section~4]{GoosPW18}, which would apply to our bounds similarly. For completeness, we show that for every $s\leq n$, \restatedref{thm:dp-inev-extended} is tight up to a factor of $O(\log(1+n/s))=O(\log n)$. Indeed, for $s\leq n/2$ consider the rectangle $X\times Y$ with $X=\{1^n\}$ and $Y=\{b\in\{0,1\}^n:|b|=s\}$, which is contained in $\DP_s^{-1}(1)\subseteq\DP_{\leq s}^{-1}(1)$. On it, $a\cap b=b$ takes $\binom{n}{s}$ distinct values, so computing it requires at least $\log\binom{n}{s}\geq s\log(n/s)=\Omega(s\log(1+n/s))$ bits. By \restatedref{lem:rectangle-characterization}, this suffices. For $s>n/2$, \restatedref{thm:dp-inev-extended} gives $O(s)=O(n)$ bits, and this is tight up to a constant factor: the same argument with $Y=\{b\in\{0,1\}^n:|b|=\lfloor n/2\rfloor\}$ shows that $\log\binom{n}{\lfloor n/2\rfloor}=\Omega(n)$ bits are necessary.

\subsubsection{Proof of \texorpdfstring{\Cref{greater}}{the Longest Common Prefix Theorem}: Inevitability of Finding the Longest Common Prefix}
\label{sec:proof-lcp}
\restateLCP*
Let $\tau$ be the transcript of any deterministic protocol proving that $a < b$. Let $S_a\times S_b$ be the set of all possible inputs for Alice and Bob consistent with $\tau$.

Let $M_a = \max(S_a)$ and let $M_b = \min(S_b)$.
Since every pair in $S_a\times S_b$ satisfies $a<b$, it must be that $a \le M_a < M_b \le b$.

Let $p$ be the length of the longest common prefix of $a$ and $b$. Let $i$ be the smallest index satisfying $a[i] = 0$ but $ M_b[i] = 1$  and let $j$ be the smallest index satisfying $b[j] = 1$ but $ M_a[j] = 0$. We first show that the divergence point of $a$ and $b$ is $\min \{i,j \}.$

\begin{claim}
    $\min \{i,j \} = p +1$
\end{claim}

\begin{proof}
    First we show that $\min(i, j) \ge p+1$. For any $t \le p$, the inputs match at that index ($a[t] = b[t]$) by definition of $p$. Together with $a\leq M_a < b$ and $a< M_b \leq b$, this gives  $a[t] = M_a[t] = M_b[t] = b[t]$ for $t\leq p$, hence we have $\min(i, j) \ge p+1$.

    Next we show that $\min(i, j) \le p+1$. At index $p+1$, we know $a[p+1]=0$ and $b[p+1]=1$. Given $a[p+1] \le M_a[p+1] \le M_b[p+1] \le b[p+1]$ (as $a,M_a,M_b,b$ agree in the first $p$ bits), the bits for $(M_a, M_b)$ at position $p+1$ must be $(0,0), (1,1),$ or $(0,1)$.

    \paragraph{Case 1: $(a[p+1], M_a[p+1], M_b[p+1], b[p+1]) = (0,0,0,1)$}
    In this case we have: $ b[p+1]=1, M_a[p+1]=0 \implies j = p+1 $

    \paragraph{Case 2: $(a[p+1], M_a[p+1], M_b[p+1], b[p+1]) = (0, 1, 1, 1)$}
    In this case we have: $a[p+1]=0, M_b[p+1]=1 \implies i = p+1$

    \paragraph{Case 3: $(a[p+1], M_a[p+1], M_b[p+1], b[p+1]) = (0, 0, 1, 1)$}
    In this case both conditions are met: $i = j = p+1$

\end{proof}

\paragraph{Defining the protocol.}
Note that $M_a$ and $M_b$ are known to both Alice and Bob, and thus Alice can compute $i$ and Bob can compute $j$.

Let $i[1]\cdots i[\ell_i]$ and $j[1]\cdots j[\ell_j]$ be the binary representations of $i$ and $j$. Alice and Bob proceed in rounds and alternately send the bits $i[1],j[1],i[2],j[2],\ldots$; once a player has no more bits, it announces that its number has ended instead. They stop after the first round in which a number ends. If only one number has ended, it is the smaller one; otherwise $\ell_i=\ell_j$, and both players learn $i$ and $j$. Hence, both players learn $\min\{i,j\}=p+1$. Since the smaller number has $\lceil\log(p+2)\rceil$ bits, this protocol uses $O(\log(p+2))$ bits. Both players output the first $p$ bits of $M_a$, which equal the longest common prefix of $a$ and $b$.

\begingroup
\subsection{Negative Results}
\label{sec:comm-negative}
In this subsection we show non-inevitability results.

\subsubsection{Proof of \texorpdfstring{\Cref{thm:nonempty-intersection-noninev}}{the Nonemptiness Theorem}: Finding an Intersection from Nonemptiness}
\label{sec:proof-nonempty}
Previously we have shown that finding an intersection is inevitable for showing that the dot product is equal to some value $s$. Thus it is natural to ask if this can be generalized to show that finding an intersection is inevitable for showing that an intersection exists (that is, that the dot product is positive). It turns out that this is false:
\restateNonempty*

\begin{proof}
    Let $\mathrm{Nonempty}(a,b)=1$ if and only if $a\cap b\neq\emptyset$. We show that $\Intersection$ is not $o(n)$-inevitable for $\mathrm{Nonempty}$. The idea is to observe that some of the monochromatic $1$-rectangles of $\mathrm{Nonempty}$ induce search problems equivalent to Karchmer-Wigderson games on monotone functions, where the goal is to find a coordinate on which Alice has $1$ and Bob has $0$. Choosing a monotone function $g$ of monotone depth $\Omega(n)$ makes this search problem require $\Omega(n)$ bits of communication. By \restatedref{lem:rectangle-characterization}, this implies the claim.

    In more detail, fix a monotone function $g:\{0,1\}^n\to\{0,1\}$ satisfying $\Depth_{\mathrm{mon}}(g)=\Omega(n)$. Such functions exist by a counting argument; see \cref{sec:monotone-depth}.
    We identify each vector $x\in\{0,1\}^n$ with the subset of $[n]$ corresponding to its $1$-entries.
    Notice that $a\cap b \neq \emptyset \iff a \nsubseteq \overline{b}$, and that if $g(a)=1$ and $g(\overline{b})=0$, the monotonicity of $g$ gives $a\nsubseteq \overline{b}$, thus $a\cap b \neq \emptyset$. Letting $A_g=g^{-1}(1)$ and $B_g=\{b\in\{0,1\}^n:g(\overline{b})=0\}$, we have $A_g\times B_g\subseteq \mathrm{Nonempty}^{-1}(1)$. Using \restatedref{lem:rectangle-characterization}, it suffices to show $D(\Intersection\rvert_{A_g\times B_g})=\Omega(n)$.

    Take any protocol $\Pi$ for $\Intersection\rvert_{A_g\times B_g}$ with communication complexity of $c$ bits. Consider the set $B_g'=\{\overline{b}:b\in B_g\}=g^{-1}(0)$. Construct the protocol $\Pi'$ for the $\mKW_g$ search problem from $\Pi$: on input $(a,b)$, Bob sets $b'=\overline{b}$ and then they execute $\Pi(a,b')$, for a total of $c$ bits of communication. By correctness of $\Pi$, it outputs some index $i$ with $a_i=b_i'=1$, hence $a_i=1$ and $b_i=0$, as required by $\mKW_g$. By the monotone Karchmer-Wigderson lower bound, $c\geq D(\mKW_g)\geq\Depth_{\mathrm{mon}}(g)=\Omega(n)$, as desired.

\end{proof}
\endgroup

\subsubsection{Proof of \texorpdfstring{\Cref{3}}{the Path Finding Theorem}: Non-Inevitability of Path Finding in Graphs}
\label{sec:proof-path-finding}
Next we consider whether finding a path from $S$ to $T$ in a DAG is inevitable for determining whether such a path exists, where Alice's and Bob's inputs are sets of edges.

Below is the formal theorem:

\begin{theorem}\label{thm:path-formal}
    Let $V$ be a vertex set with $|V|=n$, and let $S,T\in V$ be two specific vertices.
    Alice's input is a set $a\subseteq V\times V$ of directed edges, and Bob's input is a set $b\subseteq V\times V$ of directed edges, where $(u,v)$ denotes the edge $u\to v$. Let $G=(V,a\cup b)$ be the directed graph formed by the union of their edges.

    Let $\Reach(a,b)=1$ if and only if $G$ contains a directed path from $S$ to $T$, and let $\Path$ be the relation whose witnesses for
    $(a,b)$ are the directed $S\!\to\!T$ paths in $G$.

    Then $\Path$ is not $o(n)$-inevitable for $\Reach$. This remains true when $G$ is restricted to be a DAG.
\end{theorem}

\begin{proof}
    We consider a family of input graphs (all of which are DAGs) that form a $1$-rectangle $X\times Y$, and show that any protocol on the restricted input domain $X\times Y$ requires $\Omega(n)$ bits to extract a path. By \restatedref{lem:rectangle-characterization}, this implies that $\Path$ is not $o(n)$-inevitable for $\Reach$.

    Fix $t=\lfloor (n-2)/4\rfloor$. Consider the following pairwise disjoint sets of four vertices:
    \begin{equation*}
        C_k=\{v_{k,1},v_{k,2},v_{k,3},v_{k,4}\}\subseteq V \qquad (k\in[t]),
    \end{equation*}
    and two additional vertices $S,T\in V$, all distinct. Call the following \emph{bridge} edges:
    \begin{equation*}
        S\to v_{1,1},\qquad v_{k,2}\to v_{k+1,1}\ (k=1,\dots,t-1),\qquad v_{t,2}\to T
    \end{equation*}
    and let $F$ be the set of these edges.

    For each $k$, the edges within $C_k$ will form exactly one of the two ``forward paths'' for graphs induced by inputs in $X\times Y$:
    \begin{equation*}
        v_{k,1}\to v_{k,3}\to v_{k,2}
        \qquad\text{or}\qquad
        v_{k,1}\to v_{k,4}\to v_{k,2}.
    \end{equation*}

    Let the first be denoted by $E_k^{(1)}$ and the second by $E_k^{(2)}$.

    We now explicitly describe the restricted input sets $X$ and $Y$ of Alice and Bob. The bridge edges in $F$ are included in every input $a\in X$ of Alice. For each $k\in[t]$, if $k$ is odd (resp. even), Alice's (resp. Bob's) input contains either $E_k^{(1)}$ or $E_k^{(2)}$. Together with the bridge edges in $F$, these choices give a unique directed path from $S$ to $T$. Formally, taking

    \begin{equation*}
        X = \left\{F\cup\bigcup_{\substack{k\in[t] \\ k\text{ odd}}}
        E_k^{(i_k)} : i_k\in\{1,2\}\right\},
        \qquad
        Y = \left\{\bigcup_{\substack{k\in[t] \\ k\text{ even}}}
        E_k^{(i_k)} : i_k\in\{1,2\}\right\},
    \end{equation*}

    $X\times Y$ is a $1$-rectangle for $\Reach$. Every input pair in this rectangle admits a unique directed path from $S$ to $T$. Distinct input pairs differ, for at least one $k$, in whether
    the graph contains $E_k^{(1)}$ or $E_k^{(2)}$. Hence, their unique $S\!\to\!T$ paths are distinct.

    \paragraph{Extracting a path on $X\times Y$ requires $\Omega(n)$ bits.}
    Let $\pi_{\Path}$ be any deterministic protocol for $\Path$ on $X\times Y$. The unique $S\!\to\!T$ path in the graph determines the input of both Alice and Bob (as an edge outgoing from $v_{k,1}$ determines whether the appropriate player holds $E_k^{(1)}$ or $E_k^{(2)}$). There are $2^t$ such paths, and each transcript determines one output path. Hence, at least $t=\Omega(n)$ bits of communication are necessary.
\end{proof}

\subsection{Input Recovery and Privacy}
\label{sec:input-recovery}

We give the formal statements and proofs for the discussion of input recovery in \cref{sec:intro-communication-results}. Recall that input recovery is the search problem of the identity relation $\Id=\{(a,b,(a,b)):a\in A,\ b\in B\}$, in which the players recover the pair of inputs.

\subsubsection{Characterization of Inevitability of Input Recovery}

\begin{theorem}
    \label{characterization-theorem}

    Let $f:A\times B\to\{0,1\}$ be a decision problem, and let $\alpha$ be a nonnegative integer. $\Id$ is one-player $\alpha$-inevitable for $f$ if and only if
    \begin{equation*}
        \max_{\emptyset\neq X\times Y\subseteq f^{-1}(1)}
        \min\{|X|,|Y|\}\leq 2^\alpha,
    \end{equation*}
    where the maximum over an empty set is zero.
    Moreover, $\Id$ is $\alpha$-inevitable for $f$ if and only if
    \begin{equation*}
        \max_{\emptyset\neq X\times Y\subseteq f^{-1}(1)}
        \bigl(\lceil\log_2|X|\rceil+\lceil\log_2|Y|\rceil\bigr)\leq\alpha.
    \end{equation*}
\end{theorem}

\begin{proof}
    By the one-player version of \restatedref{lem:rectangle-characterization}, it suffices to show that,
    for every nonempty rectangle $X\times Y\subseteq f^{-1}(1)$,
    \begin{equation*}
        D_1\bigl(\Id|_{X\times Y}\bigr)
        =\left\lceil\log_2\min\{|X|,|Y|\}\right\rceil.
    \end{equation*}
    First, we show that $D_1(\Id|_{X\times Y})\leq\lceil\log_2\min\{|X|,|Y|\}\rceil$. Assume without loss of generality that
    $|X|\leq|Y|$. Alice sends the index of her input in $X$
    using $\lceil\log_2|X|\rceil$ bits, allowing Bob to recover
    both inputs.

    Conversely, we show that every protocol for $\Id$ on $X\times Y$ uses at least $\lceil\log_2\min\{|X|,|Y|\}\rceil$ bits. Let $\Pi$ be a deterministic protocol using at
    most $c$ bits on $X\times Y$, in which the player designated
    by the transcript outputs both inputs.
    Each transcript determines a rectangle
    $X'\times Y'\subseteq X\times Y$.
    If Alice is designated to output, correctness requires $|Y'|=1$;
    if Bob is designated to output, it requires $|X'|=1$.
    Each such rectangle therefore contains at most $\max\{|X|,|Y|\}$
    input pairs, so the number of transcripts is at least
    \begin{equation*}
        \frac{|X||Y|}{\max\{|X|,|Y|\}}
        =\min\{|X|,|Y|\}.
    \end{equation*}
    Since there are at most $2^c$ transcripts,
    $c\geq\left\lceil\log_2\min\{|X|,|Y|\}\right\rceil$, as required.

    The proof for ordinary (not one-player) $\alpha$-inevitability is similar. On a monochromatic $1$-rectangle $X\times Y$, the players can exchange the indices of their inputs within $X$ and $Y$ using $\lceil\log_2|X|\rceil+\lceil\log_2|Y|\rceil$ bits. Conversely, to show that $\lceil\log_2|X|\rceil+\lceil\log_2|Y|\rceil$ bits are necessary, construct a transcript bit by bit: for each bit
    sent, append either $0$ or $1$ so that at least half of the
    sender's remaining possible inputs remain consistent with
    the transcript. The resulting transcript must contain
    at least $\lceil\log_2|X|\rceil$ bits from Alice and
    $\lceil\log_2|Y|\rceil$ bits from Bob to determine both inputs.
\end{proof}

\subsubsection{Examples of decision problems for which \texorpdfstring{$\Id$ is one-player $\alpha$-inevitable}{Id is one-player alpha-inevitable}}
\paragraph{Hamming distance one.}
As a first example, consider proving that two binary strings in $\{0,1\}^n$ have Hamming distance one.
Any two distinct binary strings have at most two common neighbors.
Hence, every accepting rectangle has a side of size at most two.
By \cref{characterization-theorem}, one bit suffices for one-player input recovery. With only the promise, $\Theta(\log n)$ bits are necessary and sufficient: the players can locate the differing coordinate by binary search, exchanging the parities of their inputs on half of the remaining coordinates in each step. For the lower bound, consider a one-player output protocol that recovers each of the $n2^n$ input pairs at Hamming distance one. On each such input pair, the transcript together with the input of the player it designates determines the input pair. Hence, each transcript occurs on at most $2^n$ input pairs. Thus the protocol has at least $n$ transcripts, and it uses at least $\log n$ bits.

\paragraph{Point--polynomial incidence.}
Another example is incidence between points and polynomials.
Fix $n\geq2$ and $k\in\{0,1,\dots,n\}$, and let
\[
    Q=2^n,
    \qquad
    F=\bbF_Q,
    \qquad
    d=2^k.
\]
Fix an $n$-bit encoding of the elements of $F$.  Alice receives
\[
    a=(a_0,\ldots,a_d)\in F^{d+1},
\]
which defines the polynomial
\[
    P_a(T)=\sum_{j=0}^d a_jT^j,
\]
and Bob receives $(u,v)\in F^2$.

The decision problem is incidence:
\[
    \Inc(a,(u,v))=1
    \quad\Longleftrightarrow\quad
    v=P_a(u).
\]

The corresponding search problem is one-player input recovery, $\Id$.

\begin{theorem}
    \label{thm:polynomial}

    For every $n\geq2$ and $k\in\{0,1,\dots,n\}$, $\Id$ is one-player $k$-inevitable for $\Inc$ and, for $k\geq1$, is not one-player $(k-1)$-inevitable.
\end{theorem}

In particular, deciding whether a point $(u,v)$ lies on the graph of a linear polynomial reveals one of the inputs to the other party without any further communication.
\begin{proof}
    Fix any nonempty rectangle $X\times Y\subseteq \Inc^{-1}(1)$.  If $X$ contains two distinct
    polynomials $P,P'$, then every point in $Y$ is a common graph point of
    $P$ and $P'$.  Since $P-P'$ is a nonzero polynomial of degree at most
    $d$, it has at most $d$ roots.  Moreover, $Y$ contains at most one point
    with any fixed first coordinate.  Consequently,
    \[
        \abs X=1
        \qquad\text{or}\qquad
        \abs Y\leq d.
    \]
    Hence, the maximum of the minimum side length of any rectangle $X\times Y \subseteq \Inc^{-1}(1)$ is at most $d=2^k$, and thus $\Id$ is one-player $k$-inevitable for $\Inc$.
    For $k\geq1$, it is not one-player $(k-1)$-inevitable: fix any $S\subseteq F$ of size
    $d$ and consider
    \[
        H(T)=\prod_{u\in S}(T-u),
        \qquad
        X_*=\{cH:c\in F\},
        \qquad
        Y_*=\{(u,0):u\in S\}.
    \]
    $H$ is a polynomial of degree $d$, and every pair in
    $X_*\times Y_*$ is incident. Therefore, $X_*\times Y_*\subseteq \Inc^{-1}(1)$. We have $\abs{X_*}=Q\geq d$ and $\abs{Y_*}=d$. Since $d=2^k$, \cref{characterization-theorem} implies that $\Id$ is not one-player $(k-1)$-inevitable for $\Inc$.
\end{proof}

Without a decision transcript, one-player input recovery under the
incidence promise requires exactly $n$ bits. Consider a one-player output protocol that recovers each of the $Q^{d+2}$ incident input pairs. As before, the transcript together with the input of the player it designates determines the input pair. Alice has $Q^{d+1}$ possible inputs and Bob has $Q^2$, so each transcript occurs on at most $\max\{Q^{d+1},Q^2\}=Q^{d+1}$ incident input pairs. Thus the protocol has at least $Q$ transcripts, and it uses at least $n$ bits.
Conversely, Bob sends $u$, and Alice computes $v=P_a(u)$, which requires $n$ bits.

\subsubsection{Relation to privacy in communication complexity}
\label{sec:privacy-related}

Chor and Kushilevitz~\cite{ChorK91} characterize exactly when a  Boolean function
has a two-party protocol with perfect information-theoretic privacy against an
honest-but-curious adversary: such a protocol exists if and only if
$f(a,b)=g(a)\oplus h(b)$ for Boolean functions $g$ and $h$.
Perfect information-theoretic privacy
is in the real/ideal paradigm sense: each party's view can be perfectly
simulated from its own input and the function
value. Feigenbaum, Jaggard, and Schapira~\cite{FeigenbaumJS14} study
approximation to this ideal through privacy-approximation ratios (PARs).

Our input-recovery results are closely related to subjective privacy-approximation
ratios. Let $\pi$ be a deterministic protocol computing $f$, and let
$\tau=\pi(a,b)$ determine the rectangle $R_\tau=X\times Y$. Write $z=f(a,b)$,
and define
\begin{equation*}
    A_{b,z}=\{a'\in A:f(a',b)=z\},
    \qquad
    B_{a,z}=\{b'\in B:f(a,b')=z\}.
\end{equation*}
Given only her input and the function value, Alice considers every input in
$B_{a,z}$ possible for Bob. After observing the transcript, her remaining
possibilities are exactly $Y$. Similarly, Bob's possibilities for Alice's
input shrink from $A_{b,z}$ to $X$. The pointwise subjective privacy-approximation ratio
is defined by
\begin{equation*}
    \rho_\pi(a,b)=
    \max\left\{
    \frac{|B_{a,z}|}{|Y|},
    \frac{|A_{b,z}|}{|X|}
    \right\}.
\end{equation*}
The worst-case subjective PAR of $f$ minimizes, over correct protocols, the
maximum of this ratio over inputs~\cite{FeigenbaumJS14}.

Our characterization in \cref{characterization-theorem} uses the same sets of possible inputs, $X$ and $Y$: one-player input
recovery is $\alpha$-inevitable precisely when $\min\{|X|,|Y|\}\leq 2^\alpha$
for every accepting transcript of every correct deterministic protocol. Thus,
PAR measures the relative reduction in the number of possibilities, whereas
input-recovery inevitability bounds the number remaining and hence the additional
communication needed for recovery. The quantifiers over the inputs also differ: a
worst-case PAR lower bound guarantees substantial privacy ``leakage'' on some input
of every protocol; our guarantee applies on all (accepting) inputs.

Feigenbaum, Jaggard, and Schapira also define objective PARs (which relate
similarly to ordinary $\alpha$-inevitability of input recovery) and establish
upper and lower bounds for problems including Yao's millionaires problem,
second-price auctions, set disjointness, and set intersection.

\section{Inevitable Knowledge in Distributed Computing}
\label{sec:distributed}

So far, we have discussed the notion of inevitable knowledge in the context of communication complexity. However, the general motivation of the definition can be applied to various additional settings. A case of particular interest is distributed computing: a distributed decision protocol is executed, and leaves each vertex with the transcript of its own computation and communication. After its decision, on a yes-instance, how many additional rounds suffice for the vertices to produce an output labeling?

We use the \emph{LOCAL model}. Using the definitions in \cref{sec:local-model}, we define the notion of inevitable knowledge and explore how it applies to classical problems in distributed computing. Surprisingly, some natural problems that seem at first glance to be inevitable are not, and the phenomenon is tied closely to the symmetry breaking (unique identifiers) of the vertices.

\subsection{Distributed Graph Algorithms and the LOCAL Model}
\label{sec:local-model}
We focus on the \emph{LOCAL model} of distributed computing, originally introduced by Linial~\cite{Linial87}. In this model, a network of processors is modeled by a graph; each processor has a unique identifier and unbounded computational power. Together, they attempt to decide some property of the graph, or find a witness labeling to some relation defined on it. The chief resource this model is concerned with is the number of rounds a protocol takes, which governs the \emph{locality} of it: in $r$ rounds, a vertex can only communicate with vertices at distance at most $r$ from it. We give the formal definitions below; for a complete treatment of the model and distributed graph algorithms in general, see \cite{distributedbook}.

We focus on this model because it is a very natural and simple way to quantify what it means for a computational problem to be decided in a local fashion, and if so, how local. It is well studied and understood, and thus a good starting point for exploring the notion of inevitable knowledge in distributed computing.

We use the LOCAL model as defined by Peleg~\cite{distributedbook}, and decision problems as defined by Fraigniaud, Korman, and Peleg~\cite{FraigniaudKP13}.

\paragraph{Graph and Communication.}
The communication graph is a finite simple connected undirected graph
$G=(V,E)$, with $n=|V|$.
Each vertex is a processor, and each edge permits communication in both
directions. Fix a polynomial $p$ such that $p(n)\geq n^c$ for a sufficiently large constant $c$.
A \emph{legal identifier assignment} is an injective map
$ID:V\to\{1,\ldots,\lceil p(n)\rceil\}$.
For each vertex $v$, let $E(v)=\{e\in E:v\in e\}$.
A \emph{port numbering} is a family $\pi=(\pi_v)_{v\in V}$ of bijections
\[
    \pi_v:E(v)\longrightarrow\{1,\ldots,\deg_G(v)\}.
\]
A message sent along $e=\{u,v\}$ leaves $u$ through port $\pi_u(e)$
and arrives at $v$ through port $\pi_v(e)$. These two numbers are chosen
independently. The maps describe how local ports are connected to the edges from every vertex's point of view; initially, vertices don't know the identities of their neighbors or the port numbering at opposite endpoints of their incident edges.

\paragraph{Initial information.}
Initially, a vertex knows its identifier, its degree, and its local port
numbers. When specified, every vertex also receives a local input as part of its initial state. Knowledge of $n$ or other global parameters is assumed
only when explicitly stated.

\paragraph{Distributed protocols.}
All vertices execute the same deterministic protocol in synchronous rounds.
In each round, a vertex may send a message through each port;
these messages are delivered in that round, after which the vertex updates
its state. Its outgoing messages are determined by its state at the start
of the round, and its state update is determined by that state and the
messages received, indexed by their incoming ports. The state is unbounded and may retain the entire transcript the vertex has seen so far. Message size and local computation are unbounded.
The protocol terminates once every vertex has decided to output. Once a vertex outputs, it may continue sending and receiving messages. We use this convention to reason about ``instance-wise'' behavior of distributed protocols.
The main resource of concern is the number of communication rounds a protocol takes on a worst-case input, identifier choices, and port numbering.

\paragraph{Neighborhoods.}
For an integer $r\geq0$, the \emph{radius-$r$ neighborhood} of a vertex $v$
is the subgraph of $G$ induced by the vertices $u$ with $d_G(u,v)\leq r$,
where $d_G$ is the distance in $G$, together with their identifiers,
degrees, port numbers, and local inputs. After $r$ rounds, the state of $v$
is determined by its radius-$r$ neighborhood.

\paragraph{Decision and Search Problems.}
A \emph{graph language} $\cL$ is a collection of connected graphs closed under
isomorphism.
A deterministic protocol $A$ \emph{decides} $\cL$ if, for every input graph
and every legal identifier assignment and port numbering, every vertex outputs a decision bit, such that:
on $G\in\cL$, every vertex outputs $1$; on $G\notin\cL$, at least one
vertex outputs $0$. We call such a protocol a \emph{decision protocol} for $\cL$.

To define a search problem, fix an output domain $\cW$ and associate with
each $G\in\cL$ a nonempty set $\cR(G)\subseteq\cW^{V(G)}$ of valid
labelings. The family $\cR$ is a \emph{distributed search relation}.
We say a deterministic protocol $B$ \emph{solves} $\cR$ if, for every input graph $G\in \cL$
and every legal identifier assignment and port numbering, every vertex $v$ outputs a label $w_v\in\cW$, such that the resulting labeling $w:v\mapsto w_v$ satisfies $w\in \cR(G)$. We call such a protocol a \emph{search protocol} for $\cR$.

\subsection{Distributed Inevitable Knowledge}
\label{sec:distributed-inevitability-proposed}

Fix a decision protocol $A$. For a vertex $v$, write
\[
    \tau_A(G,\pi,ID,v)
\]
for its \emph{local transcript}: its initial state, all messages
sent and received with their ports and round numbers, and its final state and decision output.
The transcript includes any communication after $v$ has fixed its output, up to the first round by which all vertices have output, including rounds in which $v$ sends and receives no messages.

\begin{definition}[Distributed inevitable knowledge]
    \label{def:distributed-inevitable-knowledge}
    Let $\cL$ be a graph language, let $\cR$ be a distributed search
    relation on $\cL$, and let $\alpha:\bbN\to\bbN$ be a function.
    We say that $\cR$ is \emph{$\alpha(n)$-inevitable for $\cL$} if,
    for every deterministic protocol $A$ deciding $\cL$, there exists
    a deterministic protocol $B_A$ such that the following holds:

    For every $G\in\cL$, every legal identifier assignment $ID$,
    and every port numbering $\pi$, if every vertex $v$ receives its transcript $\tau_A(G,\pi,ID,v)$ as its local input, then executing $B_A$ on $(G,\pi,ID)$ produces a labeling in $\cR(G)$ within at most
    $\alpha(|V(G)|)$ additional communication rounds.
\end{definition}

Note that the search protocol $B_A$ may depend on $A$, and must
work for every yes-instance, of every size, and every legal assignment of
identifiers and ports.

We can also measure the additional rounds in terms of the time taken by
the decision protocol on the particular instance. Write
$T_A(G,\pi,ID)$ for the first round by which all vertices have output in
the execution of $A$ on $(G,\pi,ID)$.

\begin{definition}[Instance-wise distributed inevitable knowledge]
    \leavevmode\phantomsection\label{def:instance-wise-distributed-inevitable-knowledge}\ignorespaces
    Let $\cL$ be a graph language, let $\cR$ be a distributed search
    relation on $\cL$, and let $\alpha:\bbN\to\bbN$ be a function.
    We say that $\cR$ is \emph{instance-wise $\alpha$-inevitable for
        $\cL$} if, for every deterministic protocol $A$ deciding $\cL$,
    there exists a deterministic protocol $B_A$ such that the following
    holds:

    For every $G\in\cL$, every legal identifier assignment $ID$, and
    every port numbering $\pi$, if every vertex $v$ receives its transcript
    $\tau_A(G,\pi,ID,v)$ as its local input, then executing $B_A$ on
    $(G,\pi,ID)$ produces a labeling in $\cR(G)$ within at most
    \begin{equation*}
        \alpha\bigl(T_A(G,\pi,ID)\bigr)
    \end{equation*}
    additional communication rounds.
\end{definition}

In other words, if the decision protocol takes $T$ rounds on a particular instance, the labeling must take at most $\alpha(T)$
additional rounds on that instance.

\subsection{Coloring}
\label{sec:distributed-coloring}

In distributed vertex coloring, each vertex is required to output a color such that
adjacent vertices receive distinct colors. The language of $k$-colorable graphs is
\begin{equation*}
    \cL_k=\{G:\chi(G)\leq k\},
\end{equation*}
where $\chi(G)$ is the chromatic number of $G$. The associated distributed search relation requires the vertices to produce a proper $k$-coloring:
\begin{equation*}
    \cR_k(G)=\{c:V(G)\to[k]:c(u)\neq c(v)
    \text{ for every }\{u,v\}\in E(G)\}.
\end{equation*}
In particular, $\cL_2$ is the language of bipartite graphs, and
$\cR_2$ asks for a bipartition (a proper $2$-coloring).

Is it the case that an actual $k$-coloring must be revealed from a distributed protocol for $k$-colorability? Is this question sensitive to $k$?

\paragraph{Overview.}
We show that, for every $k\geq2$, $\cR_k$ is not $o(n)$-inevitable for $\cL_k$, and not instance-wise $\alpha$-inevitable for any function $\alpha$ (\cref{thm:k-coloring-not-instance-wise-inevitable}). We start with simpler cases, as summarized in \cref{tab:coloring-results}.

\begin{table}[ht]
    \centering
    \small
    \renewcommand{\arraystretch}{1.3}
    \begin{tabular}{@{}llll@{}}
        \hline
        Result                                               & $k$            & Not $\alpha$-inevitable for & Not instance-wise $\alpha$-inevitable for \\
        \hline
        The case $k\geq3$ (page~\pageref{k3})                & $k\geq3$       & $\alpha=o(\log n)$          & ---                                       \\
        \cref{thm:two-coloring-not-inevitable}               & $k=2$          & $\alpha=o(n)$               & ---                                       \\
        \cref{thm:two-coloring-not-instance-wise-inevitable} & $k=2$          & $\alpha=o(n)$               & every $\alpha$                            \\
        \cref{thm:k-coloring-not-instance-wise-inevitable}   & every $k\geq2$ & $\alpha=o(n)$               & every $\alpha$                            \\
        \hline
    \end{tabular}
    \caption{Our results on coloring. Each row states for which $\alpha$ the result shows that $\cR_k$ is not $\alpha$-inevitable (\cref{def:distributed-inevitable-knowledge}) or not instance-wise $\alpha$-inevitable (\cref{def:instance-wise-distributed-inevitable-knowledge}) for $\cL_k$. A dash means that the result does not address this notion.}
    \label{tab:coloring-results}
\end{table}

Finally, we note that for $k=2$, these results hold even if we require the graph to be a cycle, or to have minimum degree at least $2$ (\cref{thm:two-coloring-cycles-min-degree-not-inevitable}).

For $k\geq 3$, it is relatively simple to argue that there is no constant inevitability: there are locally checkable conditions that imply $k$-colorability, and one then needs to argue that even on graphs satisfying them it is expensive to find a coloring. The case $k=2$ is trickier, since it may seem that one can turn a proof of bipartiteness into an actual coloring by assigning colors to the transcripts, and that this should at least be possible when all the degrees are $2$. We will see that this intuition is false and the problem is far from inevitable.

\paragraph{The case $k\geq3$.}\label{k3}
We show that, for every fixed
$k\geq3$, $\cR_k$ is not $o(\log n)$-inevitable for $\cL_k$. We use Brooks'
theorem~\cite{Brooks41}: a connected graph of maximum degree at most $k$ is
$k$-colorable unless it is the complete graph $K_{k+1}$.\footnote{In general,
    Brooks' theorem also has odd cycles as exceptions, but these are not
    relevant for $k\geq3$.} This condition can be checked locally, without
revealing a coloring. If it holds, all the vertices verify it in two rounds
and accept, which is the correct output. Otherwise, at least one of the
checks fails, and the vertex at which it fails explores the whole graph and
decides on its own.

Concretely, consider the following protocol: In the first round, every
vertex sends its identifier to its neighbors. In the second round, it sends
the list of its neighbors' identifiers. A vertex of degree at most $k$
whose radius-$1$ neighborhood does not form a $K_{k+1}$ accepts after the
second round. Every other vertex explores the whole graph and accepts if
and only if the graph is $k$-colorable. Vertices that have already output
keep forwarding exploration messages.

This protocol decides $\cL_k$. On a $k$-colorable graph, no radius-$1$
neighborhood forms a $K_{k+1}$, so every vertex accepts, either after the
second round or after exploring the graph. A connected graph that is not
$k$-colorable has, by Brooks' theorem, a vertex of degree greater than $k$,
or it is $K_{k+1}$. In either case, some vertex explores the graph and
rejects.

On trees of maximum degree $k$, no vertex explores the graph, and every
vertex accepts after the second round. The transcript of each vertex is
therefore determined by its radius-$2$ neighborhood, including identifiers
and port numbers. Hence, if there exists a search protocol that uses $t$
additional rounds to $k$-color such trees, then there exists a
deterministic $(t+2)$-round protocol that $k$-colors trees of maximum
degree $k$. Every such protocol requires $\Omega(\log_k n)$
rounds~\cite{ChangKP16}, which is $\Omega(\log n)$ for fixed $k$.

\paragraph{The case $k=2$.}
This approach does not work for $k=2$: Brooks' theorem does not cover odd
cycles, which have maximum degree two but are not two-colorable. However, two-coloring is still not $O(1)$-inevitable: in fact, it is not even $o(n)$-inevitable:

\begin{theorem}
    \label{thm:two-coloring-not-inevitable}
    $\cR_2$ is not $o(n)$-inevitable for $\cL_2$.
\end{theorem}

The idea is to decide bipartiteness by repeatedly deleting vertices of current degree at most one, as they don't change the bipartiteness of a graph. Deleted vertices accept, and the surviving vertices form the
\emph{$2$-core} of $G$ (its largest subgraph of minimum degree at least $2$), on which bipartiteness is decided independently. The transcript of this protocol on vertices outside the $2$-core need not reveal information helping distant vertices coordinate their colors.

\begin{proof}
    We describe a protocol $A$ that decides bipartiteness. We then exhibit two trees, and show that there does not exist a search protocol $B_A$ that, given the local transcripts of $A$, terminates within $n/2-3$ additional rounds and produces a $2$-coloring on both of these trees.

    \paragraph{The protocol.}
    At round $0$, every vertex is active. In each round, every active vertex with at most one active neighbor becomes inactive, accepts, and notifies its neighbors. To guarantee termination when the $2$-core is nonempty, a vertex $v$ that is still active at round $ID(v)+1$ explores the whole graph and accepts if and only if it is bipartite. Inactive vertices keep forwarding exploration messages.

    We now show that this protocol decides $\cL_2$. If the graph is bipartite, every vertex accepts, either when it becomes inactive or after exploring. Now suppose that the graph is not bipartite. By induction on the rounds, no vertex of the $2$-core ever becomes inactive, since each of them has at least two neighbors in the $2$-core. The graph contains an odd cycle, and this cycle lies in the $2$-core. Hence every vertex $v$ of the cycle is still active at round $ID(v)+1$, explores the graph, and rejects.

    \paragraph{Coloring requires $\Omega(n)$ additional rounds.}
    We now show that every protocol $B_A$ that outputs a proper $2$-coloring needs $\Omega(n)$ additional rounds in the worst case, when the vertices are given their local transcripts of $A$. The idea is that two trees on the same vertex set, a path and the same path with one middle vertex moved to a leaf, give the same transcripts to the vertices near the two ends. After $A$ ends, each end has the same neighborhood of radius $\Omega(n)$ in both trees (recall that neighborhoods include the local inputs, which in this case are the transcripts; see \cref{sec:local-model}). However, the distance between the ends is odd in one tree and even in the other, so their colors must differ in one tree and be equal in the other. We now give the details.

    Fix $t\geq4$ and put $n=2t$. Let $G$ be the path
    $x_1,\ldots,x_{2t}$. We construct $H$ as follows: take the path $x_1,\ldots,x_{t-1},x_{t+1},\ldots,x_{2t}$, which is $G$ without $x_t$, and add $x_t$ back as a leaf attached to $x_{t+1}$ (see \cref{fig:two-coloring-trees}). Both graphs are trees on the same $n$ vertices. Assign $ID(x_i)=i$ in both graphs, and choose port
    numberings that agree outside $\{x_{t-1},x_t,x_{t+1}\}$.
    In $G$, vertex $x_i$ becomes inactive in round
    $\min\{i,2t+1-i\}$. In $H$, every vertex other than $x_t$
    becomes inactive in the same round, while $x_t$ becomes inactive
    in round $1$. No vertex initiates exploration, since $x_i$
    becomes inactive before round $ID(x_i)+1$. Both executions
    therefore end in exactly $t$ rounds, and every vertex outside
    $\{x_{t-1},x_t,x_{t+1}\}$ has the same transcript in both graphs.

    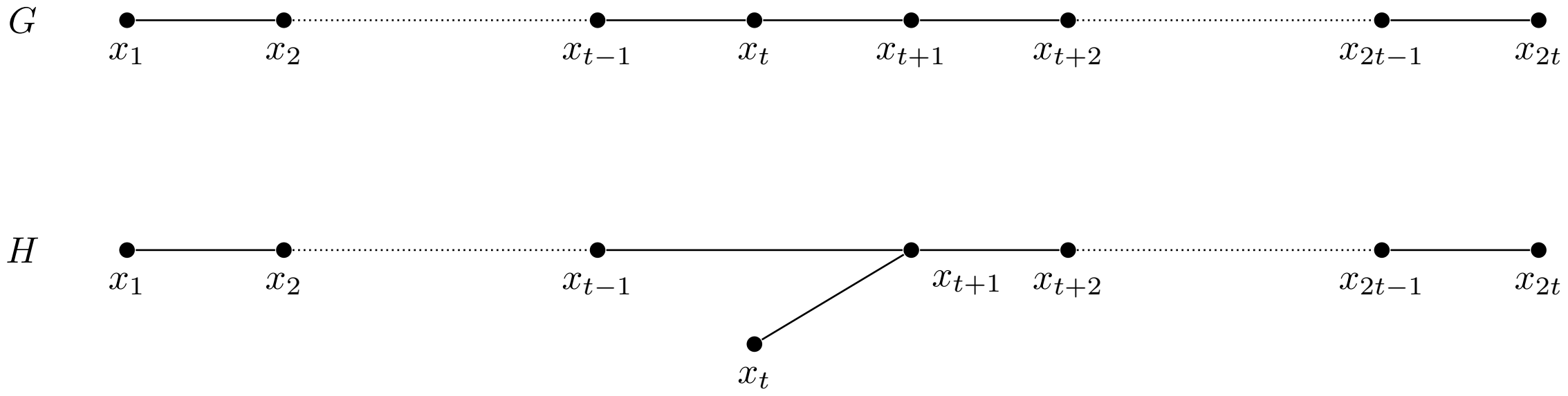
\begin{figure}[ht]
        \centering
        \begin{tikzpicture}[
                x=1cm,y=1cm,line width=0.5pt,
                vertex/.style={circle,fill=black,inner sep=1.5pt},
                every node/.style={font=\small}
            ]
            \node at (-1,0) {$G$};
            \node[vertex,label=below:{$x_1$}]      (g1) at (0,0) {};
            \node[vertex,label=below:{$x_2$}]      (g2) at (1.5,0) {};
            \node[vertex,label=below:{$x_{t-1}$}]  (ga) at (4.5,0) {};
            \node[vertex,label=below:{$x_t$}]      (gb) at (6.0,0) {};
            \node[vertex,label=below:{$x_{t+1}$}]  (gc) at (7.5,0) {};
            \node[vertex,label=below:{$x_{t+2}$}]  (gd) at (9.0,0) {};
            \node[vertex,label=below:{$x_{2t-1}$}] (ge) at (12.0,0) {};
            \node[vertex,label=below:{$x_{2t}$}]   (gf) at (13.5,0) {};
            \draw (g1)--(g2);
            \draw[densely dotted] (g2)--(ga);
            \draw (ga)--(gb)--(gc)--(gd);
            \draw[densely dotted] (gd)--(ge);
            \draw (ge)--(gf);
            \begin{scope}[yshift=-2.2cm]
                \node at (-1,0) {$H$};
                \node[vertex,label=below:{$x_1$}]            (h1) at (0,0) {};
                \node[vertex,label=below:{$x_2$}]            (h2) at (1.5,0) {};
                \node[vertex,label=below:{$x_{t-1}$}]        (ha) at (4.5,0) {};
                \node[vertex,label=below right:{$x_{t+1}$}]  (hc) at (7.5,0) {};
                \node[vertex,label=below:{$x_{t+2}$}]        (hd) at (9.0,0) {};
                \node[vertex,label=below:{$x_{2t-1}$}]       (he) at (12.0,0) {};
                \node[vertex,label=below:{$x_{2t}$}]         (hf) at (13.5,0) {};
                \node[vertex,label=below:{$x_t$}]            (hb) at (6.0,-0.9) {};
                \draw (h1)--(h2);
                \draw[densely dotted] (h2)--(ha);
                \draw (ha)--(hc)--(hd);
                \draw[densely dotted] (hd)--(he);
                \draw (he)--(hf);
                \draw (hc)--(hb);
            \end{scope}
        \end{tikzpicture}
        \caption{The two trees in the proof of
            \cref{thm:two-coloring-not-inevitable}, with $ID(x_i)=i$. In $H$,
            the vertex $x_t$ is moved to a leaf of $x_{t+1}$. Dotted segments
            indicate omitted path vertices.}
        \label{fig:two-coloring-trees}
    \end{figure}

    Suppose that there exists a search protocol that, using the transcripts of $A$, produces a proper $2$-coloring on both graphs within $t-3$ additional rounds. The radius-$(t-3)$
    neighborhoods of each of $x_1$ and $x_{2t}$, equipped with the
    decision transcripts, agree across the two graphs. Therefore $x_1$
    receives the same color in both graphs, and so does $x_{2t}$. The distance between $x_1$ and $x_{2t}$
    is $2t-1$ in $G$ and $2t-2$ in $H$, so their colors must be
    distinct in $G$ and equal in $H$, a contradiction. Thus every
    correct search protocol requires at least
    $t-2=\Omega(n)$ additional rounds on one of these graphs, and
    $\cR_2$ is not $o(n)$-inevitable.
\end{proof}

For a graph $G$, let $D=\operatorname{diam}(G)$. A coloring can always be obtained within $O(D)$ rounds by every vertex exploring the graph. The preceding protocol $A$ always takes $\Omega(D)$ rounds. Hence, a coloring protocol that explores the graph may terminate in time $O(T_A(G,\pi,ID))$ on every instance. Must this be the case in general? Suppose for example $A$ determines 2-colorability on a specific instance in very few rounds (substantially less than $D$): can we obtain a coloring within  $O(\alpha(T_A(G,\pi,ID)))$ for some function $\alpha$? In other words, is $\cR_2$ instance-wise $\alpha$-inevitable for some function $\alpha$? The next theorem answers this question negatively:

\begin{theorem}
    \label{thm:two-coloring-not-instance-wise-inevitable}
    $\cR_2$ is not $o(n)$-inevitable for $\cL_2$, and not instance-wise $\alpha$-inevitable for $\cL_2$, for any $\alpha:\bbN\to\bbN$.
\end{theorem}

\begin{proof}
    We describe a protocol $A$ that decides bipartiteness. We then exhibit two paths on which $A$ takes one round, and show that there does not exist a search protocol $B_A$ that, given the local transcripts of $A$, terminates within $\lfloor n/2\rfloor-4$ additional rounds and produces a $2$-coloring on both of these paths.

    \paragraph{The protocol.}
    In the first round,
    every vertex sends its identifier to its neighbors. A vertex
    accepts if at most one of its neighbors has a smaller identifier.
    In every other case, it explores the graph and accepts
    if and only if the graph is bipartite. Vertices that have
    already output continue forwarding exploration messages.

    We now show that this protocol decides $\cL_2$. On a bipartite graph, every vertex
    accepts. If the graph is not bipartite, it contains an odd cycle. The vertex with the largest identifier on this cycle has two neighbors with smaller identifiers, so it explores the graph and rejects.

    \paragraph{Coloring requires $\Omega(n)$ additional rounds.}
    Fix $n\geq10$, and let $G$ be the path on vertices
    $v_1,\ldots,v_n$, in this order, with $ID(v_i)=i$. Let $H$ be obtained from $G$ by deleting $v_{\lfloor n/2\rfloor}$ and joining its two neighbors, keeping all identifiers; thus $H$ is a path on $n-1$ vertices. Pick a port numbering for $G$ and $H$ that is identical on all vertices besides $\{v_{\lfloor n/2\rfloor - 1},v_{\lfloor n/2\rfloor},v_{\lfloor n/2\rfloor+1}\}$. $A$ terminates in one round on both $G$ and $H$, since every vertex has at most one neighbor with a smaller identifier.

    Suppose, toward a contradiction, that there exists a search protocol $B_A$ that, given the local transcripts of $A$, terminates within $\lfloor n/2\rfloor-4$ additional rounds and produces a $2$-coloring on both $G$ and $H$. The radius-$(\lfloor n/2\rfloor-3)$ neighborhoods of $v_1$ and $v_n$ are identical in $G$ and $H$. Since $A$ takes one round, after executing $A$ their radius-$(\lfloor n/2\rfloor-4)$ neighborhoods, including the transcripts of $A$, are also identical. Therefore in the coloring obtained from $B_A$, $v_1$ receives the same color in both graphs, and so does $v_n$. The distance between $v_1$ and $v_n$ is $n-1$ in $G$ and $n-2$ in $H$, so their colors must be equal in one graph and distinct in the other, which contradicts the correctness of $B_A$.

    Thus every search protocol needs more than $\lfloor n/2\rfloor-4=\Omega(n)$ additional rounds on $G$ or on $H$, so $\cR_2$ is not $o(n)$-inevitable for $\cL_2$. For instance-wise inevitability, let $\alpha:\bbN\to\bbN$ and choose $n\geq10$ with $\lfloor n/2\rfloor-4\geq\alpha(1)$. The executions of $A$ on $G$ and $H$ each take one round, and there does not exist a search protocol that produces a proper $2$-coloring on both within $\alpha(1)$ additional rounds. Hence $\cR_2$ is not instance-wise $\alpha$-inevitable for $\cL_2$.
\end{proof}

\paragraph{Improving the bounds for $k\geq3$.}
The idea in the foregoing proof can be generalized to show that for any $k$, $\cR_k$ is not instance-wise $\alpha$-inevitable for $\cL_k$, and is also not $o(n)$-inevitable. For $k=2$, the following theorem implies \cref{thm:two-coloring-not-inevitable,thm:two-coloring-not-instance-wise-inevitable}, and for $k\geq3$ it improves the $\Omega(\log n)$ bound above to $\Omega(n)$.

\begin{theorem}
    \label{thm:k-coloring-not-instance-wise-inevitable}
    For every fixed integer $k\geq2$, $\cR_k$ is not $o(n)$-inevitable for $\cL_k$.
    Moreover, for every function $\alpha:\bbN\to\bbN$, $\cR_k$ is not instance-wise
    $\alpha$-inevitable for $\cL_k$.
\end{theorem}

\begin{proof}
    Fix $k\geq2$. We describe a protocol $A$ that decides $k$-colorability. We then exhibit two graphs on which $A$ takes one round, and show that there does not exist a search protocol $B_A$ that, given the local transcripts of $A$, terminates within $\lfloor n/(4k)\rfloor$ additional rounds and produces a $k$-coloring on both of these graphs.

    \paragraph{The protocol.}
    In the first round, every vertex sends its identifier to its
    neighbors. A vertex accepts if it has at most $k-1$ neighbors with
    smaller identifiers. Every remaining vertex explores the graph
    and accepts if and only if the graph is $k$-colorable.
    Vertices that have already output continue forwarding exploration
    messages.

    We now show that this protocol decides $\cL_k$. On a $k$-colorable graph, every vertex accepts, either in the first round or after exploring the graph. If every vertex has at most $k-1$ neighbors with smaller identifiers, then the graph is $k$-colorable: coloring the vertices greedily in increasing order of identifiers gives a proper $k$-coloring, since when a vertex is reached, at most $k-1$ of its neighbors have been colored. Hence, on a graph that is not $k$-colorable, some vertex has at least $k$ neighbors with smaller identifiers. This vertex explores the graph, sees that it is not $k$-colorable, and rejects.

    \paragraph{The two graphs.}
    Fix an integer $t\geq8$, let $n=kt+1$, and let $j=\lfloor kt/2\rfloor$. Let $P$ be the path $x_0,\ldots,x_{kt}$ on $n$ vertices, and let $G=P^{k-1}$ be its $(k-1)$st power: two distinct vertices are adjacent in $G$ precisely when their distance in $P$ is at most $k-1$. Let $P'$ be the path $x_0,\ldots,x_{j-1},x_{j+1},\ldots,x_{kt}$, which is $P$ without $x_j$. We construct $H$ as follows: take $(P')^{k-1}$ and add $x_j$ back as a leaf attached to $x_{j-1}$ (see \cref{fig:k-coloring-graphs} for $k=3$). Both graphs are connected and have the same $n$ vertices. Assign $ID(x_i)=i+1$ in both graphs. The two graphs differ only in edges between vertices of
    \begin{equation*}
        S=\{x_i:\abs{i-j}\leq k-1\},
    \end{equation*}
    the vertices within $k-1$ positions of $x_j$. Define port numberings on $G$ and $H$ that agree outside $S$. In $G$ and in $(P')^{k-1}$, every vertex has at most $k-1$ neighbors with smaller identifiers. Attaching $x_j$ to $x_{j-1}$ gives $x_j$ one neighbor with a smaller identifier, and adds only a neighbor with a larger identifier to $x_{j-1}$. Hence every vertex accepts in the first round of $A$ on both graphs.

    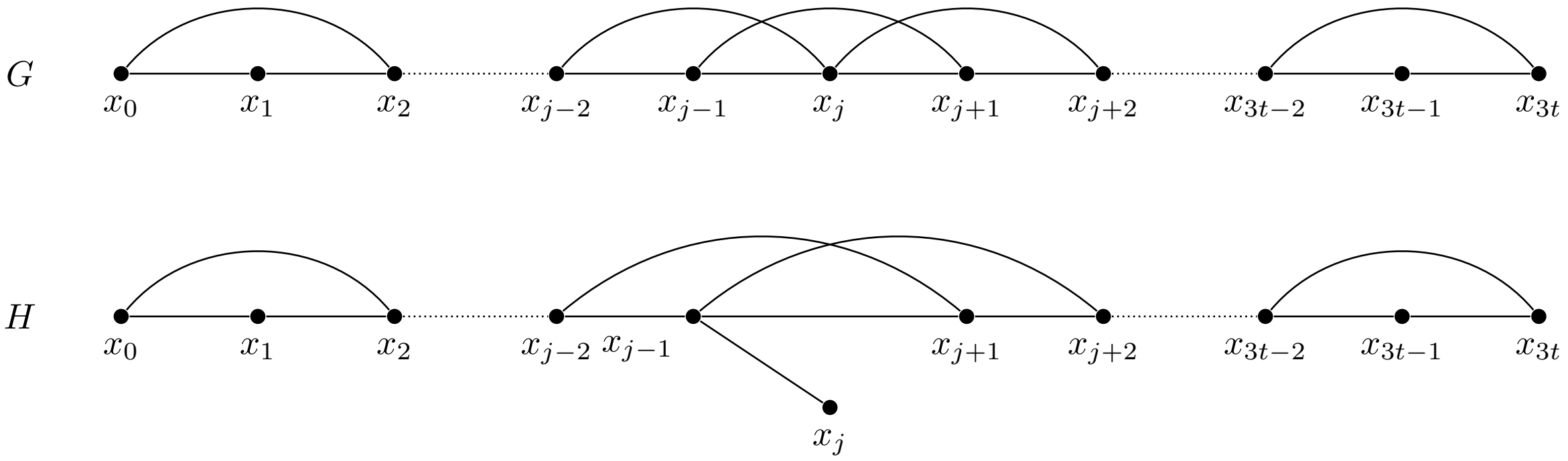
\begin{figure}[ht]
        \centering
        \begin{tikzpicture}[
                x=1cm,y=1cm,line width=0.5pt,
                vertex/.style={circle,fill=black,inner sep=1.5pt},
                every node/.style={font=\small}
            ]
            \node at (-1,0) {$G$};
            \node[vertex,label=below:{$x_0$}]      (g0) at (0,0) {};
            \node[vertex,label=below:{$x_1$}]      (g1) at (1.35,0) {};
            \node[vertex,label=below:{$x_2$}]      (g2) at (2.7,0) {};
            \node[vertex,label=below:{$x_{j-2}$}]  (ga) at (4.3,0) {};
            \node[vertex,label=below:{$x_{j-1}$}]  (gb) at (5.65,0) {};
            \node[vertex,label=below:{$x_j$}]      (gc) at (7.0,0) {};
            \node[vertex,label=below:{$x_{j+1}$}]  (gd) at (8.35,0) {};
            \node[vertex,label=below:{$x_{j+2}$}]  (ge) at (9.7,0) {};
            \node[vertex,label=below:{$x_{3t-2}$}] (gx) at (11.3,0) {};
            \node[vertex,label=below:{$x_{3t-1}$}] (gy) at (12.65,0) {};
            \node[vertex,label=below:{$x_{3t}$}]   (gz) at (14.0,0) {};
            \draw (g0)--(g1)--(g2);
            \draw[densely dotted] (g2)--(ga);
            \draw (ga)--(gb)--(gc)--(gd)--(ge);
            \draw[densely dotted] (ge)--(gx);
            \draw (gx)--(gy)--(gz);
            \draw (g0) to[bend left=50] (g2);
            \draw (ga) to[bend left=50] (gc);
            \draw (gb) to[bend left=50] (gd);
            \draw (gc) to[bend left=50] (ge);
            \draw (gx) to[bend left=50] (gz);
            \begin{scope}[yshift=-2.4cm]
                \node at (-1,0) {$H$};
                \node[vertex,label=below:{$x_0$}]           (h0) at (0,0) {};
                \node[vertex,label=below:{$x_1$}]           (h1) at (1.35,0) {};
                \node[vertex,label=below:{$x_2$}]           (h2) at (2.7,0) {};
                \node[vertex,label=below:{$x_{j-2}$}]       (ha) at (4.3,0) {};
                \node[vertex,label=below left:{$x_{j-1}$}]  (hb) at (5.65,0) {};
                \node[vertex,label=below:{$x_{j+1}$}]       (hd) at (8.35,0) {};
                \node[vertex,label=below:{$x_{j+2}$}]       (he) at (9.7,0) {};
                \node[vertex,label=below:{$x_{3t-2}$}]      (hx) at (11.3,0) {};
                \node[vertex,label=below:{$x_{3t-1}$}]      (hy) at (12.65,0) {};
                \node[vertex,label=below:{$x_{3t}$}]        (hz) at (14.0,0) {};
                \node[vertex,label=below:{$x_j$}]           (hc) at (7.0,-0.9) {};
                \draw (h0)--(h1)--(h2);
                \draw[densely dotted] (h2)--(ha);
                \draw (ha)--(hb)--(hd)--(he);
                \draw[densely dotted] (he)--(hx);
                \draw (hx)--(hy)--(hz);
                \draw (h0) to[bend left=50] (h2);
                \draw (ha) to[bend left=40] (hd);
                \draw (hb) to[bend left=40] (he);
                \draw (hx) to[bend left=50] (hz);
                \draw (hb)--(hc);
            \end{scope}
        \end{tikzpicture}
        \caption{The two graphs in the proof of
        \cref{thm:k-coloring-not-instance-wise-inevitable} for $k=3$, with
        $ID(x_i)=i+1$. Vertices at distance at most $2$ in the path order
        are adjacent; dotted segments indicate omitted vertices. In $H$,
        the vertex $x_j$ is removed from the path order and attached to $x_{j-1}$ only. The middle vertices $x_{j-2},\ldots,x_{j+2}$ form the set $S$ in the proof.}
        \label{fig:k-coloring-graphs}
    \end{figure}

    In the $(k-1)$st power of a path, every $k$ consecutive vertices form a clique and therefore use all $k$ colors. Two successive such cliques share $k-1$ vertices; the two unshared vertices must both use the remaining color. Thus every proper $k$-coloring repeats every $k$ positions along the path. In $G$, the endpoints $x_0,x_{kt}$ are $kt$ positions apart and must have the same color. In $H$, they are $kt-1$ positions apart along $P'$ and must have different colors. Repeating $k$ distinct colors along $P$ and $P'$ gives proper
    $k$-colorings of their powers; the latter extends to $H$ by assigning
    $x_j$ a color different from that of $x_{j-1}$.

    \paragraph{Coloring requires $\Omega(n/k)$ additional rounds.}
    Let $r=\lfloor t/4\rfloor$. We show that every search protocol needs more than $r$ additional rounds on $G$ or on $H$. The idea is that $x_0$ and $x_{kt}$ are far from $S$, where the two graphs differ, so each of them has the same radius-$r$ neighborhood in both graphs, while their colors must be equal in $G$ and different in $H$. Suppose that there exists a search protocol that, using the transcripts of $A$, produces a proper $k$-coloring on both graphs within $r$ additional rounds. Each edge of either graph changes the original
    vertex index by at most $k$. Since $t\geq8$, the index difference
    between $x_0$ or $x_{kt}$ and the nearest vertex of $S$ is at least
    \begin{equation*}
        \lfloor kt/2\rfloor-k+1>k(r+1).
    \end{equation*}
    Hence the radius-$(r+1)$ neighborhoods of $x_0$ and of $x_{kt}$ agree across
    the two graphs, including identifiers, degrees, and ports. Since $A$ takes one round, after executing $A$ their radius-$r$ neighborhoods, including the transcripts of $A$, are also identical. Therefore $x_0$ receives the same color in both graphs, and so does $x_{kt}$. Their colors must be equal in $G$ and different in $H$, a contradiction.

    Thus every search protocol needs more than $r=\Omega(n/k)$ additional rounds on $G$ or on $H$. For fixed $k$, this is $\Omega(n)$ for infinitely many $n$, so $\cR_k$ is not $o(n)$-inevitable for $\cL_k$.

    For instance-wise inevitability, let $\alpha:\bbN\to\bbN$ and choose $t\geq\max\{8,4\alpha(1)\}$. The executions of $A$ on $G$ and $H$ each take one round, and there does not exist a search protocol that produces a proper $k$-coloring on both within $\alpha(1)$ additional rounds, as $\alpha(1)\leq r$. Hence $\cR_k$ is not instance-wise $\alpha$-inevitable for $\cL_k$.
\end{proof}

\paragraph{Cycles and graphs of minimum degree at least $2$.}
The preceding proofs of non-inevitability for $2$-coloring rely on
vertices of degree one. In \cref{thm:two-coloring-not-inevitable}, the
protocol repeatedly removes vertices of current degree at most one until
only the $2$-core remains. In
\cref{thm:two-coloring-not-instance-wise-inevitable}, the protocol
terminates in one round on trees with certain identifier assignments, and every tree has a degree-$1$ vertex. Is this dependence on degree-one
vertices inherent? In particular, is $2$-coloring $o(n)$-inevitable for
$2$-colorability when restricted to graphs of minimum degree at least $2$, or even to
cycles?

We formulate these questions as membership problems for two graph
languages: the $2$-colorable graphs of minimum degree at least $2$, and
the $2$-colorable cycles. In each case, the restriction is
part of the decision problem: graphs outside the restricted class are no-instances,
rather than excluded by a promise.\footnote{Our proofs also work if the input graph is promised to be in the restricted class, since the graphs used in the proofs belong to it.}

\begin{definition}
    \label{def:two-colorable-cycles}
    \label{def:two-colorable-min-degree-two}
    Let $\cL_2^{\mathrm{cyc}}$ be the language of even cycles, that is, $2$-colorable cycles, and let $\cL_2^{\geq2}$ be the language of $2$-colorable graphs of minimum degree at least $2$.
\end{definition}

\begin{theorem}
    \label{thm:two-coloring-cycles-min-degree-not-inevitable}
    $\cR_2$ is not $o(n)$-inevitable for either
    $\cL_2^{\mathrm{cyc}}$ or $\cL_2^{\geq2}$. Moreover, for every
    function $\alpha:\bbN\to\bbN$, it is not instance-wise
    $\alpha$-inevitable for either language.
\end{theorem}

\begin{proof}
    We first prove the claims for $\cL_2^{\mathrm{cyc}}$. We exhibit two even cycles, and describe a protocol $A$ that decides $\cL_2^{\mathrm{cyc}}$ and takes one round on both of them. We then show that there does not exist a search protocol $B_A$ that, given the local transcripts of $A$, terminates within $n/4-3$ additional rounds and produces a $2$-coloring on both of these cycles.

    \paragraph{The two cycles.}
    Fix $t\geq3$ and a set $\{v_1,\ldots,v_{4t+4}\}$ of distinct
    vertices. Let $ID(v_i)=i$. Consider the two disjoint paths
    \begin{equation*}
        P=(v_4,v_6,\ldots,v_{4t+4}),\qquad
        Q=(v_5,v_7,\ldots,v_{4t+3}).
    \end{equation*}
    Use the remaining three vertices $v_1,v_2,v_3$ to join the paths: the vertex $v_1$ and the edge $\{v_2,v_3\}$ form two \emph{connectors}.
    The graph $G$ is given
    by joining $P,Q$ at their ends via the paths
    $(v_4,v_1,v_5)$ and $(v_{4t+4},v_2,v_3,v_{4t+3})$, and $H$
    by using $(v_4,v_2,v_3,v_5)$ and
    $(v_{4t+4},v_1,v_{4t+3})$ instead. Both graphs are
    even cycles on $n=4t+4$ vertices. Define port numberings on $G$ and $H$ that agree on $P$ and $Q$, where each end of $P$ and $Q$ uses the same port in both graphs for its edge to $\{v_1,v_2,v_3\}$; see \cref{fig:cycle-coloring-pair}.
    \begin{figure}[ht]
        \centering
        \begin{tikzpicture}[
                x=1cm,y=1cm,line width=0.5pt,
                vertex/.style={circle,fill=black,inner sep=1.5pt},
                every node/.style={font=\small}
            ]
            \foreach \cyclecase/\cycleoffset in {0/0,1/7} {
                    \begin{scope}[xshift=\cycleoffset cm]
                        \node at (2.6,0) {\ifnum\cyclecase=0 $G$\else $H$\fi};
                        \node[vertex,label=above:{$v_4$}] (pl) at (0.9,1) {};
                        \node[vertex,label=above:{$v_6$}] (pn) at (1.9,1) {};
                        \node[vertex,label=above:{$v_{4t+4}$}] (pr) at (4.2,1) {};
                        \node[vertex,label=below:{$v_5$}] (ql) at (0.9,-1) {};
                        \node[vertex,label=below:{$v_7$}] (qn) at (1.9,-1) {};
                        \node[vertex,label=below:{$v_{4t+3}$}] (qr) at (4.2,-1) {};
                        \draw (pl)--(pn);
                        \draw[densely dotted] (pn)--(pr);
                        \draw (ql)--(qn);
                        \draw[densely dotted] (qn)--(qr);
                        \node at (3.05,1.4) {$P$};
                        \node at (3.05,-1.4) {$Q$};
                        \ifnum\cyclecase=0
                            \node[vertex,label=left:{$v_1$}] (one) at (0,0) {};
                            \node[vertex,label=right:{$v_2$}] (two) at (5.2,0.5) {};
                            \node[vertex,label=right:{$v_3$}] (three) at (5.2,-0.5) {};
                            \draw (pl)--(one)--(ql);
                            \draw (pr)--(two)--(three)--(qr);
                        \else
                            \node[vertex,label=right:{$v_1$}] (one) at (5.2,0) {};
                            \node[vertex,label=left:{$v_2$}] (two) at (0,0.5) {};
                            \node[vertex,label=left:{$v_3$}] (three) at (0,-0.5) {};
                            \draw (pl)--(two)--(three)--(ql);
                            \draw (pr)--(one)--(qr);
                        \fi
                    \end{scope}
                }
        \end{tikzpicture}
        \caption{The two cycles, with $ID(v_i)=i$. The path $P$ has
            $2t+1$ vertices and $Q$ has $2t$ vertices; dotted segments
            indicate omitted path vertices. The two connectors, $v_1$ and the edge $\{v_2,v_3\}$, exchange positions.}
        \label{fig:cycle-coloring-pair}
    \end{figure}
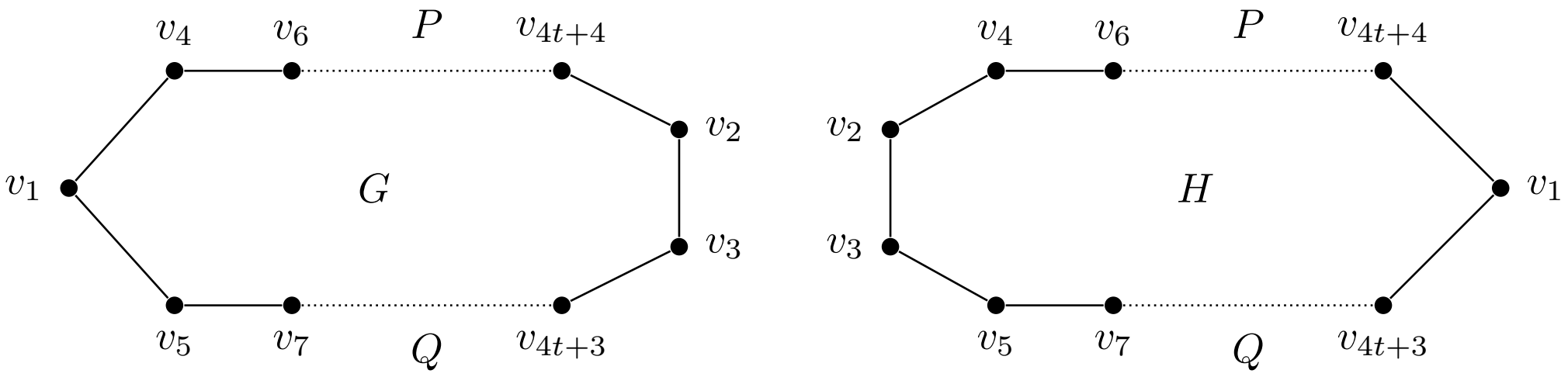

    Exchanging $v_1$ and the edge $\{v_2,v_3\}$ changes the parity of the distance between vertices on different paths: for every even $j$ with $4\leq j\leq4t+2$,
    \begin{align*}
        d_G(v_j,v_{j+1}) & =\min\{j-2,n-j+2\}, \\
        d_H(v_j,v_{j+1}) & =\min\{j-1,n-j+1\}.
    \end{align*}
    The first distance is even and the second is odd.

    \paragraph{The protocol.}
    We now construct the protocol $A$ deciding $\cL_2^{\mathrm{cyc}}$. The protocol uses local checks to recognize even cycles of the preceding structure in one round; if one of the checks fails, that vertex explores the graph to decide whether it is a $2$-colorable cycle.

    The idea is as follows. A cycle is $2$-colorable if and only if it has an even number of vertices. In $G$ and $H$, the path $P$ of even identifiers has an odd number of vertices, the path $Q$ of odd identifiers has an even number, and the two connectors add three more, so the cycle has an even number of vertices. Each vertex checks its part of this structure:
    \begin{itemize}
        \item the vertices with identifiers $1$, $2$, and $3$ check that they form the two connectors: the vertex with identifier $1$ checks that one of its neighbors has an even identifier and the other an odd one; the vertices with identifiers $2$ and $3$ check that they are adjacent, that the other neighbor of $2$ has an even identifier, and that the other neighbor of $3$ has an odd one;
        \item every other vertex checks that it lies on a path of identifiers of its own parity, along which the identifiers increase: each of its neighbors that is not a connector has an identifier that differs from its own by $2$ modulo $4$, and if it has two such neighbors, one is smaller and the other larger. Along such a path, the residues modulo $4$ alternate between $0$ and $2$, or between $1$ and $3$;
        \item a vertex at an end of such a path, that is, a vertex adjacent to a connector, also checks its own residue modulo $4$. Both ends of a path of even identifiers check that they are $0$ modulo $4$, so the path has an odd number of vertices. The smaller and the larger end of a path of odd identifiers check that they are $1$ and $3$ modulo $4$, respectively, so the path has an even number of vertices.
    \end{itemize}

    Formally, in the first round every vertex $v$ sends $x:=ID(v)$ to its neighbors. A vertex of degree other than $2$ rejects. Otherwise, let $y,z$ be the identifiers of its two neighbors. The vertex accepts at the end of the first round if the following holds:
    \begin{itemize}
        \item if $x=1$: $y,z>3$, and $y$ and $z$ have different parities;
        \item if $x=2$: one of $y,z$ is $3$, and the other is even and greater than $3$;
        \item if $x=3$: one of $y,z$ is $2$, and the other is odd and greater than $3$;
        \item if $x>3$: at least one of $y,z$ is greater than $3$, and each of them that is greater than $3$ is congruent to $x+2$ modulo $4$. Moreover, if both are greater than $3$, one is smaller than $x$ and the other larger; if exactly one of them, say $y$, is greater than $3$, then $x\bmod4\in\{0,1\}$ when $y>x$, and $x\bmod4\in\{0,3\}$ when $y<x$.
    \end{itemize}
    Otherwise, the vertex explores the whole graph and accepts if and only if it is an even cycle. Vertices that have already output keep forwarding exploration messages.

    \paragraph{Correctness.}
    On an even cycle, every vertex has degree two, and full exploration
    always leads to acceptance. Thus every vertex accepts, either in the
    first round or after exploration. Now suppose that the input is
    outside $\cL_2^{\mathrm{cyc}}$. Any vertex of degree different from
    two rejects in the first round. If any other verification fails,
    that vertex explores the graph and rejects. It remains to show that on such an input (that is, an input outside $\cL_2^{\mathrm{cyc}}$), there exists a vertex that does not pass its verifications.

    Suppose, then, that all vertices pass. The graph is connected and
    every vertex has degree two, so it
    is a cycle. Some identifier lies in $\{1,2,3\}$: otherwise, the
    maximum-identifier vertex would have two smaller neighbors and fail
    its verification.
    By the checks of $A$, the only possible connected components in the graph induced by vertices with identifiers in
    $\{1,2,3\}$ are the singleton $v_1$ and the edge $\{v_2,v_3\}$.
    Each joins a vertex of even identifier to one of odd identifier,
    whereas every edge between vertices of identifiers greater than $3$
    preserves identifier parity. A traversal of the cycle must therefore
    encounter a positive even number of these components. Identifier
    uniqueness allows at most two, so both occur. Removing them leaves
    two paths, one with even identifiers and one with odd identifiers,
    each containing at least two vertices.

    Each internal vertex has one smaller and one larger neighbor, so
    identifiers along each path are strictly monotone, and their residues
    modulo $4$ alternate. On the path of even identifiers, both endpoint
    identifiers are $0$ modulo $4$, by $A$'s specification, so the path has an odd number of
    vertices. On the path of odd identifiers, the smaller endpoint
    has identifier $1$ modulo $4$, and its larger endpoint has identifier
    $3$ modulo $4$ (again, by $A$'s specification), so this path has an even number of vertices. Adding the
    three removed vertices gives an even cycle, a contradiction.
    This proves correctness of $A$. Both $G$ and $H$ satisfy all the local checks of $A$,
    and hence both executions terminate in round $1$.

    \paragraph{Coloring requires $\Omega(n)$ additional rounds.}
    Let $u=v_{2t+2}$ and $w=v_{2t+3}$. Their distance is $2t$ in $G$ and $2t+1$ in $H$, so their colors must be equal in every proper $2$-coloring of $G$ and different in every proper $2$-coloring of $H$. Each of $u$ and $w$ has identical radius-$(t-1)$ neighborhoods in $G$ and $H$, and $A$ takes one round on both. Hence, as in the proof of \cref{thm:k-coloring-not-instance-wise-inevitable}, there does not exist a search protocol that, using the transcripts of $A$, produces a proper $2$-coloring on both within $t-2=n/4-3$ additional rounds. This rules out $o(n)$-inevitability, and choosing $t\geq\max\{3,\alpha(1)+2\}$ rules out instance-wise $\alpha$-inevitability, as $A$ takes one round on both graphs.

    \paragraph{Graphs of minimum degree at least $2$.}
    Let $A'$ be the protocol that runs the first round of $A$, in which every vertex that does not accept in that round explores the whole graph and accepts if and only if the graph is in $\cL_2^{\geq2}$. On an input in $\cL_2^{\geq2}$, every vertex accepts, either in the first round or after exploring. On an input outside $\cL_2^{\geq2}$, the graph is not an even cycle, so by the correctness of $A$ some vertex does not accept in the first round; this vertex explores the graph and rejects. Hence $A'$ decides $\cL_2^{\geq2}$. On $G$ and $H$, the protocols $A$ and $A'$ produce the same transcripts, so the argument above applies to $\cL_2^{\geq2}$ as well.
\end{proof}

\subsection{A Positive Example}
\label{sec:distributed-endpoints}

\begingroup
\newcommand{\code}{\operatorname{code}}
\newcommand{\EndpointAvoidance}{\mathsf{EndpointAvoidance}}
\newcommand{\EndpointRecovery}{\mathsf{EndpointRecovery}}

The preceding examples show that a decision protocol may establish the existence of a valid $k$-coloring without enabling an asymptotic speedup over finding a coloring using only the promise of $k$-colorability. We now give a distributed problem that admits inevitability: a search problem that requires $\Omega(N)$ rounds without a transcript, but only $O(\log N)$ additional rounds after any decision protocol.\footnote{An earlier version of this problem came through an extended interaction with an AI model, starting from the authors' ideas on the role of the identifiers; see the AI Methodology statement at the end of the paper.}

Recall from the introduction the language $\cL^{\mathrm{EQ}}$ of endpoint equality, whose yes-instances consist of two isomorphic copies of a graph from a family $\cF_n$ of $n$-vertex graphs, connected by a path of length linear in $n$ (see \cref{fig:intro-endpoint-graph}). Gadgets are attached to the vertices on the path, so that every $O(\log N)$ consecutive gadgets encode the number $n$. From $n$, the vertices can compute the total number of vertices $N=\Theta(n)$.

We ask what a vertex in the middle of the path learns from its transcript in a protocol that decides whether the two endpoint graphs are isomorphic. In particular, we ask whether it necessarily learns the common endpoint type, that is, the isomorphism class of the two endpoint graphs (endpoint recovery), or at least a type in $\cF_n$ different from it (endpoint avoidance). Intuitively, the endpoint graphs must send their types to each other through the path, which suggests that the vertices on the path learn the type. We show that this is far from the case: we describe a decision protocol after which endpoint recovery requires $\Omega(N)$ additional rounds in the worst case, that is, on some input. In this protocol, the endpoint graphs use their identifiers as a one-time pad, which lets them compare their types while hiding part of the common type from the vertices on the path.

However, we show that endpoint avoidance is $O(\log N)$-inevitable. By a gluing argument, the transcript of a vertex on the path is consistent with at most $2^{O(N)}$ of the endpoint types. We describe a family $\cF_n$ with $2^{\Theta(N^2)}$ types, so a vertex on the path can output a type in $\cF_n$ that is not consistent with its transcript.

\paragraph{The endpoint family.}
Fix a sufficiently large integer $n_0$. For every $n\geq n_0$, let
$\cF_n$ contain one representative of every isomorphism class of
connected $n$-vertex graphs with minimum degree at least five.
We call the isomorphism class of a graph its \emph{type}, and we identify
each such type with its representative in $\cF_n$.
The family $\cF_n$ is computable from $n$ by exhaustive enumeration.
Fix a public computable enumeration
$\cF_n=\{H_0,\ldots,H_{|\cF_n|-1}\}$.
For a graph $H$ isomorphic to $H_i$, define $\code(H)$ to be the binary
representation of $i$, padded with leading zeros to exactly
$\ceil{\log_2|\cF_n|}$ bits. Two $n$-vertex endpoint graphs have the same code precisely
when they are isomorphic.
For later use, we note a lower bound on $|\cF_n|$. There are at least $2^{\binom{n-5}{2}}$ connected graphs on a fixed set of $n$ vertices with minimum degree at least $5$: connect every vertex of a $5$-clique to every vertex of an arbitrary graph on the remaining $n-5$ vertices. Every graph has at most $n!$ isomorphic copies on the same vertex set, so for sufficiently large $n$,
\begin{equation*}
    |\cF_n|\geq \frac{2^{\binom{n-5}{2}}}{n!}>2^{\binom{n-5}{2}-n\log(n)}=2^{\Theta(n^2)}.
\end{equation*}
\paragraph{Symbol gadgets.}
For each symbol in $\{\mathtt 0,\mathtt 1,\mathtt{\#},\mathtt{\$}\}$, take a
rooted tree consisting of three paths that share only their initial
vertex, the root. The lengths of these paths, in edges, are respectively
\begin{equation*}
    \mathtt 0:\ (1,1,5),\qquad
    \mathtt 1:\ (1,2,4),\qquad
    \mathtt{\#}:\ (1,3,3),\qquad
    \mathtt{\$}:\ (2,2,3).
\end{equation*}
Each gadget has exactly eight vertices, and the four gadgets are
pairwise nonisomorphic. To mark a vertex on the path with a symbol, attach a fresh copy of the corresponding gadget by adding one edge from the vertex to the gadget's root; see
\cref{fig:endpoint-symbol-gadgets}.

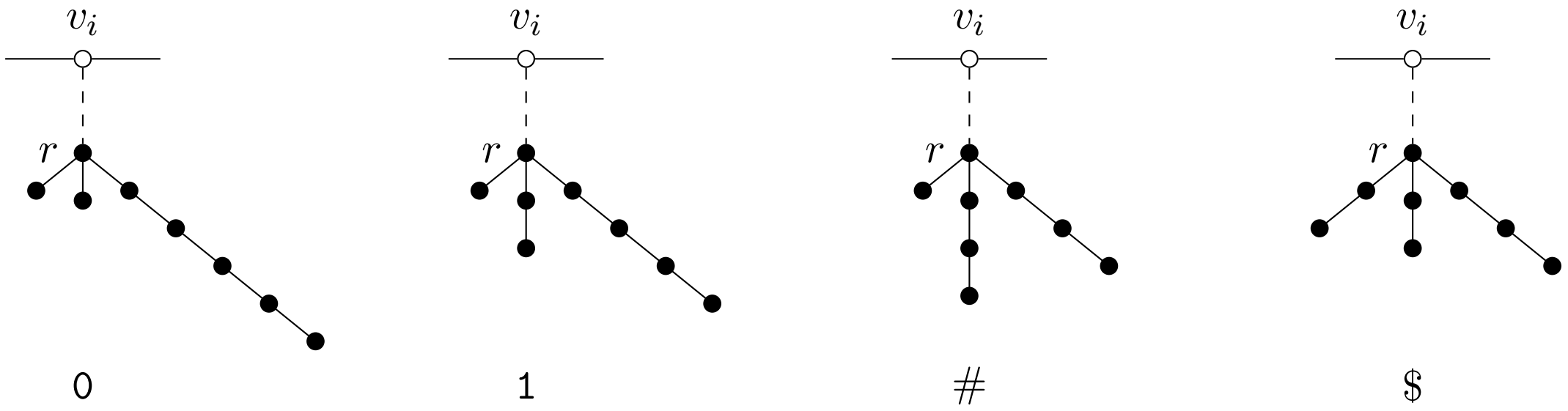
\begin{figure}[ht]
    \centering
    \begin{tikzpicture}[
            symbolvertex/.style={circle,draw=black,fill=black,
                    inner sep=1.5pt},
            draw=black
        ]
        \foreach \symboltext/\armleft/\armmiddle/\armright/\xshift in
            {0/1/1/5/0,1/1/2/4/4,\#/1/3/3/8,\$/2/2/3/12} {
                \begin{scope}[shift={(\xshift,0)}]
                    \node[symbolvertex,label=left:$r$] (root) at (0,0) {};
                    \node[symbolvertex,fill=white,label=above:$v_i$]
                    (pathvertex) at (0,0.85) {};
                    \draw (-0.7,0.85)--(pathvertex)--(0.7,0.85);
                    \draw[dashed] (pathvertex)--(root);
                    \foreach \armlength/\dx/\dy in
                        {\armleft/-0.42/-0.34,\armmiddle/0/-0.43,
                            \armright/0.42/-0.34} {
                            \draw (0,0)--({\armlength*\dx},{\armlength*\dy});
                            \foreach \step in {1,...,\armlength} {
                                    \node[symbolvertex] at ({\step*\dx},{\step*\dy}) {};
                                }
                        }
                    \node at (0,-2.1) {$\mathtt{\symboltext}$};
                \end{scope}
            }
    \end{tikzpicture}
    \caption{The four eight-vertex symbol gadgets. The dashed edge
        attaches the root $r$ to a path vertex $v_i$, which is not part
        of the gadget. The horizontal segments belong to the connecting path.}
    \label{fig:endpoint-symbol-gadgets}
\end{figure}

\paragraph{The connecting path and size encoding.}
We encode $n$ along the connecting path so that its vertices can learn
$n$ locally. Let $b(n)$ be the binary representation of $n$, and put
\begin{equation*}
    w_n=\mathtt{\#}\,b(n)\,\mathtt{\$}.
\end{equation*}
Let $P_n=(v_0,\ldots,v_{8n-1})$ be a path, and assign its vertices
the first $8n$ symbols of the infinite repetition of $w_n$.
Attach the corresponding symbol gadget to each vertex, and denote the
resulting tree by $\widehat P_n$. The symbols are encoded entirely by
the graph structure.

The delimiters determine an unambiguous orientation for $\widehat P_n$: every delimiter in the interior of $P_n$ has one neighboring
bit and one neighboring delimiter. Starting at a $\mathtt{\#}$ and moving to its neighboring bit, the bits up to the next delimiter spell $b(n)$; starting at a $\mathtt{\$}$, they spell $b(n)$ in reverse.

For $H_L,H_R\in\cF_n$ and arbitrary attachment vertices
$x_L\in V(H_L)$ and $x_R\in V(H_R)$, let
$D_n(H_L,x_L;H_R,x_R)$ be the disjoint union of
$H_L,\widehat P_n,H_R$, together with the edges
\begin{equation*}
    \{x_L,v_0\},\qquad \{v_{8n-1},x_R\}.
\end{equation*}
We call the vertices of $P_n$ \emph{path vertices}, the vertices of the attached gadgets \emph{gadget vertices}, and the vertices of $H_L$ and $H_R$ \emph{endpoint vertices}. Since each of the $8n$ path vertices has an eight-vertex gadget, the
total number of vertices is exactly
\begin{equation*}
    N=2n+8n(1+8)=74n.
\end{equation*}

In the resulting graph, endpoint vertices have degree at least five,
path vertices have degree three, and gadget vertices have degree one,
two, or four. These degree ranges identify the three parts of the
construction. Each path vertex has exactly one neighbor of degree four,
the root of its gadget; its other two neighbors lead along the path
or into an endpoint graph. In a constant number of rounds, a path
vertex can identify these incident edges and read its symbol.
Within $O(\log n)$ rounds, it can read a complete block from
$\mathtt{\#}$ to $\mathtt{\$}$ and recover $n$, and hence
$N=74n$, without prior knowledge of either parameter.
We later refer to the ``left endpoint'' and ``right endpoint'' of graphs of the form $D_n(H_L,x_L;H_R,x_R)$; this is unambiguous due to the orientation the delimiters impose on $\widehat P_n$. The same applies to ``port to the left'', ``port to the right'', and ``port to the gadget'' of a path vertex $v_i\in P_n$.

\paragraph{The decision language and distributed search relations.}
Let $\cL^{\mathrm{EQ}}_n$ consist of all isomorphic copies of
$D_n(H_L,x_L;H_R,x_R)$ with $H_L,H_R\in\cF_n$,
$H_L\cong H_R$, and arbitrary attachment vertices $x_L,x_R$.
Define
\begin{equation*}
    \cL^{\mathrm{EQ}}=\bigcup_{n\geq n_0}\cL^{\mathrm{EQ}}_n.
\end{equation*}
The decision problem, which we call \emph{endpoint equality}, is membership in $\cL^{\mathrm{EQ}}$, which
requires both the prescribed graph structure and equality of the
endpoint types. The attachment vertices need not correspond under such an isomorphism.

On a graph in $\cL^{\mathrm{EQ}}_n$ with common endpoint type $H$, define two distributed search relations with output domain $\{0,1\}^*\cup\{\bot\}$.
$\EndpointAvoidance$ requires every vertex $v$ of $P_n$ to output $\code(K_v)$
for some
\begin{equation*}
    K_v\in\cF_n\qquad\text{with}\qquad K_v\not\cong H.
\end{equation*}
Different path vertices may output different types. The relation
$\EndpointRecovery$ requires every vertex of $P_n$ to output $\code(H)$.
In both relations, outputs at vertices outside $P_n$ are unrestricted.

\paragraph{Inevitability and non-inevitability.}
In the following statements, $N$ denotes the total number of vertices
of the input graph.

\begin{theorem}
    \label{thm:distributed-endpoint-avoidance}
    $\EndpointAvoidance$ is $O(\log N)$-inevitable for
    $\cL^{\mathrm{EQ}}$.
    Moreover, without the transcript of a decision protocol, there does not exist a deterministic protocol that solves $\EndpointAvoidance$ within $o(N)$ rounds.
\end{theorem}

\begin{theorem}
    \label{thm:distributed-endpoint-recovery}
    $\EndpointRecovery$ is not $o(N)$-inevitable for $\cL^{\mathrm{EQ}}$.
\end{theorem}

\subsubsection{Proof of \texorpdfstring{\Cref{thm:distributed-endpoint-avoidance}}{the Endpoint Avoidance Theorem}: Inevitability of Endpoint Avoidance}
\label{sec:proof-endpoint-avoidance}
Let $A$ be an arbitrary decision protocol for $\cL^{\mathrm{EQ}}$.
We describe a distributed search protocol $B_A$ such that, for every
graph
\begin{equation*}
    G=D_n(H_L,x_L;H_R,x_R)\in\cL^{\mathrm{EQ}}_n
\end{equation*}
and every legal identifier assignment $ID$ and port numbering $\pi$,
the following holds. When each vertex $v$ is supplied with its transcript
$\tau_A(G,\pi,ID,v)$ from the execution of $A$, executing $B_A$ on
$G$ produces at every $v\in V(P_n)$ a label $L_v$ satisfying
\begin{equation*}
    L_v\in\{\code(H):H\in\cF_n\},
    \qquad L_v\neq\code(H_L).
\end{equation*}
Thus $L_v$ encodes a type in $\cF_n$ different from the
common endpoint type.

The idea is as follows. For each $v\in V(P_n)$, write
$\tau_A(v)=\tau_A(G,\pi,ID,v)$. A candidate type is a type $T\in\cF_n$ for which some execution of $A$ on a graph in $\cL^{\mathrm{EQ}}_n$ with endpoint type $T$ gives transcript $\tau_A(v)$ to a path vertex. Write
$\operatorname{Cand}_A(\tau_A(v))$ for the set of these types. By definition, the type of the endpoint graphs of $G$ belongs to this set.
Thus, to produce a correct output, it suffices for $v$ to output the encoding of a type in $\cF_n$ outside this candidate set. We use the correctness of $A$ to prove that the candidate set is too small to include all of $\cF_n$.

To upper bound the size of the candidate set, first fix a path position $i$ and an
assignment of the left, right, and gadget ports of a path vertex $v_i$. Consider two input graphs with different endpoint types, two identifier assignments, and two port numberings, that give the same transcript at this location and port assignment. Cut each graph at the edge to the right of $v_i$ to two parts, a ``left'' part and a ``right'' part. If the left part of one
graph and the right part of the other have disjoint identifier sets,
we can glue them and preserve the port numbering and identifier of each vertex. The common transcript at $v_i$ specifies the messages sent from the left to the right and vice versa, hence each vertex follows its original execution and accepts. However, the glued graph has distinct endpoint types, contradicting the correctness of $A$. Thus, the identifier sets must intersect.

Enumerate the candidate types admitting witnesses at this fixed position and port assignment as $T_1,\ldots,T_m$. Consider the left and right identifier sets $I_{j,L},I_{j,R}$ of an execution witnessing the $j$'th type. Both $I_{j,L}$ and $I_{j,R}$ have size $O(n)$, and we have $I_{j,L}\cap I_{j,R}=\emptyset$, $I_{j,L}\cap I_{k,R}\neq\emptyset$ for $j\neq k$. Bollob\'as's set-pairs inequality upper bounds the
number of pairs, and hence the number of candidate types by $2^{O(n)}$. Taking the union over all positions and port assignments
preserves this bound. Since $\abs{\cF_n}=2^{\Theta(n^2)}$, a type
outside the candidate set exists for all sufficiently large $n$.
After learning $n$ in $O(\log n)$ additional rounds, the vertex can
compute its candidate set by local enumeration and output the
encoding of a type outside it. We now present this argument in greater detail.

\paragraph{The candidate sets.}
Explicitly, fix $n\geq n_0$ and a local transcript $\tau$.
For $i\in\{0,\ldots,8n-1\}$ and $\sigma=(p_L,p_R,p_G)\in S_3$ let $\operatorname{Cand}_A^{i,\sigma}(\tau)\subseteq\cF_n$ be the set of
types $T$ for which there exist a graph
\begin{equation*}
    G=D_n(H_L,x_L;H_R,x_R)\in\cL^{\mathrm{EQ}}_n,
    \qquad H_L\cong H_R\cong T,
\end{equation*}
a legal identifier assignment $ID$, and a port numbering $\pi$ such
that the vertex $v_i$ at position $i$ on the connecting path has
\begin{equation*}
    \tau_A(G,\pi,ID,v_i)=\tau,
\end{equation*}
and $p_L$ is the port to the left, $p_R$ is the port to the right, $p_G$ is the port towards the gadget.
Define
\begin{equation*}
    \operatorname{Cand}_A(\tau)
    =\bigcup_{i=0}^{8n-1}\bigcup_{\sigma\in S_3}\operatorname{Cand}_A^{i,\sigma}(\tau).
\end{equation*}

Fix $i,\sigma$ and two distinct types
$T_1,T_2\in\operatorname{Cand}_A^{i,\sigma}(\tau_A(v))$, and let
$(G_1,ID_1,\pi_1)$ and $(G_2,ID_2,\pi_2)$ be witnessing inputs.
In each graph, denote the distinguished path vertex by $v_i$.
For $j\in\{1,2\}$, let $G_{j,L}$ be the subgraph induced by the left endpoint graph of $G_j$,
the path vertices $v_0,\ldots,v_i$, and their attached gadgets.
Let $G_{j,R}$ be the subgraph induced by the remaining vertices,
namely the right endpoint graph, $v_{i+1},\ldots,v_{8n-1}$, and
their attached gadgets. Write
\begin{equation*}
    I_{j,L}=ID_j\bigl(V(G_{j,L})\bigr),
    \qquad
    I_{j,R}=ID_j\bigl(V(G_{j,R})\bigr).
\end{equation*}

\begin{lemma}
    \label{lem:distributed-endpoint-cross-intersection}
    For the witnessing inputs above,
    \begin{equation*}
        I_{1,L}\cap I_{2,R}\neq\varnothing,
        \qquad
        I_{2,L}\cap I_{1,R}\neq\varnothing.
    \end{equation*}
\end{lemma}
\begin{proof}
    Suppose, toward a contradiction, that
    $I_{1,L}\cap I_{2,R}=\varnothing$.
    For $j\in\{1,2\}$ and $0\leq\ell<8n$, write $v_\ell^{(j)}$
    for the copy of $v_\ell$ in $G_j$, and let $v_{8n}^{(j)}$ denote
    the attachment vertex in its right endpoint graph.
    Deleting the edge at port $p_R$ of $v_i^{(j)}$ leaves the
    components $G_{j,L}$, containing $v_i^{(j)}$, and $G_{j,R}$.
    Form $G^*$ from disjoint copies of $G_{1,L}$ and $G_{2,R}$ by
    adding the edge $\{v_i^{(1)},v_{i+1}^{(2)}\}$.

    Define the identifier assignment by
    \begin{equation*}
        ID^*(u)=
        \begin{cases}
            ID_1(u), & u\in V(G_{1,L}), \\
            ID_2(u), & u\in V(G_{2,R}).
        \end{cases}
    \end{equation*}
    This assignment is injective by the assumed disjointness.
    Retain the port numbering from $\pi_1$ on the left and from
    $\pi_2$ on the right. The choice of $\sigma$ ensures that the left,
    right, and gadget ports agree at $v_i^{(1)}$ and $v_i^{(2)}$.
    The joining edge uses port $p_R$ at $v_i^{(1)}$ and, at $v_{i+1}^{(2)}$,
    the port that previously led to $v_i^{(2)}$.

    We show by induction on rounds that the vertices of $G_{1,L}$
    have the same states as in the execution on $G_1$, and those of
    $G_{2,R}$ have the same states as in the execution on $G_2$.
    Initially, this holds because identifiers, degrees, and local port
    numbers are preserved. Suppose it holds at the start of a round.
    Since $A$ is deterministic, every vertex sends the same messages
    through its ports as in its original execution. Messages along edges
    within either retained part therefore arrive unchanged. Across the
    joining edge, the message sent by $v_i^{(1)}$ through port $p_R$
    equals the message that $v_{i+1}^{(2)}$ received from $v_i^{(2)}$ in $G_2$,
    because both distinguished vertices have transcript $\tau_A(v)$.
    Conversely, $v_{i+1}^{(2)}$ sends the message received through port $p_R$
    at $v_i^{(2)}$ in $G_2$, which is also the message received through
    that port at $v_i^{(1)}$ in $G_1$.
    Thus every vertex receives the same messages through the same ports
    and enters the same next state, completing the induction.

    Consequently, every vertex accepts. However, $G^*$ has distinct
    endpoint types $T_1$ and $T_2$, so $G^*\notin\cL^{\mathrm{EQ}}$.
    This contradicts the correctness of $A$, proving
    $I_{1,L}\cap I_{2,R}\neq\varnothing$.
    Interchanging the two witnesses gives
    $I_{2,L}\cap I_{1,R}\neq\varnothing$.
\end{proof}

\paragraph{Counting the candidates.}
For fixed $i,\sigma$, enumerate the types in
$\operatorname{Cand}_A^{i,\sigma}(\tau_A(v))$ as $T_1,\ldots,T_m$, where
$m=\abs{\operatorname{Cand}_A^{i,\sigma}(\tau_A(v))}$.
For each $j\in\{1,\ldots,m\}$, choose a witnessing input
$(G_j,ID_j,\pi_j)$ and define $I_{j,L}$ and $I_{j,R}$ as above.
Each side contains an $n$-vertex endpoint graph, and each path vertex
together with its gadget contributes nine vertices. Since the left
part includes $v_i$ and its gadget, for every $j$ we have
\begin{equation*}
    \abs{I_{j,L}}=n+9(i+1),
    \qquad
    \abs{I_{j,R}}=n+9(8n-i-1).
\end{equation*}
In particular, $\abs{I_{j,L}}+\abs{I_{j,R}}=74n$.
The identifier assignment in each witness is injective, so
$I_{j,L}\cap I_{j,R}=\varnothing$ for every $j$.
By \cref{lem:distributed-endpoint-cross-intersection},
$I_{j,L}\cap I_{k,R}\neq\varnothing$ whenever $j\neq k$.
We will use the following set-pairs inequality.

\begin{theorem}[Bollob\'as's set-pairs inequality~\cite{Bollobas1965}]
    \label{thm:bollobas-set-pairs}
    Let $(A_1,B_1),\ldots,(A_m,B_m)$ be pairs of finite sets such that
    \begin{equation*}
        A_j\cap B_j=\varnothing\quad\text{for every }j,
        \qquad
        A_j\cap B_k\neq\varnothing\quad\text{whenever }j\neq k.
    \end{equation*}
    Then
    \begin{equation*}
        \sum_{j=1}^{m}
        \binom{\abs{A_j}+\abs{B_j}}{\abs{A_j}}^{-1}\leq 1.
    \end{equation*}
    In particular, if $\abs{A_j}=a$ and $\abs{B_j}=b$ for every $j$,
    then $m\leq\binom{a+b}{a}$.
\end{theorem}

The set system $(I_{j,L},I_{j,R})_{j=1}^m$ satisfies the conditions
of \cref{thm:bollobas-set-pairs}. Applying the inequality with the
cardinalities established above gives, for every $i\in\{0,\ldots,8n-1\}$
and $\sigma\in S_3$,
\begin{equation*}
    \abs{\operatorname{Cand}_A^{i,\sigma}(\tau_A(v))}
    \leq\binom{74n}{n+9(i+1)}.
\end{equation*}
Since $\operatorname{Cand}_A(\tau_A(v))$ is the union of these
candidate sets over all positions and port numberings at the distinguished vertex, we obtain
\begin{align*}
    \abs{\operatorname{Cand}_A(\tau_A(v))}
     & \leq\sum_{i=0}^{8n-1}\sum_{\sigma\in S_3}
    \abs{\operatorname{Cand}_A^{i,\sigma}(\tau_A(v))}      \\
     & \leq 6 \cdot \sum_{i=0}^{8n-1}\binom{74n}{n+9(i+1)}
    \leq 6 \cdot \sum_{r=0}^{74n}\binom{74n}{r}
    =6\cdot 2^{74n}.
\end{align*}

\paragraph{The search protocol $B_A$ for $\EndpointAvoidance$.}
Each vertex $v$ is supplied with its transcript $\tau_A(v)$ and
executes the following steps. All vertices answer neighborhood-exploration
requests, including after fixing their output.
\begin{enumerate}
    \item Determine from its degree whether $v$ is a path, gadget, or endpoint vertex: degree three
          identifies a path vertex, degrees one, two, or four identify a
          gadget vertex, and degree at least five identifies an endpoint vertex.

    \item If $v\notin V(P_n)$, output $\bot$. Only path vertices
          execute the remaining steps.

    \item If $v\in V(P_n)$, explore its neighborhood until it contains
          a complete block $\mathtt{\#}\,b(n)\,\mathtt{\$}$ along the path,
          with the symbols read from their gadgets. Decode this block using
          the delimiter convention above to determine $n$, and hence
          $N=74n$. This takes $O(\log n)$ rounds.

    \item Locally enumerate all endpoint types in $\cF_n$, pairs of
          copies of each type, and attachment vertices, giving all graphs of
          the form $D_n(H_L,x_L;H_R,x_R)\in\cL^{\mathrm{EQ}}_n$ up to isomorphism.
          For each graph, enumerate all legal identifier assignments with
          values in $\{1,\ldots,\lceil p(74n)\rceil\}$ and all port numberings, and
          simulate $A$. Examine every path position $i\in\{0,\ldots,8n-1\}$,
          retaining the endpoint type whenever the simulated transcript at
          $v_i$ equals $\tau_A(v)$. This procedure computes
          $\operatorname{Cand}_A(\tau_A(v))$.

    \item Output $\code(K)$ for the first type
          $K\in\cF_n\setminus\operatorname{Cand}_A(\tau_A(v))$
          in the fixed enumeration of $\cF_n$.
\end{enumerate}

\paragraph{Correctness.}
Choose $n_0$ sufficiently large that $\abs{\cF_n}\geq \frac{2^{\binom{n-5}{2}}}{n!}>6 \cdot 2^{74n}$ for every $n\geq n_0$.

Together with the candidate-set bound, this ensures that the set in
step~5 is nonempty. The actual input, identifier assignment, port
numbering, and position of $v$ witness that the common endpoint type
belongs to $\operatorname{Cand}_A(\tau_A(v))$. The selected type $K$
therefore differs from the common endpoint type. Outputs outside
$P_n$ are unrestricted, so $B_A$ produces a valid labeling for
$\EndpointAvoidance$.

\paragraph{Number of additional rounds.}
Only step~3 uses communication, and it takes $O(\log n)$ rounds. Steps~4 and~5 are local computations, which are finite because every simulated execution of $A$ terminates. Thus $B_A$ uses $O(\log n)=O(\log N)$ additional rounds.

\paragraph{Lower bound without a decision transcript.}
Suppose, toward a contradiction, that there is a deterministic
distributed protocol $B$ solving $\EndpointAvoidance$ in $o(n)$ rounds on graphs in $\cL^{\mathrm{EQ}}_n$.
Thus, for every graph $G=D_n(H_L,x_L;H_R,x_R)\in\cL^{\mathrm{EQ}}_n$ and every
legal identifier assignment and port numbering, each vertex of $P_n$
outputs $\code(H)$ for some $H\in\cF_n$ that is not isomorphic to $H_L$. By the assumption, for all sufficiently large $n$, $B$ terminates within fewer than $0.01n$ rounds on every such input. Fix such an $n$, a graph
$G\in\cL^{\mathrm{EQ}}_n$, and legal identifiers and ports, and let $\code(H')$
be the output of $v_{4n}$, where $H'\in\cF_n$.

Replace both endpoint graphs by disjoint copies of $H'$, attached
at arbitrary vertices, while retaining the connecting path $\widehat P_n$, the identifiers on it, and the local port numbers on it.
Assign the new endpoint vertices the identifiers of the old endpoint
vertices bijectively, and choose arbitrary local port numberings there.
The resulting graph $G'$ still belongs to $\cL^{\mathrm{EQ}}_n$.

The radius-$\floor{0.01n}$ neighborhoods of $v_{4n}$ in $G$ and $G'$
are identical, including identifiers and ports, since neither reaches
an endpoint graph. Hence, $v_{4n}$ has the same execution
through these rounds and therefore gives the same output $\code(H')$
on $G'$. However, $H'$ is the common endpoint type of $G'$, a contradiction to the correctness of $B$.

\subsubsection{Proof of \texorpdfstring{\Cref{thm:distributed-endpoint-recovery}}{the Endpoint Recovery Theorem}: Non-Inevitability of Endpoint Recovery}
\label{sec:proof-endpoint-recovery}
To prove the theorem, it suffices to construct a decision
protocol $A$ for $\cL^{\mathrm{EQ}}$ such that every protocol solving
$\EndpointRecovery$ from its local transcripts requires $\Omega(n)$
additional rounds in the worst case on some input graph in $\cL^{\mathrm{EQ}}_n$. We now describe such a protocol $A$.

$A$ first uses a subroutine $A_1$ to verify that the graph has the form
$G=D_n(H_L,x_L;H_R,x_R)$ for $H_L,H_R\in\cF_n$. Crucially, it does so in a manner that leaves the transcripts of all vertices of $\widehat P_n$ independent of the choices $H_L,x_L,H_R,x_R$. This is possible since the degree of each vertex determines whether it is a path, gadget, or endpoint vertex, and the path, each gadget, and each endpoint graph can verify locally that it has the desired structure. They then notify the path vertices that these checks succeeded (we describe $A_1$ in detail below).
Then, for suitable identifier assignments,
we use the uniqueness of the endpoint identifiers to let the two endpoint graphs share a private $n$-bit string. The endpoint graphs use this string as a ``one-time pad'' to share their type with the other endpoint. As the type consists of $\Theta(n^2)$ bits, this can completely hide $n$ of them. There are different endpoint graphs and identifier assignments that lead to the exact same transcript on all path vertices, namely if the types of the endpoint graphs coincide on all but the first $n$ bits, and the identifiers are picked appropriately. Hence, say, the radius-$n$ neighborhood of $v_{4n}$ is the same on both executions, even though the endpoint types differ, hence $B_A$ requires $\Omega(n)$ rounds.

To make the argument more concrete, we construct two graphs in $\cL^{\mathrm{EQ}}_n$ with different
common endpoint types, on which the radius-$n$ neighborhood of $v_{4n}$
remains unchanged, including transcripts, identifiers, and port numbers.
A search protocol using at most $n$ rounds therefore gives
the same output at $v_{4n}$ in both executions, although
$\EndpointRecovery$ requires different outputs. A detailed description
follows.

\paragraph{The decision protocol $A$.}
The protocol has two subroutines. Subroutine $A_1$ verifies that the
graph has the prescribed structure $D_n(H_L,x_L;H_R,x_R)$ with
$H_L,H_R\in\cF_n$, and subroutine $A_2$ checks that the two endpoint
graphs are isomorphic. The transition between $A_1$ and $A_2$ occurs at the time $s$ determined by the special message $(\mathtt{start},s)$. All vertices store their whole transcript of $A_1$.

\paragraph{Subroutine $A_1$: structural verification.}
If a vertex fails a check or receives $\mathtt{reject}$, it rejects and sends $\mathtt{reject}$ to all its neighbors.
\begin{itemize}
    \item \textbf{Round 1.} Each vertex determines from its degree whether it is a path vertex (degree $3$), a gadget vertex (degree $1$, $2$, or $4$), or an endpoint vertex (degree at least $5$), and sends only this to its neighbors. A vertex of degree $0$ rejects.
    \item \textbf{Gadget vertices} explore their component of gadget vertices and check that it is one of the four symbol gadgets, attached to the rest of the graph by a single edge from its root to a path vertex. The root sends the symbol to that path vertex.
    \item \textbf{Endpoint vertices} explore their component of endpoint vertices and learn it, its identifier set, and its size $m$. They check that $m\geq n_0$, that this component has minimum degree at least $5$, and that it is attached to the rest of the graph by a single edge to a path vertex. At round $3m$, the attachment vertex sends $m$ to that path vertex. Endpoint vertices send nothing else to the path during $A_1$.
    \item \textbf{Path vertices} check that each of them has exactly one gadget neighbor, and that together they form a path with one endpoint graph attached at each end. They also check that, for some $n\geq n_0$, the path has $8n$ vertices whose symbols, read in one direction, are the first $8n$ symbols of the repetition of $w_n$, and that both endpoint sizes equal $n$.
    \item \textbf{Starting $A_2$.} Each path vertex whose checks passed reports to $v_{4n}$. Once all reports arrive, $v_{4n}$ sets $s$ to $74n$ rounds after the current round and broadcasts $(\mathtt{start},s)$. The path vertex next to each endpoint graph adds the side $L$ or $R$ to the message sent to the endpoint graph, and endpoint vertices forward the message only within their endpoint graph. All vertices start $A_2$ at round $s$.
\end{itemize}

\begin{claim}
    \label{clm:endpoint-structure}
    If $A_1$ completes at every vertex without any rejection, then
    \begin{equation*}
        G\cong D_n(H_L,x_L;H_R,x_R),
    \end{equation*}
    for some $n\geq n_0$, $H_L,H_R\in\cF_n$ (which need not be
    isomorphic), and attachment vertices $x_L\in V(H_L)$ and
    $x_R\in V(H_R)$.
\end{claim}
\begin{proof}
    Suppose $A_1$ completes at every vertex with no rejections. By the degree check in round 1, every vertex is a path, gadget, or endpoint vertex. There must be a path vertex in the input, since every gadget or endpoint component
    must attach to one. Consider its path component. The checks of the path vertices verify that it is indeed a path on $8n$ vertices with the prescribed symbols from the gadgets, and one endpoint attachment at each end. The checks of the gadget vertices verify the attached gadgets, and the checks of the endpoint vertices verify that the endpoint components indeed belong to $\cF_n$; the size reports show that both have
    $n$ vertices. The union of this decorated
    path and its two endpoint components has no edges to other
    vertices by the definition of $A_1$. Since $G$ is connected, this union is all of $G$.
\end{proof}

\paragraph{Subroutine $A_2$: endpoint equality.}
Let $I_L$ and $I_R$ be the identifier sets of $H_L$ and $H_R$, respectively: $I_a=\{ID(v):v\in V(H_a)\}$ for $a\in\{L,R\}$. From $A_1$, every vertex of $H_a$ knows $H_a$, $I_a$, and its side $a$. Path and gadget vertices accept at round $s$ and from then on only forward messages and answer exploration requests. Each message below is sent by the attachment vertex of $H_a$, labeled with $a$, and forwarded once by every vertex, so it reaches the whole graph within $N=74n$ rounds.
\begin{itemize}
    \item \textbf{Round $s+1$: identifier check.} The attachment vertex of $H_a$ broadcasts $(a,1)$ (success) if $I_a$ contains exactly one identifier from each pair $\{2j-1,2j\}$, $j\in\{1,\ldots,n\}$, and $(a,0)$ (failure) otherwise.
    \item \textbf{Round $s+N+1$: masked codes.} If one of the two checks failed, the endpoint vertices explore the entire graph, accept if and only if it belongs to $\cL^{\mathrm{EQ}}$, and stop. Otherwise, by the uniqueness of identifiers, $I_R=\{1,\ldots,2n\}\setminus I_L$. So both endpoint graphs can compute the key $K\in\{0,1\}^n$ given by $K_j=1$ if and only if $2j\in I_L$. The right endpoint graph uses that $2j\in I_L$ exactly when $2j-1\in I_R$. Writing $\code(H_a)=u_az_a$ with $|u_a|=n$, the attachment vertex of $H_a$ broadcasts $(a,\,u_a\oplus K,\,z_a)$.
    \item \textbf{Round $s+2N+1$: comparison.} Each vertex of $H_a$ takes the message $(a',u',z')$ from the other side and computes $(u'\oplus K)z'$, which is $\code(H_{a'})$. It accepts if and only if this equals $\code(H_a)$.
\end{itemize}

\paragraph{Correctness of $A$.}
If the input graph does not have the form $D_n(H_L,x_L;H_R,x_R)$ with $n\geq n_0$ and $H_L,H_R\in\cF_n$, then some vertex rejects during $A_1$, by \cref{clm:endpoint-structure}. Otherwise, no vertex rejects during $A_1$, all vertices start $A_2$ at round $s$, and the path and gadget vertices accept. If one of the identifier checks fails, the endpoint vertices explore the entire graph and decide membership in $\cL^{\mathrm{EQ}}$ directly. If both checks pass, both endpoint graphs compute the same key $K$, so each endpoint vertex recovers the code of the other endpoint graph and accepts if and only if $H_L\cong H_R$. Hence $A$ decides $\cL^{\mathrm{EQ}}$.

\paragraph{Non-inevitability.}
Both graphs in the following lemma contain a copy of the decorated path $\widehat P_n$. We identify the two copies, so that each vertex $v\in V(\widehat P_n)$ denotes the corresponding vertex in both graphs.

\begin{lemma}
    \label{lem:endpoint-equal-transcripts}
    For every $n\geq n_0$, there exist nonisomorphic graphs
    $H^{(1)},H^{(2)}\in\cF_n$, attachment vertices
    $x_L^{(t)},x_R^{(t)}\in V(H^{(t)})$ for $t\in\{1,2\}$,
    and legal identifier assignments $ID_t$ and port numberings
    $\pi_t$ on
    \begin{equation*}
        D_t=D_n(H^{(t)},x_L^{(t)};H^{(t)},x_R^{(t)}),
        \qquad t\in\{1,2\},
    \end{equation*}
    such that the identifiers and local ports agree on $\widehat P_n$
    and every $v\in V(\widehat P_n)$ has the same local transcript
    in both executions:
    \begin{equation*}
        \tau_A(D_1,\pi_1,ID_1,v)
        =\tau_A(D_2,\pi_2,ID_2,v).
    \end{equation*}
\end{lemma}

To prove \cref{lem:endpoint-equal-transcripts}, we use the following
two claims.

\begin{claim}
    \label{clm:endpoint-a1-transcripts}
    Fix $n\geq n_0$, graphs $H_L^{(1)},H_R^{(1)},H_L^{(2)},H_R^{(2)}\in\cF_n$, and arbitrary attachment vertices $x_L^{(t)}\in V(H_L^{(t)})$ and $x_R^{(t)}\in V(H_R^{(t)})$. For $t\in\{1,2\}$, let
    \begin{equation*}
        D_t=D_n(H_L^{(t)},x_L^{(t)};H_R^{(t)},x_R^{(t)}).
    \end{equation*}
    If the legal identifier assignments $ID_1,ID_2$ and local port
    numberings $\pi_1,\pi_2$ agree on $\widehat P_n$, then $A_1$
    produces identical local transcripts throughout $\widehat P_n$.
\end{claim}
\begin{proof}
    During $A_1$, the endpoint vertices send only two messages into $\widehat P_n$: in round $1$, a message saying that the sender is an endpoint vertex, and in round $3n$, the size $n$. Both are the same in $D_1$ and $D_2$. The remaining execution, including the reports to $v_{4n}$ and the $\mathtt{start}$ message with its side labels, depends only on
    $\widehat P_n$, its identifiers and ports, and $n$.
    Hence both the local transcripts and the starting round $s$ of
    $A_2$ agree.
\end{proof}

\begin{claim}
    \label{clm:endpoint-a2-transcripts}
    Let $D_1,D_2$ and $H_L^{(t)},H_R^{(t)}$ be as in \cref{clm:endpoint-a1-transcripts}, with $H_L^{(t)}\cong H_R^{(t)}$ for $t\in\{1,2\}$. Suppose that
    \begin{equation*}
        \code(H_L^{(1)})=u_1z,\qquad \code(H_L^{(2)})=u_2z,
        \qquad |u_1|=|u_2|=n.
    \end{equation*}
    Then there exist legal identifier assignments and port numberings
    on $D_1,D_2$ that agree on $\widehat P_n$ and give identical
    local transcripts of $A$ throughout $\widehat P_n$.
\end{claim}
\begin{proof}
    Give both graphs the same identifiers and local ports on $\widehat P_n$, using the identifiers $\{2n+1,\ldots,74n\}$. The endpoint graphs get the identifiers $\{1,\ldots,2n\}$. Let $\Delta=u_1\oplus u_2$, and set
    \begin{align*}
        I_L^{(1)} & =\{2j-1:1\leq j\leq n\},             &
        I_L^{(2)} & =\{2j-1+\Delta_j:1\leq j\leq n\},                       \\
        I_R^{(t)} & =\{1,\ldots,2n\}\setminus I_L^{(t)}, &   & t\in\{1,2\}.
    \end{align*}
    Assign these identifiers to the vertices of each endpoint graph in any bijective way, with arbitrary legal ports. Each of these sets contains exactly one identifier from each pair $\{2j-1,2j\}$, so all identifier checks pass. Moreover, $2j\notin I_L^{(1)}$ for every $j$, and $2j\in I_L^{(2)}$ exactly when $\Delta_j=1$. So the key is $0^n$ in $D_1$ and $\Delta$ in $D_2$.

    We compare the messages entering $\widehat P_n$. By \cref{clm:endpoint-a1-transcripts}, the transcripts of $A_1$ on $\widehat P_n$ and the starting round $s$ agree. At round $s+1$, both executions send $(L,1)$ and $(R,1)$. At round $s+N+1$, both executions send $(a,u_1,z)$ from side $a$: the endpoint graphs of $D_1$ have code $u_1z$ and key $0^n$, those of $D_2$ have code $u_2z$ and key $\Delta$, and
    \begin{equation*}
        u_1\oplus 0^n=u_2\oplus\Delta=u_1.
    \end{equation*}
    No other messages enter $\widehat P_n$. By induction on rounds, every vertex of $\widehat P_n$ has the same execution in both graphs. Finally, the two endpoint graphs of each $D_t$ are isomorphic, so all endpoint vertices accept at round $s+2N+1$, and both executions end in the same round. Hence the complete transcripts agree.
\end{proof}

\begin{proof}[Proof of \cref{lem:endpoint-equal-transcripts}]
    By $|\cF_n|=2^{\Theta(n^2)}$, all codes have at least $n$ bits
    for sufficiently large $n_0$. Choose $H^{(1)}$ with the all-zero code
    and $H^{(2)}$ with the code whose $n$th bit from the left is one and all remaining
    bits are zero. Both strings are codes of graphs in $\cF_n$, since the indices they represent are smaller than $|\cF_n|$.
    $H^{(1)}$ and $H^{(2)}$ have distinct types, and their codes agree after the first
    $n$ bits. Apply \cref{clm:endpoint-a2-transcripts} with $H_L^{(t)}=H_R^{(t)}=H^{(t)}$ for $t\in\{1,2\}$, and arbitrary attachment vertices. This gives the required identifier
    assignments, port numberings, and identical transcripts on
    $\widehat P_n$.
\end{proof}

In fact, the same argument applies to every type whose code begins with $0$ and has only zeros after its first $n$ bits, so there are $2^{n-1}$ types that give the same transcripts on $\widehat P_n$.

Let $B_A$ be any deterministic search protocol for
$\EndpointRecovery$. Consider the two instances from
\cref{lem:endpoint-equal-transcripts}. The radius-$n$
neighborhood of $v_{4n}$ lies entirely in $\widehat P_n$, so it is
identical in both instances, including all identifiers, ports, and transcripts of $A$. If $B_A$ outputs at $v_{4n}$ within $n$ rounds
in both executions, its outputs must coincide. Correctness instead
requires the distinct outputs $\code(H^{(1)})$ and $\code(H^{(2)})$.
Thus, for every $n\geq n_0$, some graph on $N=74n$ vertices
requires more than $n$ additional rounds, ruling out
$o(N)$-inevitability.

\endgroup
\section{Inevitability in Proof Systems}
\label{sec:intro-interactive-proofs}

 One setting where it is natural to talk about inevitable knowledge is in proof systems and in particular \emph{interactive proof systems}, introduced by Goldwasser, Micali, and Rackoff~\cite{GoldwasserMR89}. Does the proof that a witness exists imply that it is possible to obtain it from the transcript of the interaction?

We use the standard definitions and notation of interactive proof systems, zero knowledge, one-way functions, and computational indistinguishability; see Goldreich~\cite{Goldreich01}. Let $L$ be a language. A relation $\cR$ is a \emph{polynomially bounded witness relation} for $L$ if, for every $x\in\{0,1\}^*$, $x\in L$ if and only if there exists $w\in\{0,1\}^*$ of length polynomial in $|x|$ such that $(x,w)\in\cR$. Such a $w$ is an \emph{$\cR$-witness} for $x$. We define inevitable knowledge in this setting as follows.

\begin{definition}
    \label{def:ip-inevitable}
    Let $L$ be a language with a polynomially bounded witness relation $\cR$, and let $\alpha\colon\bbN\to\bbN$. We say that finding an $\cR$-witness is \emph{$\alpha$-inevitable} for $L$ if for every interactive proof system $(P,V)$ for $L$ with completeness $2/3$ and soundness $1/3$, in which $V$ has time complexity $p$ for a polynomial $p$, there exists a probabilistic algorithm $A$, called an \emph{extractor}, running in time $\alpha(p(|x|))$, and a polynomial $q$ such that for every $x\in L$,
    \begin{equation*}
        \Pr\bigl[A(\mathrm{view}_V^{P}(x))\text{ is an $\cR$-witness for }x\bigr]\geq 1/q(|x|).
    \end{equation*}
    Here, $\mathrm{view}_V^{P}(x)$ is the view of $V$ when interacting with $P$ on input $x$, which consists of $x$, the random coins of $V$, and the transcript of the interaction. The probability is over the randomness of $P$, $V$, and $A$. We say that finding an $\cR$-witness is \emph{$\mathrm{poly}(n)$-inevitable} for $L$ if it is $\alpha$-inevitable for $L$, for some polynomial $\alpha$.
\end{definition}

From here on, we are concerned with witness relations $\cR$ that are decidable in polynomial time, so that $L\in\mathrm{NP}$.

We first show that zero knowledge is an obstacle to inevitability.

\begin{theorem}
    \label{thm:ip-czk}
    If $L$ has a computational zero-knowledge proof and finding an $\cR$-witness is $\mathrm{poly}(n)$-inevitable for $L$, then $L\in\mathrm{BPP}$.
\end{theorem}

\begin{proof}
    The idea is that a zero-knowledge proof has a simulator $S$ whose outputs are computationally indistinguishable from the views of the verifier. Hence, if there exists a polynomial-time algorithm that extracts $\cR$-witnesses from the views, then it can be run on simulated views, without the prover; this gives a probabilistic polynomial-time algorithm that finds $\cR$-witnesses, and hence $L\in\mathrm{BPP}$. In detail, let $(P,V)$ be a computational zero-knowledge proof for $L$, and let $S$ be its simulator for the honest verifier $V$. Recall that, by definition, $\{S(x)\}_{x\in L}\approx_c\{\mathrm{view}_V^{P}(x)\}_{x\in L}$, where $\approx_c$ denotes computational indistinguishability. Since finding an $\cR$-witness is $\mathrm{poly}(n)$-inevitable for $L$, there exists a polynomial-time extractor $A$ for $(P,V)$. That is, there exists a polynomial $q$ such that for every $x\in L$, given $\mathrm{view}_V^{P}(x)$, the extractor $A$ outputs an $\cR$-witness for $x$ with probability at least $1/q(|x|)$. Let $E$ be the algorithm that, on input $x$, runs $A$ on $S(x)$ and accepts if and only if the output is an $\cR$-witness for $x$. If $x\notin L$, then $x$ has no $\cR$-witness, so $E$ rejects. Since $\cR$ is decidable in polynomial time and $\{S(x)\}_{x\in L}\approx_c\{\mathrm{view}_V^{P}(x)\}_{x\in L}$, there exists $n_0$ such that $E$ accepts every $x\in L$ with $|x|\geq n_0$ with probability at least $1/(2q(|x|))$. Amplifying by repetition, and hard-coding the answers for the inputs $x$ with $|x|<n_0$, gives a probabilistic polynomial-time algorithm that decides $L$ with error at most $1/3$. Hence, $L\in\mathrm{BPP}$.
\end{proof}

In particular, if one-way functions exist, then $\mathrm{poly}(n)$-inevitability fails for every language outside $\mathrm{BPP}$:

\begin{corollary}
    \label{cor:ip-owf}
    If (non-uniformly) one-way functions exist and $L\notin\mathrm{BPP}$, then finding an $\cR$-witness is not $\mathrm{poly}(n)$-inevitable for $L$.
\end{corollary}

\begin{proof}
    If such one-way functions exist, then every language in $\mathrm{NP}$ has a computational zero-knowledge proof~\cite{GoldreichMW91,Naor91,HastadILL99}, so the corollary follows from \cref{thm:ip-czk}.
\end{proof}

\begin{remark}[Informal]
    Witness hiding~\cite{FeigeS90}, a weaker notion than zero knowledge, is also an obstacle to inevitability. A proof system is witness hiding if, roughly speaking, no efficient verifier can find a witness after interacting with the prover, for inputs drawn from a distribution on which finding a witness is hard. If a proof system for $L$ is witness hiding with respect to $\cR$, then finding an $\cR$-witness is not $\mathrm{poly}(n)$-inevitable for $L$, since an extractor would output $\cR$-witnesses with non-negligible probability on any input in $L$, and in particular on inputs from the hard distribution.
\end{remark}

A natural next question is whether one-way functions are necessary for \cref{cor:ip-owf}. Another way to look at this is the following question.

\begin{question}
    \label{q:ip-unconditional}
    Suppose that $\mathrm{NP}\not\subseteq\mathrm{CZK}$. Does there exist a language $L\in\mathrm{NP}\setminus\mathrm{BPP}$ with a witness relation $\cR$ that is decidable in polynomial time, such that finding an $\cR$-witness is $\mathrm{poly}(n)$-inevitable for $L$?
\end{question}

The assumption holds, for example, if $\mathrm{NP}\not\subseteq\mathrm{BPP}$ and there are no auxiliary-input one-way functions, since then $\mathrm{CZK}=\mathrm{BPP}$~\cite{OstrovskyW93}.

\paragraph{Non-interactive proof systems.}
A reasonable approach to obtaining inevitability results is to restrict the proof system to be as in $\mathrm{NP}$, that is, the prover sends a single message that can be verified deterministically. We call such proof systems \emph{non-interactive}. Unlike in non-interactive zero-knowledge proofs (NIZK), the parties do not have a shared random string, so these are just proof systems as in $\mathrm{NP}$.

\begin{definition}
    \label{def:ip-inevitable-np}
    We say that finding an $\cR$-witness is \emph{$\alpha$-inevitable for $L$ with respect to non-interactive proof systems} if the condition of \cref{def:ip-inevitable} holds for every proof system $(P,V)$ for $L$ in which $P$ sends a single message and $V$ is deterministic. We say that it is \emph{$\mathrm{poly}(n)$-inevitable for $L$ with respect to non-interactive proof systems} if this holds for some polynomial $\alpha$.
\end{definition}

However, we argue that even for non-interactive proofs there are obstacles to showing inevitable knowledge, under various cryptographic and complexity assumptions. Specifically, we give two examples in which finding a witness for an $\mathrm{NP}$-complete language is not $\mathrm{poly}(n)$-inevitable for deciding whether such a witness exists. In the first, we assume the existence of one-way permutations, while in the second, we assume the worst-case hardness of $\mathsf{SMITH}$, a search problem in $\mathrm{PPA}$.

\paragraph{First example: one-way permutations.}
Recall that a \emph{length-preserving one-way permutation} is a function $\varphi\colon\{0,1\}^*\to\{0,1\}^*$ that permutes $\{0,1\}^\ell$ for every $\ell$, is computable in polynomial time, and is hard to invert: for every probabilistic polynomial-time algorithm $I$, there exists a negligible function $\varepsilon$ (that is, $\varepsilon(\ell)<1/r(\ell)$ for every polynomial $r$ and all sufficiently large $\ell$) such that for every $\ell$,
\begin{equation*}
    \Pr_{x\leftarrow\{0,1\}^\ell}\bigl[I(\varphi(x))=x\bigr]\leq\varepsilon(\ell),
\end{equation*}
where $x$ is uniformly random and the probability is also over the randomness of $I$. For each $n$, fix an encoding of the Hamiltonian cycles on the vertex set $[n]$ by strings of a common length $\ell_n$, such that encoding and decoding take polynomial time and at least half of the strings of length $\ell_n$ encode a cycle.\footnote{A Hamiltonian cycle on $[n]$ is determined by the unordered pair of neighbors of vertex~$1$ and by the order of the other $n-3$ vertices along the path from the smaller neighbor to the larger one. We encode it by the binary representation, of length $\ell_n=\lceil\log((n-1)!/2)\rceil$, of $p\cdot(n-3)!+m$, where $p$ is the rank of the pair among all $\binom{n-1}{2}$ such pairs and $m$ is the rank of the order among all $(n-3)!$ orders, both in lexicographic order.} For such a $\varphi$, let
\begin{equation*}
    \cR=\bigl\{(G,w):w\in\{0,1\}^{\ell_n}\text{ and }\varphi(w)\text{ encodes a Hamiltonian cycle of }G\bigr\},
\end{equation*}
where $n$ is the number of vertices of $G$. That is, the $\cR$-witnesses for a graph $G$ are precisely the preimages under $\varphi$ of the encodings of the Hamiltonian cycles of $G$. Since $\varphi$ is a permutation, every such encoding has a preimage, so a graph is Hamiltonian if and only if it has an $\cR$-witness (that is, $\cR$ is a witness relation for the language $\mathsf{HAM}$ of Hamiltonian graphs).

\begin{theorem}
    \label{thm:ip-owp}
    If there exists a length-preserving one-way permutation $\varphi\colon\{0,1\}^*\to\{0,1\}^*$, then for the relation $\cR$ defined from $\varphi$ as above, finding an $\cR$-witness is not $\mathrm{poly}(n)$-inevitable for $\mathsf{HAM}$ with respect to non-interactive proof systems.
\end{theorem}

\begin{proof}
    The idea is for the prover to send a Hamiltonian cycle directly to the verifier. This certifies that the graph is Hamiltonian, but finding an $\cR$-witness from this proof remains hard, as the verifier cannot easily invert $\varphi$.

    Formally, in our proof system, the prover sends the encoding of the lexicographically first Hamiltonian cycle of the input graph, and the verifier checks that the message encodes a Hamiltonian cycle of the input graph. Assume, by way of contradiction, that finding an $\cR$-witness is $\mathrm{poly}(n)$-inevitable for $\mathsf{HAM}$ with respect to non-interactive proof systems. Then this proof system has a polynomial-time extractor $A$. That is, there exists a polynomial $q$ such that for every Hamiltonian graph $G$, given the view of the verifier on input $G$, the extractor $A$ outputs an $\cR$-witness for $G$ with probability at least $1/q(|G|)$. We use $A$ to construct a probabilistic polynomial-time algorithm $I$ that inverts $\varphi$ with non-negligible probability. For a string $y$ that encodes a Hamiltonian cycle $C_y$ on $[n]$, let $G_y$ be the graph on $[n]$ whose edges are the edges of $C_y$. On input $y$, if $y$ encodes a Hamiltonian cycle, then $I$ runs $A$ on $(G_y,y)$ and outputs the result; otherwise, $I$ fails.

    We now analyze $I$ on $y=\varphi(x)$, for a uniformly random $x\in\{0,1\}^{\ell_n}$. Since $\varphi$ is a permutation, $y$ is uniformly random, so it encodes a Hamiltonian cycle $C_y$ on $[n]$ with probability at least $1/2$. Suppose that it does. The only Hamiltonian cycle of $G_y$ is $C_y$. Hence, on input $G_y$, the prover sends $y$, so the view of the verifier is $(G_y,y)$, and the only $\cR$-witness for $G_y$ is $x=\varphi^{-1}(y)$. Therefore, $A$ outputs $x$ with probability at least $1/q(s(n))$, where $s(n)$ is the length of the encoding of an $n$-vertex graph, which is polynomial in $n$. Hence, for every $n$,
    \begin{equation*}
        \Pr_{x\leftarrow\{0,1\}^{\ell_n}}\bigl[I(\varphi(x))=x\bigr]\geq\frac{1}{2q(s(n))}.
    \end{equation*}
    Since $n\leq\ell_n$ for sufficiently large $n$, this probability is at least inverse polynomial in $\ell_n$, so it is not negligible in $\ell_n$. This contradicts the hardness of inverting $\varphi$.
\end{proof}

\paragraph{Second example: Smith's theorem.}
Recall Smith's theorem~\cite{Tutte46}, generalized by Thomason~\cite{Thomason78}: if every vertex of a graph has odd degree, then every edge lies on an even number of Hamiltonian cycles. Hence, a Hamiltonian graph in which every vertex has odd degree has at least two Hamiltonian cycles. Let $\mathsf{HAM}_{\mathrm{odd}}$ be the language of these graphs. Since deciding whether a cubic graph (a graph in which every vertex has degree $3$) is Hamiltonian is $\mathrm{NP}$-complete~\cite{GareyJT76}, so is $\mathsf{HAM}_{\mathrm{odd}}$. Let
\begin{equation*}
    \cR_{\mathsf{SMITH}}=\bigl\{(G,(C_1,C_2)):C_1\neq C_2\text{ are Hamiltonian cycles of }G\text{, and all degrees in }G\text{ are odd}\bigr\}.
\end{equation*}
That is, the $\cR_{\mathsf{SMITH}}$-witnesses for a graph $G$ in which every vertex has odd degree are the pairs of distinct Hamiltonian cycles of $G$. By Thomason's theorem, a graph with odd degrees is in $\mathsf{HAM}_{\mathrm{odd}}$ if and only if it has an $\cR_{\mathsf{SMITH}}$-witness (that is, $\cR_{\mathsf{SMITH}}$ is a witness relation for $\mathsf{HAM}_{\mathrm{odd}}$). In the search problem $\mathsf{SMITH}$, the input is a graph in $\mathsf{HAM}_{\mathrm{odd}}$ together with a Hamiltonian cycle $C$ of it, and the task is to output a Hamiltonian cycle other than $C$. $\mathsf{SMITH}$ is in $\mathrm{PPA}$~\cite{Papadimitriou94}, and no polynomial-time algorithm for it is known. We say that a probabilistic algorithm \emph{solves} $\mathsf{SMITH}$ if, on every input, it outputs a correct answer with probability at least $2/3$.

\begin{theorem}
    \label{thm:ip-smith}
    Suppose that no probabilistic polynomial-time algorithm solves $\mathsf{SMITH}$. Then finding an $\cR_{\mathsf{SMITH}}$-witness is not $\mathrm{poly}(n)$-inevitable for $\mathsf{HAM}_{\mathrm{odd}}$ with respect to non-interactive proof systems.
\end{theorem}

\begin{proof}
    We use the following non-interactive proof system for $\mathsf{HAM}_{\mathrm{odd}}$. On input $G$, the prover sends a Hamiltonian cycle $C$ of $G$, and the verifier checks that $C$ is a Hamiltonian cycle of $G$ and that every vertex of $G$ has odd degree. Since every $\cR_{\mathsf{SMITH}}$-witness for $G$ contains a Hamiltonian cycle other than $C$, an extractor for this proof system would solve $\mathsf{SMITH}$ on the inputs $(G,C)$ that the prover sends. This alone does not give a contradiction, as we only assume that $\mathsf{SMITH}$ is hard in the worst case. Therefore, the prover, which is computationally unbounded, chooses the cycles it sends by diagonalizing against all probabilistic polynomial-time algorithms, so that every such algorithm fails on some input that the prover sends.

    First, let $A$ be a probabilistic polynomial-time algorithm and let $k$ be a positive integer. We claim that for infinitely many graphs $G\in\mathsf{HAM}_{\mathrm{odd}}$, there exists a Hamiltonian cycle $C$ of $G$ such that $A(G,C)$ outputs an $\cR_{\mathsf{SMITH}}$-witness for $G$ with probability less than $1/|G|^k$. Otherwise, only finitely many graphs have such a cycle. Consider the algorithm that hard-codes the answers for the inputs with these graphs, and on every other input $(G,C)$ runs $A(G,C)$ independently $3|G|^k$ times and outputs a cycle other than $C$ from an $\cR_{\mathsf{SMITH}}$-witness that one of the runs outputs. Each run outputs an $\cR_{\mathsf{SMITH}}$-witness with probability at least $1/|G|^k$, so this algorithm outputs a correct answer with probability at least $2/3$ on every input. Hence, this algorithm solves $\mathsf{SMITH}$, contradicting the assumption.

    Now let $(A_1,k_1),(A_2,k_2),\ldots$ be an enumeration of all pairs of a probabilistic polynomial-time algorithm and a positive integer. For $i=1,2,\ldots$ in turn, choose a graph $G_i\in\mathsf{HAM}_{\mathrm{odd}}$ with $|G_i|>|G_{i-1}|$ and a Hamiltonian cycle $C_i$ of $G_i$ such that $A_i(G_i,C_i)$ outputs an $\cR_{\mathsf{SMITH}}$-witness for $G_i$ with probability less than $1/|G_i|^{k_i}$. On input $G_i$, the prover sends $C_i$, and on every other input, it sends the lexicographically first Hamiltonian cycle. Suppose, toward a contradiction, that finding an $\cR_{\mathsf{SMITH}}$-witness is $\mathrm{poly}(n)$-inevitable for $\mathsf{HAM}_{\mathrm{odd}}$ with respect to non-interactive proof systems. Then this proof system has a polynomial-time extractor $A$. That is, there exists a polynomial $q$ such that for every $G\in\mathsf{HAM}_{\mathrm{odd}}$, given the view of the verifier on input $G$, the extractor $A$ outputs an $\cR_{\mathsf{SMITH}}$-witness for $G$ with probability at least $1/q(|G|)$. Since $q$ is a polynomial and $|G|\geq2$ for every $G\in\mathsf{HAM}_{\mathrm{odd}}$, there exists a positive integer $k$ such that $q(|G|)\leq|G|^k$ for every $G\in\mathsf{HAM}_{\mathrm{odd}}$. Let $i$ be the index of $(A,k)$ in the enumeration, namely $(A_i,k_i)=(A,k)$. On input $G_i$, the view of the verifier is $(G_i,C_i)$, so $A$ outputs an $\cR_{\mathsf{SMITH}}$-witness for $G_i$ with probability at least $1/q(|G_i|)\geq1/|G_i|^k$. However, by the choice of $G_i$ and $C_i$, $A$ outputs an $\cR_{\mathsf{SMITH}}$-witness for $G_i$ with probability less than $1/|G_i|^k$, a contradiction.
\end{proof}

\paragraph{Applying zaps to derive non-inevitability results.}
We now informally discuss a method to derive non-inevitability results with respect to non-interactive proof systems. A {\em zap}, as defined by Dwork and Naor, is a two-round -- one message from the verifier and a response from the prover -- witness-indistinguishable protocol,  where the verifier's message can be fixed ``once-and-for-all'' and applied to any instance.  There are constructions for zaps for every language in $\mathrm{NP}$, under fairly general assumptions (verifiable pseudo-random bit generators)~\cite{DworkN07}; see also Groth, Ostrovsky and Sahai~\cite{GrothOS12} and Bitansky and Paneth~\cite{BitanskyP15}.  Barak, Ong and Vadhan~\cite{BarakOV07} showed methods for constructing the random string deterministically, based on complexity assumptions in the style of Nisan-Wigderson.  Feige and Shamir~\cite{FeigeS90} showed that witness indistinguishability implies witness hiding when each input has two computationally independent witnesses, that is, roughly, when it is hard to find a second witness given one.

Therefore, loosely speaking and under the appropriate assumptions, any language in $\mathrm{NP}$ where finding a second witness is hard (in the sense discussed above) does {\em not} have the inevitable knowledge property with respect to non-interactive proof systems, i.e.\ it is not possible to argue that for every non-interactive proof system for the language it is possible to take the transcript and extract a witness.

\section*{Development and AI Methodology}
\addcontentsline{toc}{section}{Development and AI Methodology}

The ideas of inevitable knowledge have been developed by the authors over the last few years. Some of them (especially w.r.t.\ communication complexity) were included in the second author's Ph.D.\ Thesis at the Weizmann Institute\footnote{Submitted January 2026 examined April 2026.}.
The authors used GPT-6 Astra, GPT-5.6 Sol, and Claude Opus 5.5 as assistants, both for writing and, under their guidance, for working out and simplifying details of proofs. The questions, the definitions, and the main ideas behind the results and their proofs are all due to the authors, who directed the work throughout. The one exception is the positive example in the LOCAL model (\cref{sec:distributed-endpoints}), an earlier version of which was found through an extended back-and-forth with GPT-6 Astra, starting from the authors' ideas on the role of the identifiers.
The authors verified the correctness and originality of all content, including references. Needless to say, they take full responsibility for the paper.

\phantomsection
\addcontentsline{toc}{section}{References}
\bibliographystyle{alpha}
\bibliography{main}

@inproceedings{Yao79,
  author       = {Andrew Chi{-}Chih Yao},
  editor       = {Michael J. Fischer and
                  Richard A. DeMillo and
                  Nancy A. Lynch and
                  Walter A. Burkhard and
                  Alfred V. Aho},
  title        = {Some Complexity Questions Related to Distributive Computing (Preliminary
                  Report)},
  booktitle    = {Proceedings of the 11th Annual {ACM} Symposium on Theory of Computing,
                  April 30 - May 2, 1979, Atlanta, Georgia, {USA}},
  pages        = {209--213},
  publisher    = {{ACM}},
  year         = {1979},
  url          = {https://doi.org/10.1145/800135.804414},
  doi          = {10.1145/800135.804414},
  bibsource    = {dblp computer science bibliography, https://dblp.org}
}

@book{AroraB09,
  author       = {Sanjeev Arora and
                  Boaz Barak},
  title        = {Computational Complexity - {A} Modern Approach},
  publisher    = {Cambridge University Press},
  year         = {2009},
  url          = {http://www.cambridge.org/catalogue/catalogue.asp?isbn=9780521424264},
  isbn         = {978-0-521-42426-4},
  bibsource    = {dblp computer science bibliography, https://dblp.org}
}

@article{GoldwasserMR89,
  author       = {Shafi Goldwasser and
                  Silvio Micali and
                  Charles Rackoff},
  title        = {The Knowledge Complexity of Interactive Proof Systems},
  journal      = {{SIAM} J. Comput.},
  volume       = {18},
  number       = {1},
  pages        = {186--208},
  year         = {1989},
  url          = {https://doi.org/10.1137/0218012},
  doi          = {10.1137/0218012},
  bibsource    = {dblp computer science bibliography, https://dblp.org}
}

@article{GoldreichMW91,
  author       = {Oded Goldreich and
                  Silvio Micali and
                  Avi Wigderson},
  title        = {Proofs that Yield Nothing But Their Validity or All Languages in
                  {NP} Have Zero-Knowledge Proof Systems},
  journal      = {J. {ACM}},
  volume       = {38},
  number       = {3},
  pages        = {691--729},
  year         = {1991},
  url          = {https://doi.org/10.1145/116825.116852},
  doi          = {10.1145/116825.116852},
  bibsource    = {dblp computer science bibliography, https://dblp.org}
}

@inproceedings{HNY,
  author       = {Pavel Hub{\'{a}}{\v{c}}ek and
                  Moni Naor and
                  Eylon Yogev},
  editor       = {Christos H. Papadimitriou},
  title        = {The Journey from {NP} to {TFNP} Hardness},
  booktitle    = {8th Innovations in Theoretical Computer Science Conference, {ITCS}
                  2017, Berkeley, CA, USA, January 9-11, 2017},
  series       = {LIPIcs},
  volume       = {67},
  pages        = {60:1--60:21},
  publisher    = {Schloss Dagstuhl - Leibniz-Zentrum f{\"{u}}r Informatik},
  year         = {2017},
  url          = {https://doi.org/10.4230/LIPIcs.ITCS.2017.60},
  doi          = {10.4230/LIPICS.ITCS.2017.60},
  bibsource    = {dblp computer science bibliography, https://dblp.org}
}

@article{Papadimitriou94,
  author       = {Christos H. Papadimitriou},
  title        = {On the Complexity of the Parity Argument and Other Inefficient Proofs
                  of Existence},
  journal      = {J. Comput. Syst. Sci.},
  volume       = {48},
  number       = {3},
  pages        = {498--532},
  year         = {1994},
  url          = {https://doi.org/10.1016/S0022-0000(05)80063-7},
  doi          = {10.1016/S0022-0000(05)80063-7},
  bibsource    = {dblp computer science bibliography, https://dblp.org}
}

@article{MegiddoP91,
  author       = {Nimrod Megiddo and
                  Christos H. Papadimitriou},
  title        = {On Total Functions, Existence Theorems and Computational Complexity},
  journal      = {Theor. Comput. Sci.},
  volume       = {81},
  number       = {2},
  pages        = {317--324},
  year         = {1991},
  url          = {https://doi.org/10.1016/0304-3975(91)90200-L},
  doi          = {10.1016/0304-3975(91)90200-L},
  bibsource    = {dblp computer science bibliography, https://dblp.org}
}

@article{KWig88,
  author       = {Mauricio Karchmer and
                  Avi Wigderson},
  title        = {Monotone Circuits for Connectivity Require Super-Logarithmic Depth},
  journal      = {{SIAM} J. Discret. Math.},
  volume       = {3},
  number       = {2},
  pages        = {255--265},
  year         = {1990},
  url          = {https://doi.org/10.1137/0403021},
  doi          = {10.1137/0403021},
  bibsource    = {dblp computer science bibliography, https://dblp.org}
}

@book{commbook1,
  author       = {Eyal Kushilevitz and
                  Noam Nisan},
  title        = {Communication complexity},
  publisher    = {Cambridge University Press},
  year         = {1997},
  isbn         = {978-0-521-56067-2},
  bibsource    = {dblp computer science bibliography, https://dblp.org}
}

@book{commbook2,
  author    = {Anup Rao and Amir Yehudayoff},
  title     = {Communication Complexity and Applications},
  publisher = {Cambridge University Press},
  year      = {2020},
  doi       = {10.1017/9781108671644},
  isbn      = {9781108497985}
}

@book{distributedbook,
  author    = {David Peleg},
  title     = {Distributed Computing: A Locality-Sensitive Approach},
  publisher = {Society for Industrial and Applied Mathematics},
  year      = {2000}
}

@article{FraigniaudKP13,
  author       = {Pierre Fraigniaud and
                  Amos Korman and
                  David Peleg},
  title        = {Towards a complexity theory for local distributed computing},
  journal      = {J. {ACM}},
  volume       = {60},
  number       = {5},
  pages        = {35:1--35:26},
  year         = {2013},
  url          = {https://doi.org/10.1145/2499228},
  doi          = {10.1145/2499228},
  bibsource    = {dblp computer science bibliography, https://dblp.org}
}

@article{Linial87,
  author       = {Nathan Linial},
  title        = {Locality in Distributed Graph Algorithms},
  journal      = {{SIAM} J. Comput.},
  volume       = {21},
  number       = {1},
  pages        = {193--201},
  year         = {1992},
  url          = {https://doi.org/10.1137/0221015},
  doi          = {10.1137/0221015},
  bibsource    = {dblp computer science bibliography, https://dblp.org}
}

@article{Bollobas1965,
  author  = {B{\'e}la Bollob{\'a}s},
  title   = {On generalized graphs},
  journal = {Acta Mathematica Academiae Scientiarum Hungaricae},
  volume  = {16},
  number  = {3--4},
  pages   = {447--452},
  year    = {1965},
  doi     = {10.1007/BF01904851},
  url     = {https://doi.org/10.1007/BF01904851}
}

@article{LovaszSaks88,
  author       = {L{\'{a}}szl{\'{o}} Lov{\'{a}}sz and
                  Michael E. Saks},
  title        = {Communication Complexity and Combinatorial Lattice Theory},
  journal      = {J. Comput. Syst. Sci.},
  volume       = {47},
  number       = {2},
  pages        = {322--349},
  year         = {1993},
  url          = {https://doi.org/10.1016/0022-0000(93)90035-U},
  doi          = {10.1016/0022-0000(93)90035-U},
  bibsource    = {dblp computer science bibliography, https://dblp.org}
}

@article{KarchmerNSW94,
  author       = {Mauricio Karchmer and
                  Ilan Newman and
                  Michael E. Saks and
                  Avi Wigderson},
  title        = {Non-Deterministic Communication Complexity with Few Witnesses},
  journal      = {J. Comput. Syst. Sci.},
  volume       = {49},
  number       = {2},
  pages        = {247--257},
  year         = {1994},
  url          = {https://doi.org/10.1016/S0022-0000(05)80049-2},
  doi          = {10.1016/S0022-0000(05)80049-2},
  bibsource    = {dblp computer science bibliography, https://dblp.org}
}

@article{GrolmuszT03,
  author       = {Vince Grolmusz and
                  G{\'{a}}bor Tardos},
  title        = {A Note on Non-Deterministic Communication Complexity with Few Witnesses},
  journal      = {Theory Comput. Syst.},
  volume       = {36},
  number       = {4},
  pages        = {387--391},
  year         = {2003},
  url          = {https://doi.org/10.1007/s00224-003-1158-7},
  doi          = {10.1007/S00224-003-1158-7},
  bibsource    = {dblp computer science bibliography, https://dblp.org}
}

@article{Yannakakis91,
  author       = {Mihalis Yannakakis},
  title        = {Expressing Combinatorial Optimization Problems by Linear Programs},
  journal      = {J. Comput. Syst. Sci.},
  volume       = {43},
  number       = {3},
  pages        = {441--466},
  year         = {1991},
  url          = {https://doi.org/10.1016/0022-0000(91)90024-Y},
  doi          = {10.1016/0022-0000(91)90024-Y},
  bibsource    = {dblp computer science bibliography, https://dblp.org}
}

@article{Gavinsky23,
  author       = {Dmytro Gavinsky},
  title        = {Patterned non-determinism in communication complexity},
  journal      = {CoRR},
  volume       = {abs/2311.02659},
  year         = {2023},
  url          = {https://doi.org/10.48550/arXiv.2311.02659},
  doi          = {10.48550/ARXIV.2311.02659},
  eprinttype   = {arXiv},
  eprint       = {2311.02659},
  bibsource    = {dblp computer science bibliography, https://dblp.org}
}

@inproceedings{AhoUY83,
  author       = {Alfred V. Aho and
                  Jeffrey D. Ullman and
                  Mihalis Yannakakis},
  editor       = {David S. Johnson and
                  Ronald Fagin and
                  Michael L. Fredman and
                  David Harel and
                  Richard M. Karp and
                  Nancy A. Lynch and
                  Christos H. Papadimitriou and
                  Ronald L. Rivest and
                  Walter L. Ruzzo and
                  Joel I. Seiferas},
  title        = {On Notions of Information Transfer in {VLSI} Circuits},
  booktitle    = {Proceedings of the 15th Annual {ACM} Symposium on Theory of Computing,
                  25-27 April, 1983, Boston, Massachusetts, {USA}},
  pages        = {133--139},
  publisher    = {{ACM}},
  year         = {1983},
  url          = {https://doi.org/10.1145/800061.808742},
  doi          = {10.1145/800061.808742},
  bibsource    = {dblp computer science bibliography, https://dblp.org}
}

@article{ChorK91,
  author       = {Benny Chor and
                  Eyal Kushilevitz},
  title        = {A Zero-One Law for {Boolean} Privacy},
  journal      = {{SIAM} J. Discret. Math.},
  volume       = {4},
  number       = {1},
  pages        = {36--47},
  year         = {1991},
  url          = {https://doi.org/10.1137/0404004},
  doi          = {10.1137/0404004},
  bibsource    = {dblp computer science bibliography, https://dblp.org}
}

@article{FeigenbaumJS14,
  author       = {Joan Feigenbaum and
                  Aaron D. Jaggard and
                  Michael Schapira},
  title        = {Approximate Privacy: Foundations and Quantification},
  journal      = {{ACM} Trans. Algorithms},
  volume       = {10},
  number       = {3},
  pages        = {11:1--11:38},
  year         = {2014},
  url          = {https://doi.org/10.1145/2601067},
  doi          = {10.1145/2601067},
  bibsource    = {dblp computer science bibliography, https://dblp.org}
}

@inproceedings{FeigeS90,
  author       = {Uriel Feige and
                  Adi Shamir},
  editor       = {Harriet Ortiz},
  title        = {Witness Indistinguishable and Witness Hiding Protocols},
  booktitle    = {Proceedings of the 22nd Annual {ACM} Symposium on Theory of Computing,
                  May 13-17, 1990, Baltimore, Maryland, {USA}},
  pages        = {416--426},
  publisher    = {{ACM}},
  year         = {1990},
  url          = {https://doi.org/10.1145/100216.100272},
  doi          = {10.1145/100216.100272},
  bibsource    = {dblp computer science bibliography, https://dblp.org}
}

@article{NaorS95,
  author       = {Moni Naor and
                  Larry J. Stockmeyer},
  title        = {What Can be Computed Locally?},
  journal      = {{SIAM} J. Comput.},
  volume       = {24},
  number       = {6},
  pages        = {1259--1277},
  year         = {1995},
  url          = {https://doi.org/10.1137/S0097539793254571},
  doi          = {10.1137/S0097539793254571},
  bibsource    = {dblp computer science bibliography, https://dblp.org}
}

@article{Brooks41,
  author    = {R. L. Brooks},
  title     = {On Colouring the Nodes of a Network},
  journal   = {Mathematical Proceedings of the Cambridge Philosophical Society},
  volume    = {37},
  number    = {2},
  pages     = {194--197},
  year      = {1941},
  doi       = {10.1017/S030500410002168X},
}

@article{ChangKP16,
  author       = {Yi{-}Jun Chang and
                  Tsvi Kopelowitz and
                  Seth Pettie},
  title        = {An Exponential Separation between Randomized and Deterministic Complexity
                  in the {LOCAL} Model},
  journal      = {{SIAM} J. Comput.},
  volume       = {48},
  number       = {1},
  pages        = {122--143},
  year         = {2019},
  url          = {https://doi.org/10.1137/17M1117537},
  doi          = {10.1137/17M1117537},
  bibsource    = {dblp computer science bibliography, https://dblp.org}
}

@article{Naor91,
  author       = {Moni Naor},
  title        = {Bit Commitment Using Pseudorandomness},
  journal      = {J. Cryptol.},
  volume       = {4},
  number       = {2},
  pages        = {151--158},
  year         = {1991},
  url          = {https://doi.org/10.1007/BF00196774},
  doi          = {10.1007/BF00196774},
  bibsource    = {dblp computer science bibliography, https://dblp.org}
}

@article{HastadILL99,
  author       = {Johan H{\aa}stad and
                  Russell Impagliazzo and
                  Leonid A. Levin and
                  Michael Luby},
  title        = {A Pseudorandom Generator from any One-way Function},
  journal      = {{SIAM} J. Comput.},
  volume       = {28},
  number       = {4},
  pages        = {1364--1396},
  year         = {1999},
  url          = {https://doi.org/10.1137/S0097539793244708},
  doi          = {10.1137/S0097539793244708},
  bibsource    = {dblp computer science bibliography, https://dblp.org}
}

@article{Tutte46,
  author  = {William T. Tutte},
  title   = {On {H}amiltonian Circuits},
  journal = {Journal of the London Mathematical Society},
  volume  = {s1-21},
  number  = {2},
  pages   = {98--101},
  year    = {1946},
  doi     = {10.1112/jlms/s1-21.2.98}
}

@inproceedings{OstrovskyW93,
  author       = {Rafail Ostrovsky and
                  Avi Wigderson},
  title        = {One-Way Functions are Essential for Non-Trivial Zero-Knowledge},
  booktitle    = {Second Israel Symposium on Theory of Computing Systems, {ISTCS} 1993,
                  Natanya, Israel, June 7-9, 1993, Proceedings},
  pages        = {3--17},
  publisher    = {{IEEE} Computer Society},
  year         = {1993},
  url          = {https://doi.org/10.1109/ISTCS.1993.253489},
  doi          = {10.1109/ISTCS.1993.253489},
  bibsource    = {dblp computer science bibliography, https://dblp.org}
}

@article{GoosPW18,
  author       = {Mika G{\"{o}}{\"{o}}s and
                  Toniann Pitassi and
                  Thomas Watson},
  title        = {Deterministic Communication vs. Partition Number},
  journal      = {{SIAM} J. Comput.},
  volume       = {47},
  number       = {6},
  pages        = {2435--2450},
  year         = {2018},
  url          = {https://doi.org/10.1137/16M1059369},
  doi          = {10.1137/16M1059369},
  bibsource    = {dblp computer science bibliography, https://dblp.org}
}

@article{Razborov92,
  author       = {Alexander A. Razborov},
  title        = {On the Distributional Complexity of Disjointness},
  journal      = {Theor. Comput. Sci.},
  volume       = {106},
  number       = {2},
  pages        = {385--390},
  year         = {1992},
  url          = {https://doi.org/10.1016/0304-3975(92)90260-M},
  doi          = {10.1016/0304-3975(92)90260-M},
  bibsource    = {dblp computer science bibliography, https://dblp.org}
}

@article{Sherstov14Directional,
  author       = {Alexander A. Sherstov},
  title        = {Communication Lower Bounds Using Directional Derivatives},
  journal      = {J. {ACM}},
  volume       = {61},
  number       = {6},
  pages        = {34:1--34:71},
  year         = {2014},
  url          = {https://doi.org/10.1145/2629334},
  doi          = {10.1145/2629334},
  bibsource    = {dblp computer science bibliography, https://dblp.org}
}

@incollection{Thomason78,
  author    = {Andrew G. Thomason},
  title     = {Hamiltonian Cycles and Uniquely Edge Colourable Graphs},
  booktitle = {Advances in Graph Theory},
  series    = {Annals of Discrete Mathematics},
  volume    = {3},
  pages     = {259--268},
  publisher = {Elsevier},
  year      = {1978}
}

@article{AmbainisSTVW03,
  author       = {Andris Ambainis and
                  Leonard J. Schulman and
                  Amnon Ta{-}Shma and
                  Umesh V. Vazirani and
                  Avi Wigderson},
  title        = {The Quantum Communication Complexity of Sampling},
  journal      = {{SIAM} J. Comput.},
  volume       = {32},
  number       = {6},
  pages        = {1570--1585},
  year         = {2003},
  url          = {https://doi.org/10.1137/S009753979935476},
  doi          = {10.1137/S009753979935476},
  bibsource    = {dblp computer science bibliography, https://dblp.org}
}

@article{GareyJT76,
  author       = {M. R. Garey and
                  David S. Johnson and
                  Robert Endre Tarjan},
  title        = {The Planar {H}amiltonian Circuit Problem is {NP}-Complete},
  journal      = {{SIAM} J. Comput.},
  volume       = {5},
  number       = {4},
  pages        = {704--714},
  year         = {1976},
  url          = {https://doi.org/10.1137/0205049},
  doi          = {10.1137/0205049},
  bibsource    = {dblp computer science bibliography, https://dblp.org}
}

@article{DworkN07,
  author       = {Cynthia Dwork and
                  Moni Naor},
  title        = {Zaps and Their Applications},
  journal      = {{SIAM} J. Comput.},
  volume       = {36},
  number       = {6},
  pages        = {1513--1543},
  year         = {2007},
  url          = {https://doi.org/10.1137/S0097539703426817},
  doi          = {10.1137/S0097539703426817},
  bibsource    = {dblp computer science bibliography, https://dblp.org}
}

@article{BarakOV07,
  author       = {Boaz Barak and
                  Shien Jin Ong and
                  Salil P. Vadhan},
  title        = {Derandomization in Cryptography},
  journal      = {{SIAM} J. Comput.},
  volume       = {37},
  number       = {2},
  pages        = {380--400},
  year         = {2007},
  url          = {https://doi.org/10.1137/050641958},
  doi          = {10.1137/050641958},
  bibsource    = {dblp computer science bibliography, https://dblp.org}
}

@inproceedings{BitanskyP15,
  author       = {Nir Bitansky and
                  Omer Paneth},
  editor       = {Yevgeniy Dodis and
                  Jesper Buus Nielsen},
  title        = {{ZAPs} and Non-Interactive Witness Indistinguishability from Indistinguishability
                  Obfuscation},
  booktitle    = {Theory of Cryptography - 12th Theory of Cryptography Conference, {TCC}
                  2015, Warsaw, Poland, March 23-25, 2015, Proceedings, Part {II}},
  series       = {Lecture Notes in Computer Science},
  volume       = {9015},
  pages        = {401--427},
  publisher    = {Springer},
  year         = {2015},
  url          = {https://doi.org/10.1007/978-3-662-46497-7\_16},
  doi          = {10.1007/978-3-662-46497-7\_16},
  bibsource    = {dblp computer science bibliography, https://dblp.org}
}

@article{GrothOS12,
  author       = {Jens Groth and
                  Rafail Ostrovsky and
                  Amit Sahai},
  title        = {New Techniques for Noninteractive Zero-Knowledge},
  journal      = {J. {ACM}},
  volume       = {59},
  number       = {3},
  pages        = {11:1--11:35},
  year         = {2012},
  url          = {https://doi.org/10.1145/2220357.2220358},
  doi          = {10.1145/2220357.2220358},
  bibsource    = {dblp computer science bibliography, https://dblp.org}
}

@book{Goldreich01,
  author       = {Oded Goldreich},
  title        = {Foundations of Cryptography: Volume 1, Basic Tools},
  publisher    = {Cambridge University Press},
  year         = {2001},
  url          = {http://www.wisdom.weizmann.ac.il/\%7Eoded/foc-vol1.html},
  doi          = {10.1017/CBO9780511546891},
  isbn         = {0-521-79172-3},
  bibsource    = {dblp computer science bibliography, https://dblp.org}
}

\clearpage
\appendix

\begingroup
\section{Monotone Functions of Linear Formula Depth}
\label{sec:monotone-depth}

\begin{lemma}
    \label{lem:monotone-linear-depth}
    For all sufficiently large $n$, there exists a monotone Boolean function
    $g:\{0,1\}^n\to\{0,1\}$ such that
    \begin{equation*}
        \Depth_{\mathrm{mon}}(g)>\lfloor n/2\rfloor.
    \end{equation*}
\end{lemma}

\begin{proof}
    Assigning arbitrary values to the inputs of Hamming weight
    $\lfloor n/2\rfloor$, setting all lower-weight inputs to $0$, and all
    higher-weight inputs to $1$ gives at least
    \begin{equation*}
        2^{\binom{n}{\lfloor n/2\rfloor}}
    \end{equation*}
    distinct monotone functions.

    Any fan-in $2$  monotone formula of depth at most $d$ can be padded to a complete
    binary tree of depth $d$ exactly by repeatedly replacing leaves $z$ with
    $z\vee z$. Each internal node is labeled by $\wedge$ or $\vee$, and
    each leaf by a variable or a constant. Hence, we can upper bound the number of functions computable by fan-in $2$ monotone formulas of depth at most $d$ by
    \begin{equation*}
        2^{2^d-1}(n+2)^{2^d}=2^{O(2^d\log n)}.
    \end{equation*}
    Since $\binom{n}{\lfloor n/2\rfloor}\geq 2^n/n$,
    taking $d=\lfloor n/2\rfloor$ gives fewer formulas than monotone
    functions for all sufficiently large $n$, as $2^{\lfloor n/2 \rfloor}\log n=o(2^n/n)$. Hence, there exists a monotone $g$
    satisfying $\Depth_{\mathrm{mon}}(g)>\lfloor n/2\rfloor$.
\end{proof}
\endgroup
\end{document}